%% file: main.tex
\documentclass[10pt,reqno,tbtags]{article}

\usepackage{caption}

\usepackage{tikz}
\usetikzlibrary{calc,matrix,patterns}

\usepackage[top=3.5cm , bottom=3cm, left=3cm , right=3cm]{geometry}
\usepackage{tikz-feynman} 
\usetikzlibrary{shapes.geometric}
\usepackage{amsmath,amssymb,amsfonts,amsthm} 
\usepackage{mathrsfs,latexsym,amssymb,tikz-cd,enumerate} 
\usepackage{mathtools}
\usepackage{thmtools}

\numberwithin{equation}{section}
\usepackage{calrsfs}
\usepackage{color}
\usepackage{cite}
\usepackage{epsfig}
\usepackage{graphicx}
\usepackage[all]{xy}

\usepackage{bm}
\usepackage{hyperref}

\DeclareFontFamily{OT1}{pzc}{}
\DeclareFontShape{OT1}{pzc}{m}{it}{<-> s * [1.1500] pzcmi7t}{}
\DeclareMathAlphabet{\mathpzc}{OT1}{pzc}{m}{it}

\usepackage{float}
\usepackage{wasysym}

\usepackage{cite}\medskip
\usepackage{todonotes}
\roman{enumi}

\definecolor{revpurple}{rgb}{0.5,0,0.7}

\newtheorem{theorem}{Theorem}[section]
\newtheorem{definition}[theorem]{Definition}
\newtheorem{lemma}[theorem]{Lemma}
\newtheorem{proposition}[theorem]{Proposition}
\newtheorem{corollary}[theorem]{Corollary}

\declaretheorem[sibling=theorem,style=definition, qed=\bell]{remark}

\numberwithin{equation}{section}

\newcommand{\fbar}{f_\hbar}
\newcommand{\diff}{\mathrm{d}}

\newcommand{\Ocal}{{\mathcal{O}}}

\newcommand{\Dc}{{\mathcal{D}}}

\newcommand{\Ecal}{{\mathcal{E}}}
\newcommand{\Fc}{{\mathcal{F}}}
\newcommand{\Gc}{{\mathcal{G}}}

\newcommand{\Tcal}{\mathcal{T}}

\newcommand{\supp}{{\mathrm{supp} \, }}

\newcommand{\be}{\begin{equation}}
\newcommand{\ee}{\end{equation}}

\newcommand{\Floc}{\Fc_{\mathrm{loc}}}
\newcommand{\Feq}{\Fc_{\mathrm{ec}}}

\usetikzlibrary{decorations.markings}
\tikzset{
  vtx/.style={circle,fill,inner sep=1.4pt},
  phiE/.style={thick},
  psiE/.style={thick,dash pattern=on 3pt off 2pt},
  cDp/.style={red!75!black},
  cDA/.style={blue!70!black},
  cH/.style={green!45!black},
  cDF/.style={orange!85!black},
  cDAF/.style={violet!80!black},
  arr/.style={decoration={markings,mark=at position 0.58 with {\arrow{>}}},postaction={decorate}},
  lab/.style={font=\scriptsize,above},
  vlab/.style={font=\small,below=1pt},
}
\usepackage{authblk}

\begin{document}
\title{Measurement Schemes for Interacting Quantum Fields}

\author{Ben M.W. Graham}
\author{Kasia Rejzner}
 \affil{Department of Mathematics, University of York,\\
 Deramore Ln, York YO10 5GH, United Kingdom,\\ 
 \href{mailto:ben.graham@york.ac.uk}{ben.graham@york.ac.uk}
 \href{mailto:kasia.rejzner@york.ac.uk}{kasia.rejzner@york.ac.uk}
 }

\maketitle

\begin{abstract}
The operational framework for the measurement of relativistic quantum fields due to Fewster and Verch is studied using the C*-algebraic approach to interacting quantum field theories of Buchholz and Fredenhagen and its perturbative counterpart. Assuming that system and probe embed as commuting subnets of the two-field dynamical net and that a unital completely positive preparation map is given, we construct induced observables and operations from the scattering morphism of the full two-field algebra; preparation maps are additional data. Localisation conclusions are conditional on the Haag property for the algebra under consideration.
\end{abstract}

\tableofcontents

\section{Introduction}
      The Fewster--Verch (FV) framework for measurement in quantum field theory (QFT) is a prescription for performing local operations which respect the causal structure of the theory. The resulting description successfully resolves Sorkin's `Impossible Measurements' paradox \cite{Sorkin1993-SORIMO} independently of a choice of globally hyperbolic background spacetime $\mathcal{M}$. In doing so, the framework bridges a long standing gap in the literature between QFT and quantum measurement theory in a generally covariant manner, adaptable to a wide range of models.

  In the FV framework, the quantum system of interest is measured by a probe system. There need not be any structural difference between the system and probe theories. This feature is justified by noting that even at the level of classical physics, the information obtained in a measurement of some quantity of interest is gained by the reading of a pointer observable of a probe theory, such as the position of a needle on dial. There may be many processes which appear classically distinct which lead to the moving of the needle, which can be viewed as probes for the system of interest in their own right but ultimately we accept that the information transfer from one system to another must eventually terminate with the reading of some final pointer observable of a final probe theory. Since QFT is a fundamental theory, we contend that the most important type of system--probe interaction is between that of two quantum field theories. 

  The preparation of an experiment is modelled by insisting that at early times, the system and probe are in independent states $\omega,\sigma$, so that the total system is in the product state $\omega \otimes \sigma$. The coupling of the system and probe is modelled on a local interaction in a distinguished region of spacetime $\mathcal{K}\subseteq\mathcal{M}$. This interaction between fields is generic---for example, if the system and probe QFTs are obtained from the variations of Lagrangians $L_S,L_P$, the corresponding uncoupled combination is the system corresponding to $L_S+L_P$ and the coupled combination active in $\mathcal{K}$ corresponds to $L_S +L_P + I$ where $I$ is an interaction term involving both the system and probe fields. A measurement is made on a probe observable after the interaction---with the intention of the expectation value of the probe measurement matching the expectation value of a system observable in state $\omega$.

  In the nomenclature, the specification of the system and probe QFTs, their coupling in $\mathcal{K}$ and the probe observable provide a \emph{measurement scheme} for the system observable. Progress in this direction has consisted, for example, of answering the question of existence of measurement schemes for \emph{every} system observable for the linear real scalar field \cite{Fewster2023} giving rise to the development of \emph{asymptotic measurement schemes}, the aforementioned resolution of the `Impossible Measurements' problem \cite{Bostelmann_2021} and a proof that Gaussian-modulated
  measurements of a locally smeared quantum field can be modelled within the framework \cite{Mandrysch:2024vwl}.  It is the contention of this paper that when turning to concrete calculations of the quantities involved in a measurement scheme, the net of C*-algebras determined by a classical Lagrangian as introduced by Buchholz and Fredenhagen in \cite{Buchholz_2020} naturally pairs with the FV framework. The local algebras of the theory are generated by unitaries $S(F)$, labelled by local functionals of the field configuration. They are subject to additional relations, motivated by the interpretation of $S(F)$ as formal S-matrices in perturbative algebraic quantum field theory (pAQFT).

  This paper is structured as follows. In Section~\ref{sec:dyn_Cstar}, we review the Buchholz--Fredenhagen dynamical C*-algebra construction for a two-component scalar field $\Phi$. In Section~\ref{sec:measurement}, we give the necessary background on measurement schemes and generalise this framework so that it applies to the dynamical C*-algebras. The uncoupled and the coupled theory are the full dynamical nets of the decoupled and of the coupled Lagrangian, defined on all regions, including those that meet the coupling region. Condition (E) links the single-field theories to the two-field theory, in which system and probe are commuting subnets. We proceed to describe the construction of a non-perturbative scattering morphism in this framework. It is the inner automorphism $\Theta(X)=S_0(I)^{-1}XS_0(I)$ of the two-field algebra implemented by the unitary $S_0(I)$ of the coupling $I$, so it is given by the same formula for every coupling between system and probe. It need not preserve the algebra generated by system and probe. The slice map of the FV framework is therefore replaced by a preparation map (P): a unital completely positive map from the two-field algebra to the system algebra that is the identity on the system and the probe state on the probe. In this setting we obtain the induced observables, the instruments and the localisation results. Preparation maps are additional data. We construct them from independence of system and probe (A1) and a conditional expectation onto the system--probe algebra, and all assumptions are verified for the Weyl subalgebras of the model of Section~\ref{sec:nonpert}. If system and probe share central elements, the construction is carried out in a common superselection sector, under condition (A1$'$) of Section~\ref{subsec:sectors}.

In Section~\ref{sec:nonpert}, we check the construction with the exactly solvable model of two free scalar fields and a bilinear coupling between them. We show that the action of the scattering morphism on Weyl generators matches that of the scattering morphism of Fewster and Verch, and we prove the Haag property for the Weyl subalgebra. In Section~\ref{sec:pAQFT}, we turn to the perturbative approach and make constructions analogous to the non-perturbative constructions made in the first half of the paper; in particular, we prove the Haag property for the free on-shell net. We consider higher-order couplings and non-linear observables and show how to compute corrections to the induced system observable order by order. For quadratic probe observables at second order, we find that the induced system observable separates into a classical response and a quantum correction, which can depend on the probe state. For higher-order couplings, this state dependence can already appear at first order. Finally, we discuss the principle of perturbative agreement for the bilinear model.

\input{part1}

\input{part2}

\input{part3}

\input{part4}

\section*{Acknowledgements}
KR would like to thank Chris Fewster and Klaus Fredenhagen for enlightening discussions. BMWG also thanks Chris Fewster for helpful feedback on early versions of this work, and Chingun Erdenebileg and Filippo Nava for useful discussions. This work was supported in part by the EPSRC grant EP/Y000099/1, \emph{Symmetry and measurement: a foundation for
semi-local quantum physics}.

\section*{Declarations}
AI was used in the final review stage of the paper and it picked up a shortcoming in our initial formulation. It was also used in Propositions 3.11 and 3.12.

\bibliography{bib.bib}
\bibliographystyle{plain}
    \end{document}

%% file: part1.tex
\section{Dynamical C*-algebras, Lagrangians and functionals on the configuration space}\label{sec:dyn_Cstar}

We consider a fixed, background spacetime $\mathcal{M}$, which is a connected, smooth Lorentzian manifold of dimension $d>2$ with a metric $g$ which makes $\mathcal{M}$ into a \emph{globally hyperbolic} manifold---that is an oriented and time-oriented manifold that admits a smooth foliation by spacelike Cauchy hypersurfaces (see \cite{BernalSanchez2007} for equivalence with other definitions). The restriction $d>2$ is that of \cite[Sec.~2.1]{brunetti2022unitary}; it is used for the interpolation between Lorentz metrics \cite[App.~B]{brunetti2022unitary} and for the field rescalings admitted in relation (iv) below.
We take the signature of the metric to be $(+,-,...,-)$ and let $\mu$ denote the volume form induced by the metric. For $x\in\mathcal{M}$, $J^+(x)$, respectively $J^-(x)$, denotes the \emph{causal future}, respectively \emph{causal past}, of $x$, i.e.\ the set of points that can be reached from $x$ by a future-directed, respectively past-directed, causal curve, including $x$ itself. For $A\subseteq\mathcal{M}$ we set $J^\pm(A)\doteq\bigcup_{x\in A}J^\pm(x)$ and $J(A)\doteq J^+(A)\cup J^-(A)$ \cite[Sec.~1.2]{B_r_2014}. These sets refer to the metric $g$; when the causal structure is given by another metric, or by a Lagrangian as for $J^\pm_{L+F}$ below, this is indicated by a subscript or in the text.

The configuration space of fields $\mathcal{E}$ is realised as the space of smooth sections of some vector bundle---here we consider a two-component real scalar field $\Phi=(\varphi,\psi)$, corresponding to the rank 2 trivial bundle $E=\mathcal{M}\times\mathbb{R}^2$.  The space of compactly supported sections is denoted by $\mathcal{E}_c$. The components will be interpreted as system and probe fields respectively. Throughout, component vectors and tensor products are ordered system first, probe second; $\omega$ denotes a system state and $\sigma$ a probe state. We consider smooth functionals on the configuration space (where smoothness is understood in the sense of Bastiani \cite{Bastiani1964}) and various subspaces thereof. 
\begin{definition}\label{df:smeared}
For $f\in\mathscr{D}(\mathcal{M},\mathbb{R}^2)$ we write $\Phi(f)\doteq\langle f,\Phi\rangle\doteq\int\diff\mu\,f\cdot\Phi$ for the \emph{smeared field}, a linear functional on $\mathcal{E}$, and $\varphi(f)$, $\psi(f)$, with $f\in\mathscr{D}(\mathcal{M})$, for the smeared system and probe fields; $\langle\cdot,\cdot\rangle$ also denotes the pairing of distributions with test functions.
\end{definition}
Fundamental observables correspond to the space of \emph{local functionals}, denoted $\Floc(\mathcal{M})$, i.e. those of the form:
\begin{equation}
    F(\Phi)=\int \alpha(x,j_x^k(\Phi))\ ,
\end{equation}
with $\alpha$ a smooth density-valued function of the jet of $\Phi$, compactly supported in $x$. Other subspaces of functionals will be introduced as required.
\begin{definition}\label{def:support}
The spacetime support of $F$ is defined by
\begin{align}\label{support}
	\supp\, F\doteq\{ & x\in \mathcal{M}|\forall \text{ neighbourhoods }U\text{ of }x\ \exists \Phi,\Psi\in\Ecal, \supp\,\Psi\subset U\,,
	\\ & \text{ such that }F(\Phi+\Psi)\not= F(\Phi)\}\ .\nonumber
\end{align}
\end{definition}
The dynamical structure of the theory is encoded by a modification of the Lagrangian formalism. We follow \cite{BDF,Book}, and introduce the notion of a \emph{generalised Lagrangian}. A generalised Lagrangian is a map $L:\mathscr D(\mathcal M)\to\Floc(\mathcal M)$ satisfying the properties below; it need not be linear in its cutoff. A particular example, linear in the cutoff, is
\begin{equation}
 L(\rho)(\Phi)\doteq\int\mathcal L(x,j_x^k\Phi)\rho(x) \diff \mu_x,
\end{equation}
where $\mathcal L$ is a scalar integrand, so the volume density is counted once. The assignment in particular must satisfy two properties. Namely, we have \emph{additivity} or \emph{locality}:

\begin{equation}
    L(f+g+h)=L(f+g)-L(g)+L(g+h),
\end{equation}
whenever $\supp f \cap \supp h = \emptyset$ and the support property:

\begin{equation}
    \supp (L(f)) \subset\supp (f).
\end{equation}

These integrals define localised version of the corresponding Lagrangian action, with the test function $\rho$ being interpreted as a non-physical `cutoff'.
\begin{definition}[Decoupled Lagrangian]\label{def:decoupled}
A generalised Lagrangian $L$ for $\Phi=(\varphi,\psi)$ is \emph{decoupled} if $L=L^{(\varphi)}+L^{(\psi)}$ for generalised Lagrangians $L^{(\varphi)}$ and $L^{(\psi)}$ such that, for every $f\in\mathscr{D}(\mathcal{M})$, $L^{(\varphi)}(f)$ depends only on $\varphi$ and $L^{(\psi)}(f)$ only on $\psi$. Otherwise $L$ is \emph{coupled}. Regarded as Lagrangians of the single fields $\varphi$ and $\psi$, $L^{(\varphi)}$ and $L^{(\psi)}$ are the \emph{components} of $L$.
\end{definition}
The linearised field equations considered below are hyperbolic in the following sense.
\begin{definition}\label{def:green}
Let $P$ be a formally self-adjoint linear differential operator on $\mathcal{E}$. We call it \emph{Green hyperbolic} if it has \emph{unique} 
 \emph{retarded} and \emph{advanced Green operators}.
 These are linear maps $\Delta^{R},\Delta^{A}\colon\mathcal{E}_c\to\mathcal{E}$ defined by the requirements
\[
 P\circ\Delta^{R/A}=\mathrm{id}_{\mathcal{E}_c},\qquad \Delta^{R/A}\circ P\restriction_{\mathcal{E}_c}=\mathrm{id}_{\mathcal{E}_c},
\]
and the support properties
\[
 \supp\Delta^{R}(f)\subseteq J^{+}(\supp f),\qquad \supp\Delta^{A}(f)\subseteq J^{-}(\supp f),
\]
where $f\in\mathcal{E}_c$.
\end{definition}
 The integral kernels satisfy $\Delta^{R}(y,x)=\Delta^{A}(x,y)$. The \emph{Pauli--Jordan function (causal propagator)} is defined as
\[
\Delta\doteq\Delta^{R}-\Delta^{A};
\]
its integral kernel is antisymmetric, $\Delta(y,x)=-\Delta(x,y)$. We call $\Delta^D\doteq\frac{1}{2}(\Delta^R+\Delta^A)$ the \emph{Dirac propagator}.
\begin{definition}
A closed set $A\subseteq\mathcal{M}$ is \emph{past compact}, respectively \emph{future compact}, if $A\cap J^-(x)$, respectively $A\cap J^+(x)$, is compact for every $x\in\mathcal{M}$, and \emph{temporally compact} if it is both \cite[Sec.~1.2]{B_r_2014}.
\end{definition}
Bidistributions $\Delta^R$ and $\Delta^A$ extend uniquely to sections with past compact, respectively future compact, support, with the same properties \cite[Thm.~3.8]{B_r_2014}. We use the terms \emph{Green functions} (or more precisely the distributions given by integral kernels) and \emph{Green operators} interchangeably, since these are identified using the Schwartz kernel theorem and the distinguished volume form on $\mathcal{M}$.

For a Green-hyperbolic $P$ we denote by
\begin{equation}\label{eq:Sol}
 \mathrm{Sol}\doteq\{\Phi\in\mathcal{E}:P\Phi=0\}
\end{equation}
the space of smooth solutions, and by $\mathrm{Sol}_{sc}\subseteq\mathrm{Sol}$ the subspace of solutions with spacelike compact support, i.e.\ with $\supp\Phi\subseteq J(\mathcal{K})$ for some compact $\mathcal{K}\subseteq\mathcal{M}$ (called spatially compact in \cite{B_r_2014}). The sequence
\[
 0\longrightarrow\mathcal{E}_c\xrightarrow{\;P\;}\mathcal{E}_c\xrightarrow{\;\Delta\;}\mathrm{Sol}_{sc}\longrightarrow0
\]
is exact \cite[Thm.~3.22]{B_r_2014}. Hence $\Delta$ induces a linear isomorphism $\mathcal{E}_c/P\mathcal{E}_c\cong\mathrm{Sol}_{sc}$; in particular, $\Delta f=\Delta g$ if and only if $f-g\in P\mathcal{E}_c$.

Given a local functional $F \in \Floc(\mathcal{M})$ with $F(0)=0$, we can add an \emph{interaction} term to a given Lagrangian by considering the \emph{generalised field} $A_F$ induced by the functional, see e.g. \cite{brunetti2022unitary}. The prescription is: 
\begin{equation}
 A_F\,:\,\Dc(\mathcal{M})\to\Floc(\mathcal{M})\,;\,  A_F(\rho)(\Phi)\doteq F(\rho\Phi)\ .
\end{equation}

In what follows, we use the symbol $F$ to denote both the local functional and the generalised field it defines, so the addition of an interaction term to a Lagrangian is denoted $L+F$, for example. Of particular interest to us are decoupled Lagrangian densities of the following form: 
\begin{equation}\label{eq:freeLag}
    L_0(\Phi)=L_0^{(\varphi)}(\varphi)+L_0^{(\psi)}(\psi)\,,
\end{equation} 
We write $L_S:=L_0^{(\varphi)}$ and $L_P:=L_0^{(\psi)}$.

A functional that splits as a sum of system and probe functionals is called \emph{uncoupled}; otherwise it is a \emph{coupling functional}.

We follow \cite[Sec.~2]{brunetti2022unitary}, where the construction of \cite{Buchholz_2020} is generalised to an $n$-multiplet of real scalar fields (here $n=2$). Lagrangians have the form
\begin{equation}\label{eq:Lag}
 L=\tfrac{1}{2}g^{-1}(\diff\Phi,\diff\Phi)\,\diff\mu_{g}+V_0 ,\qquad g^{-1}(\diff\Phi,\diff\Phi)\doteq g^{-1}(\diff\varphi,\diff\varphi)+g^{-1}(\diff\psi,\diff\psi),
\end{equation}
with one metric $g$ for both components \cite[eq.~(2.1)]{brunetti2022unitary}, where $V_0$ is local and depends on the fields only through the value at a point and the value of the first derivative, on which it depends affinely. The generators $S(F)$ are labelled by the class $\Floc(\mathcal{M},L)$ of local functionals of \cite[Sec.~2.1]{brunetti2022unitary}, which we recall.

These are the local functionals $F$ for which the generalised field $A_F$ (defined above) can be added to the Lagrangian $L$ as an admissible interaction, such that the linearised equation of motion remains normally hyperbolic with respect to a possibly changed metric $g'$. Couplings between $\varphi$ and $\psi$ enter only through terms of order at most one, so the linearised field operator is normally hyperbolic for $g'$, and hence Green hyperbolic \cite{B_r_2014}. This requires that $F$ is of the form
\begin{equation}\label{eq:Floc-form}
 F[\Phi]=F_{g',g}[\Phi]+F_0[\Phi],
\end{equation}
with
\begin{equation}\label{eq:Floc-kin}
 F_{g',g}[\Phi]=\int\tfrac12\Big((g')^{-1}\big(\diff\Phi(x),\diff\Phi(x)\big)\,\diff\mu_{g'}(x)-g^{-1}\big(\diff\Phi(x),\diff\Phi(x)\big)\,\diff\mu_{g}(x)\Big),
\end{equation}
where $g'$ is a Lorentz metric for which $\mathcal{M}$ is globally hyperbolic, with $\supp(g'-g)$ compact, and $F_0$ is a local functional of the form
\begin{equation}\label{eq:Floc-pot}
 F_0[\Phi]=\int\Big(h_0\big(x,\Phi(x)\big)+\big\langle h_1\big(x,\Phi(x)\big),\diff\Phi(x)\big\rangle\Big)\,\diff\mu_g(x),
\end{equation}
with $h_0,h_1$ smooth functions on the bundle $\mathcal{M}\times\mathbb{R}^2$, with real values and values in the tangent bundle (one vector field for each component), respectively, and compactly supported on the base space $\mathcal{M}$. We denote the set of these functionals by $\Floc(\mathcal{M},L)$; this is the definition in \cite[eqs.~(2.7)--(2.9)]{brunetti2022unitary}. We denote by $J^\pm_{L+F}$ the causal future and past with respect to $g'$.

For $F\in\Floc(\mathcal{M},L)$ we have $A_F(f)\in\Floc(\mathcal{M},L)$ if $f\equiv1$ on $\supp F$, so the equivalence class of $L+F$, and the metric $g'$ of its kinetic part, are determined by $L$ and $F$. We equip $g'$ with the time orientation that agrees with that of $g$ outside the compact set $\supp(g'-g)$, cf.\ \cite[Sec.~2.1]{brunetti2022unitary}. Since $L+F$ is again of the form \eqref{eq:Lag}, with $g'$ in place of $g$, the class $\Floc(\mathcal{M},L+F)$ is defined in the same way. As in \cite{brunetti2022unitary}, $\Floc(\mathcal{M},L)$ is not a linear space, but for any $F\in\Floc(\mathcal{M},L)$
\begin{equation}\label{eq:Floc-sum}
 F+G\in\Floc(\mathcal{M},L)\iff G\in\Floc(\mathcal{M},L+F),
\end{equation}
cf.\ \cite[eq.~(2.10)]{brunetti2022unitary}. Since convex combinations of Lorentz metrics need not be Lorentz metrics, $A_F(f)$ with $0\le f\le1$ need not belong to $\Floc(\mathcal{M},L)$. This is handled as in \cite[App.~B]{brunetti2022unitary}, by decomposing the kinetic part of $F$ with interpolating metrics.

In the context of Fewster--Verch framework, we will need some more restrictions on admissible perturbations, in order not to violate the causality.
\begin{definition}\label{df:causally_admissible}
	We call $F$ \emph{causally admissible} if  $J^\pm_{L+F}(A)\subseteq J^\pm_{L}(A)$ for every $A\subseteq\mathcal{M}$. This means that every curve that is causal for $L+F$ is causal for $L$, and it holds, for instance, if $g'\preceq g$ in the sense of \cite[Def.~2.14]{MMV2023}. 
\end{definition}

Causal admissibility is not part of the framework of \cite{brunetti2022unitary} and \cite{kinetic}, which allows perturbations that widen the light cones, and it cannot be required for all of $\Floc(\mathcal{M},L)$, e.g. because of the time-slice property, as will become clear later. We will impose it on the interaction $I$ that couples system and probe (Section~\ref{subsec:dynapp}). This ensures that the coupled theory satisfies Einstein causality with respect to the background, as assumed in \cite[Sec.~2]{fewster2020quantum}: regions that are causally disjoint for $L_0$ are causally disjoint for $L_0+I$, so the corresponding $S$-operators commute by (ii).

The \emph{dynamical C*-algebra} may be formulated as a functor from the category of \emph{dynamical spacetimes} $\mathfrak{Loc}$, which we describe here, into the category of unital C*-algebras. The objects of the category $\text{Ob}(\mathfrak{Loc}) \ni (\mathcal{M},L)$ are globally hyperbolic manifolds equipped with a given Lagrangian. Spacetime morphisms are orientation- and time-orientation-preserving isometric embeddings $f:\mathcal M_0\to\mathcal M_1$ with open causally convex image, compatible with the Lagrangians (up to the usual equivalence by boundary terms). For a functional on $\mathcal M_0$,
\[
 (f_*F)(\Phi_1)=F(\Phi_1\circ f),\qquad
 \alpha_f(S_0(F))=S_1(f_*F).
\]
For compactly supported cutoffs, compatibility means
$L_1(f_*\rho)(\Phi_1)=L_0(\rho)(\Phi_1\circ f)$, where $f_*\rho$ is extension by zero. We also use the following changes of dynamics, with the algebra-map directions specified below:
\begin{itemize}
 \item Admissible invertible affine field redefinitions $u$ on configurations, acting by $(u^*L)(\rho)(\Phi)=L(\rho)(u\Phi)$.
 \item Retarded interactions $I_+$ with past-compact support, changing $L$ to $L+I_+$.
 \item Advanced interactions $I_-$ with future-compact support, changing $L$ to $L+I_-$.
\end{itemize}
For noncompact interactions these maps require local cutoff constructions. We use compactly supported interactions below. We include the full set of elementary morphisms for completeness, but only the latter two are important for us.

The full dynamical C*-algebra construction is detailed in \cite{Buchholz_2020}. In brief, the algebra is based on the free group $\mathfrak{G}(\mathcal{M},L)$ generated by unitaries $S(F)$ where $F\in \Floc(\mathcal{M},L)$ is real, modulo the relations (ii) and (iii) below. The normalisation (i), which involves the scalars $e^{ic}$, is imposed in the corresponding group algebra \cite[Sec.~3]{Buchholz_2020}:
\begin{enumerate}[(i)]
\item \textbf{(Normalisation).} Let $c \in \mathbb{R}$ and consider the constant functional $c$. Then $$S(c)=e^{ic}\mathbf{1},$$ where $\mathbf{1}$ is the algebra unit.
\item \textbf{(Causal Factorisation).} Let $G\in\Floc(\mathcal{M},L)$ and $F^-,F^+\in\Floc(\mathcal{M},L+G)$, and suppose the spacetime support of the functional $F^+$ is later than that of $F^-$ with respect to $L+G$, i.e.\ $\supp F^+\cap J^-_{L+G}(\supp F^-)=\emptyset$ (cf.\ \cite[Sec.~3]{kinetic} and \cite[Axiom~1]{brunetti2022unitary}). Then, \[S(F^++G+F^-)=S(F^++G)S(G)^{-1}S(G+F^-).\]
\item \textbf{(Dynamical Law).} Let $F\in \Floc(\mathcal{M},L)$ and $\Phi_0 \in \mathcal{E}_c$. Then 
$$S(F)=S(F^{\Phi_0}+\delta L(\Phi_0)),$$
where $F^{\Phi_0}$ is the local field redefinition defined by:
$$
F^{\Phi_0}(\Phi)\doteq F(\Phi+\Phi_0)\, ,
$$
and $$\delta L(\Phi_0)\doteq L(\rho)^{\Phi_0}-L(\rho),$$
where $\rho\in\mathscr{D}(\mathcal{M})$ equals one on a neighbourhood of $\supp\Phi_0$; by the additivity and support properties of $L$, $\delta L(\Phi_0)$ does not depend on this choice. This is the dynamical relation in the on-shell form of \cite[Axiom~2]{brunetti2022unitary}.
\item \textbf{(Symmetries).}  Let $\Gc_c(\mathcal{M})$ be the group of compactly supported symmetry transformations $\gamma=(u,\kappa)$ of \cite[Def.~5.1]{brunetti2022unitary}, where $\kappa$ is a compactly supported diffeomorphism of $\mathcal{M}$ and $u\in C^\infty_c(\mathcal{M},\mathrm{Aff}(\mathbb{R}^2))$ is a compactly supported affine field redefinition whose linear part $A$ satisfies $A^TA=a^2\mathbf{1}$ with a positive function $a$, i.e.\ is a rescaling composed with a rotation of $(\varphi,\psi)$. It acts on $\Floc(\mathcal{M},L)$ by
\[
 \gamma_LF\doteq\delta_\gamma L+\gamma_*F,\qquad \delta_\gamma L\doteq(\gamma_*L)(f)-L(f),
\]
where $\gamma_*F$ is the transformed functional and $f\in\mathscr{D}(\mathcal{M})$ with $f\equiv1$ on $\supp\gamma$ \cite[eqs.~(5.10), (5.25)]{brunetti2022unitary}. Let $\mathfrak{Z}(\mathcal{M},L)$ be the set of cocycles, i.e.\ of maps $z\colon\gamma\mapsto z_\gamma$ from $\Gc_c(\mathcal{M})$ to the renormalisation group $\mathscr{R}(\mathcal{M},L)$ of \cite[Def.~4.2]{brunetti2022unitary} with $z_e=\mathrm{id}$, $\supp z_\gamma\subseteq\supp\gamma$ and $z_{\gamma_1\gamma_2}=z_{\gamma_2}\circ(\gamma_2)_L^{-1}\circ z_{\gamma_1}\circ(\gamma_2)_L$ \cite[eq.~(5.26)]{brunetti2022unitary}. A representation $\pi$ of $\mathfrak{A}(\mathcal{M},L)$ satisfies the \emph{unitary anomalous Master Ward Identity} (unitary AMWI) if there exists some $z\in\mathfrak{Z}(\mathcal{M},L)$ such that
$$\pi\circ S\circ\gamma_L=\pi\circ S\circ z_\gamma,\qquad \gamma\in\Gc_c(\mathcal{M}),$$
as maps on $\Floc(\mathcal{M},L)$. For a given $z\in\mathfrak{Z}(\mathcal{M},L)$, let $I_z$ be the intersection of the kernels of all representations of $\mathfrak{A}(\mathcal{M},L)$ that satisfy the unitary AMWI with this $z$, and let
$$\mathfrak{A}(\mathcal{M},L,z)\doteq\mathfrak{A}(\mathcal{M},L)/I_z ,$$
with the net $\mathcal{O}\mapsto\mathfrak{A}(\mathcal{O},L,z)$ of the images of the local algebras $\mathfrak{A}(\mathcal{O},L)$. The C*-algebra $\mathfrak{A}(\mathcal{M},L,z)$ is generated by the unitaries $S_z(F)\doteq S(F)+I_z$, $F\in\Floc(\mathcal{M},L)$.

\end{enumerate}
The group algebra is the complex linear span of the group elements, with multiplication inherited from the group, and its universal C*-completion subject to (i) is the dynamical C*-algebra $\mathfrak{A}(\mathcal{M},L)$ \cite{Buchholz_2020}.

The above procedure describes the transformation of the objects of $\mathfrak{Loc}$ under $\mathfrak{A}$. The restriction to open, causally convex regions of spacetime $\mathcal{O} \subseteq \mathcal{M}$ provides the typical picture of the functor providing an algebra of local observables.

While embeddings and field redefinitions act on the functionals labelling the generators, as $\alpha_f$ above, the retarded and advanced interaction morphisms are rather more subtle---they correspond to the retarded and advanced Bogoliubov operators. 

For a compact interaction $I$, for instance a coupling functional, put $\mathcal A_0=\mathfrak A(\mathcal M,L_0)$ and $\mathcal A_I=\mathfrak A(\mathcal M,L_0+I)$, with generators $S_0(F)$ and $S_I(F)$. The retarded and advanced maps are defined as follows
\begin{align}
	r_I:\mathcal A_I\longrightarrow\mathcal A_0,
	&\quad S_I(F)\longmapsto S_0(I)^{-1}S_0(I+F),\label{eq:rI}\\
	a_I:\mathcal A_I\longrightarrow\mathcal A_0,
	&\quad S_I(F)\longmapsto S_0(I+F)S_0(I)^{-1}.\label{eq:aI}
\end{align}
With the cocycle $z^I_\gamma(F)\doteq z_\gamma(F+I)-I$, the maps $r_I$ and $a_I$ induce isomorphisms $\mathfrak{A}(\mathcal{M},L_0+I,z^I)\to\mathfrak{A}(\mathcal{M},L_0,z)$ \cite[Def.~4.5, Prop.~5.5]{brunetti2022unitary}, related by $a_I(X)=S_0(I)\,r_I(X)\,S_0(I)^{-1}$, i.e.\ $a_I=\mathrm{Ad}\,S_0(I)\circ r_I$. In this way the net of $L_0+I$ is accommodated in that of $L_0$, as the algebra of the relative S-operators $S_0(I)^{-1}S_0(I+F)$.
\begin{remark}
	Note that the inverse maps to \eqref{eq:rI} and \eqref{eq:aI} use the interaction $-I$ relative to the background $L_0+I$, not relative to $L_0$. In particular, $S_0(-I)$ must not be identified with $S_0(I)^{-1}$.
\end{remark}
Some remarks about the motivation behind the relations are in place.
\begin{remark}
	Taking $F=0$ gives $S(\delta L(\Phi_0))=\mathbf{1}$. Hence (iii) gives the relation $S(F)\allowbreak S(\delta L(\Phi_0))=S(\delta L(\Phi_0))S(F)=S(F^{\Phi_0}+\delta L(\Phi_0))$ of \cite{Buchholz_2020}, and the algebra considered here is the quotient of the off-shell algebra of \cite{Buchholz_2020} by the relations $S(\delta L(\Phi_0))=\mathbf{1}$, called the on-shell algebra in \cite[Rem.~2.2]{brunetti2022unitary}. In particular, identities derived in \cite{Buchholz_2020} for the off-shell algebra hold in it.
\end{remark}

\begin{remark}
	Note that $\mathfrak{A}(\mathcal{M},L,z)$ is the universal C*-algebra for the relations (i)--(iii), together with the relations $S(\gamma_LF)=S(z_\gamma(F))$ of (iv). It is again the universal C*-algebra of a group. In the following we fix a cocycle $z$ and use $\mathfrak{A}(\mathcal{M},L,z)$ as the dynamical C*-algebra; we write $\mathfrak{A}(\mathcal{M},L)$ and $S(F)$ for $\mathfrak{A}(\mathcal{M},L,z)$ and $S_z(F)$ when the cocycle need not be displayed.
\end{remark}
We illustrate the abstract concepts introduced above with a simple example.
\begin{definition}[Weyl operators and Weyl subalgebra]\label{def:weyl}
Let $L$ be a \emph{quadratic} Lagrangian, with Dirac propagator $\Delta^D$ and Pauli--Jordan function $\Delta$ (Definition~\ref{def:green}). For $f\in\mathscr{D}(\mathcal{M},\mathbb{R}^2)$, we define the \emph{affine functional} $F_f$ and the \emph{Weyl operator} $W(f)\in\mathfrak{A}(\mathcal{M},L)$ as
\[
F_f\doteq\Phi(f)+\tfrac12\langle f,\Delta^Df\rangle ,\qquad W(f)\doteq S(F_f)=e^{\frac{i}{2}\langle f,\Delta^Df\rangle}\,S(\Phi(f)),
\]
where the last equality holds by (i) and (ii). The \emph{Weyl subalgebra} $\mathfrak{W}(\mathcal{M},L)$ is the C*-subalgebra of $\mathfrak{A}(\mathcal{M},L)$ generated by $\{W(f):f\in\mathscr{D}(\mathcal{M},\mathbb{R}^2)\}$, and, for open $\mathcal{O}\subseteq\mathcal{M}$, $\mathfrak{W}(\mathcal{O},L)$ is the C*-subalgebra generated by the $W(f)$ with $\supp f\subseteq\mathcal{O}$.
\end{definition}
For $f,g\in\mathscr{D}(\mathcal{M})$ we write $f\oplus g\doteq(f,g)\in\mathscr{D}(\mathcal{M},\mathbb{R}^2)$, so that $\Phi(f\oplus g)=\varphi(f)+\psi(g)$. When the Lagrangian has to be displayed we write $W_L(f)$, in particular $W_0(f)$ and $W_I(f)$ for $L_0$ and $L_I=L_0+I$; we write $\mathfrak{W}(\mathcal{O})$ when $L$ is clear from the context.

The Weyl operators satisfy \cite[Sec.~4]{Buchholz_2020}
\begin{align}
W(Pf)&=\mathbf{1}\quad\text{(by (iii), since $W(Pf)=S(\delta L(f))$)}, \\
W(f)W(g)&=e^{\frac{-i}{2}\langle f, \Delta g \rangle}W(f+g), \\
W(f)^*&=W(-f),
\end{align}
for $f,g\in\mathscr{D}(\mathcal{M},\mathbb{R}^2)$. Since $\Delta Ph=0$ for $h\in\mathscr{D}(\mathcal{M},\mathbb{R}^2)$, the first two relations give $W(f+Ph)=W(f)$, so $W(f)$ depends only on the class $[f]$ of $f$ in $\mathscr{D}(\mathcal{M},\mathbb{R}^2)/P\mathscr{D}(\mathcal{M},\mathbb{R}^2)$. By the exactness of the sequence after \eqref{eq:Sol}, $\sigma([f],[g])\doteq\langle f,\Delta g\rangle$ is a non-degenerate symplectic form on this space, and, by the uniqueness of the CCR algebra \cite[Thm.~4.2.9]{BGP2007}, $\mathfrak{W}(\mathcal{M},L)$ is the Weyl (CCR) algebra of $\big(\mathscr{D}(\mathcal{M},\mathbb{R}^2)/P\mathscr{D}(\mathcal{M},\mathbb{R}^2),\sigma\big)$. In perturbation theory, $S(F_f)$ is the $\star$-exponential of the smeared field, and the affine term $\frac12\langle f,\Delta^Df\rangle$ is exactly the phase that relates it to the time-ordered exponential of $\Phi(f)$; see Section~\ref{subsubsec:linobs}.

\begin{proposition}\label{decoupling}
    Let $L=L^{(\varphi)}+L^{(\psi)}$ be a decoupled Lagrangian (Definition~\ref{def:decoupled}) with $L^{(\varphi)}$ and $L^{(\psi)}$ quadratic in the respective fields. Then $S(F_S+F_P)=S(F_S)S(F_P)=S(F_P)S(F_S)$ for all affine functionals $F_S$ of $\varphi$ and $F_P$ of $\psi$, already in the algebra defined by the relations (i)--(iii). In terms of the Weyl operators, $W(f\oplus g)=W(f\oplus0)\,W(0\oplus g)=W(0\oplus g)\,W(f\oplus0)$ for all $f,g\in\mathscr{D}(\mathcal{M})$, since $\Delta^D$ is block diagonal and hence $F_{f\oplus g}=F_{f\oplus0}+F_{0\oplus g}$.
\end{proposition}

\begin{figure}[ht]
\centering
\begin{tikzpicture}[scale=1.0,>=Stealth,font=\small]
  \def\SigOne{plot[domain=0:11,samples=60,smooth] (\x,{1.5+0.12*sin(\x*45)})}
  \def\SigTwo{plot[domain=0:11,samples=60,smooth] (\x,{2.6+0.12*sin(\x*45+60)})}
  \coordinate (gL) at (5.503,4.821);
  \coordinate (gR) at (6.897,4.821);
  \begin{scope}
    \clip (0,0) rectangle (11,6.8);
    \begin{scope}
      \clip \SigOne -- (11,6.8) -- (0,6.8) -- cycle;
      \begin{scope}
        \clip \SigTwo -- (11,0) -- (0,0) -- cycle;
        \fill[orange!45] (gL) -- (0.682,0) -- (11.718,0) -- (gR) -- cycle;
      \end{scope}
    \end{scope}
    \draw[densely dashed,gray] (gL) -- (0.682,0);
    \draw[densely dashed,gray] (gR) -- (11,0.718);
  \end{scope}
  \draw[thick] \SigOne; \node[left] at (0,1.5) {$\Sigma_1$};
  \draw[thick] \SigTwo; \node[left] at (0,2.704) {$\Sigma_2$};
  \filldraw[fill=red!25,draw=red!70!black,thick] (2.8,5.3) ellipse (0.9 and 0.5);
  \node at (2.8,5.3) {$\supp f$};
  \filldraw[fill=green!25,draw=green!45!black,thick] (6.2,4.6) ellipse (0.8 and 0.45);
  \node at (6.2,4.6) {$\supp g$};
  \node[orange!60!black,fill=orange!45,inner sep=1pt] at (6.2,2.05) {$\supp g'$};
  \node[anchor=west] at (11.6,4.6) {$\chi=1$};
  \node[anchor=west] at (11.6,0.7) {$\chi=0$};
  \draw[->] (-1.2,0.3) -- (-1.2,6.3) node[above] {$t$};
\end{tikzpicture}
\caption{Spacetime diagram indicating the supports of the functions involved in the proof of Proposition~\ref{decoupling}.}\label{fig:decoupling}
\end{figure}
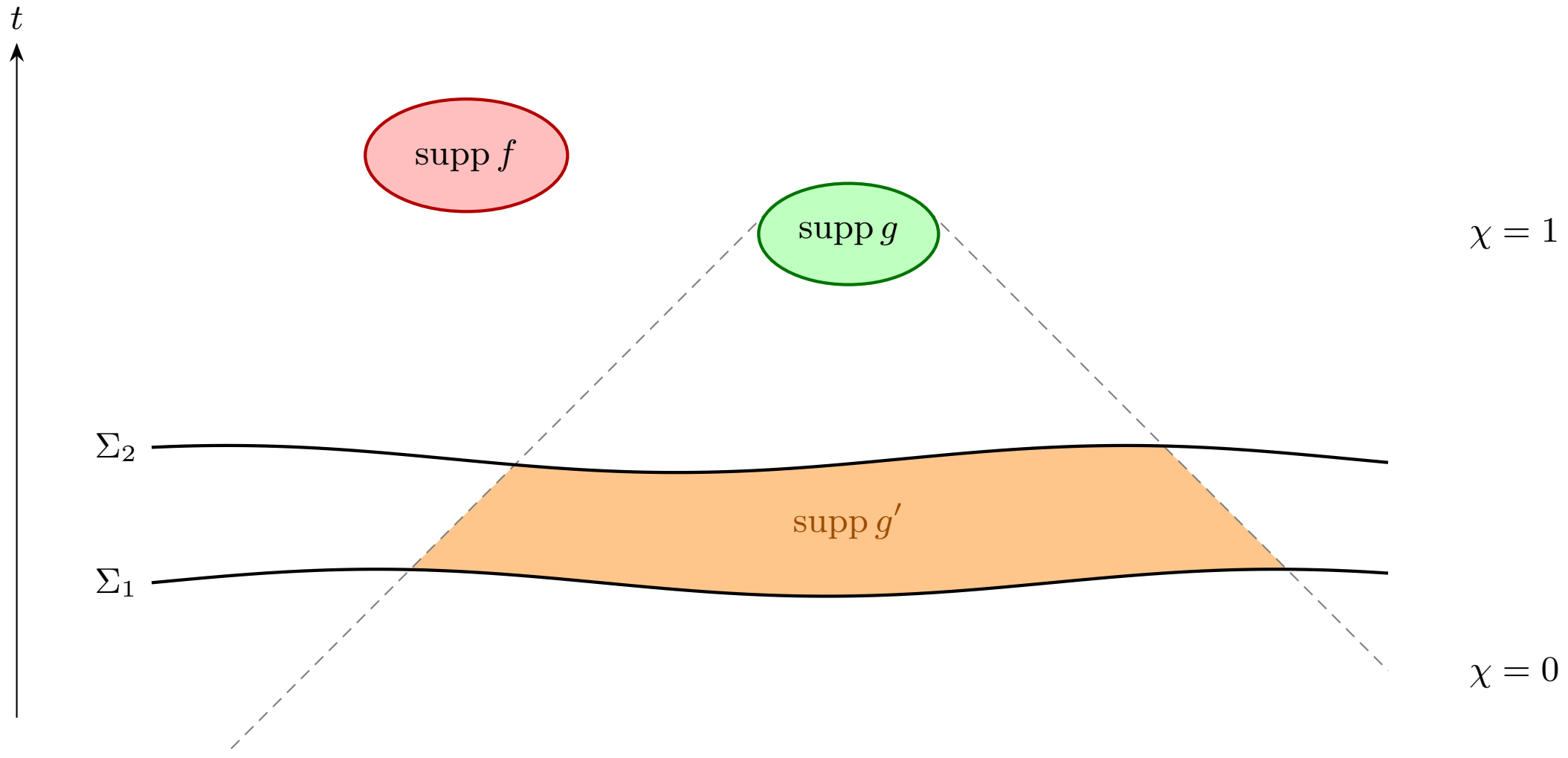

\begin{proof}
    It suffices to check the \emph{smeared field} observables $\varphi(f)$ and $\psi(g)$, since constants factor out by (i) and (ii). Since $L$ is decoupled, we have equation of motion operators $P_{\varphi/\psi}$ for each individual scalar field, with retarded and advanced Green functions $\Delta^{R/A}_{\varphi/\psi}$ (Definition~\ref{def:green}). Choose Cauchy surfaces $\Sigma_1,\Sigma_2$ of $\mathcal{M}$ with $\Sigma_2\subseteq I^+(\Sigma_1)$ and $\supp f\cup\supp g\subseteq I^+(\Sigma_2)$, and a smooth function $\chi$ with $\chi=0$ on $J^-(\Sigma_1)$ and $\chi=1$ on $J^+(\Sigma_2)$, see Figure~\ref{fig:decoupling}. Let $g' = g-P_\psi k$ where $k=(1-\chi)\Delta^R_\psi g+ \chi \Delta^A_\psi g$. Then by construction, $\supp f$ is later than $\supp g'$: indeed, $(1-\chi)\Delta^R_\psi g=0$, so $k=\chi\Delta^A_\psi g$ has compact support, and $g'=-[P_\psi,\chi]\Delta^A_\psi g$, with $[P_\psi,\chi]u\doteq P_\psi(\chi u)-\chi P_\psi u$, is supported in $J^+(\Sigma_1)\cap J^-(\Sigma_2)$, whose causal past does not meet $\supp f$.

    We compute for the compactly supported field configuration $\Phi_0\doteq(0,-k)$ the difference:
    \begin{equation}
        \delta L(\Phi_0)(\Phi)=-\psi(P_\psi k)+\underbrace{\frac{1}{2} \langle k,P_\psi k \rangle}_{c},
    \end{equation}
    whereas the field shift is found to be:
    \begin{equation}
        \psi(g)^{\Phi_0}=\psi(g)-\langle g,k \rangle.
    \end{equation}
    Defining $\tilde{c} \doteq c-\langle g,k \rangle$, we find (since the field $\varphi$ is untouched by the above):
    \begin{align}
        S(\varphi(f)+\psi(g)) &= S\big((\varphi(f)+\psi(g))^{\Phi_0}+\delta L(\Phi_0)\big) \\
        &=S(\varphi(f)+\psi(g')+\tilde{c}) \\
        &= e^{i \tilde{c}}S(\varphi(f))S(\psi(g')) \\
        &= S(\varphi(f))S(\psi(g)),
    \end{align}
    where the equalities follow from the relations imposed on the dynamical C*-algebra: the first and the last one from the on-shell dynamical law (iii), since $e^{i\tilde c}S(\psi(g'))=S(\psi(g)^{\Phi_0}+\delta L(\Phi_0))=S(\psi(g))$, and the third from (i) and (ii). Repeating the argument with the roles of $f$ and $g$ reversed allows us to conclude the intended result.
\end{proof}

%% file: part2.tex
    \section{Measurement schemes}\label{sec:measurement}
Turning now to measurement schemes, we recall some of the fundamental notions of the FV framework. For a more complete review, see the encyclopedia entry \cite{fewster2024measurementquantumfieldtheory} or the original paper \cite{fewster2020quantum}. The fundamental principle is that measurements on a target QFT of interest (henceforth referred to as \emph{the system}) are made through interacting with another QFT (known as \emph{the probe}), which is controlled by an experimenter. The experimenter is assumed to have access to the probe in the sense that they can get classical information from the probe system.
\subsection{Background on the FV framework}\label{subsec:FV}
In general, both the system and the probe QFTs are described by functors from \emph{regions} (open, causally convex subsets of the background spacetime $\mathcal{O} \subseteq \mathcal{M}$) to some category of $*$-algebras. These functors must satisfy a number of relations, namely if $\mathcal{A}$ is such a functor:

\begin{enumerate}[(I)]
\item \textbf{(Isotony).} If regions $\mathcal{O}_1,\mathcal{O}_2\subseteq \mathcal{M} $ are such that $\mathcal{O}_1\subseteq\mathcal{O}_2$ then we have the corresponding inclusion of algebras $\mathcal{A}(\mathcal{O}_1) \subseteq \mathcal{A}(\mathcal{O}_2).$
\item \textbf{(Einstein Causality).} If regions $\mathcal{O}_1,\mathcal{O}_2$ are \emph{spacelike separated}, then every element of $\mathcal{A}(\mathcal{O}_1)$ commutes with every element of $\mathcal{A}(\mathcal{O}_2)$, i.e. $[\mathcal{A}(\mathcal{O}_1),\mathcal{A}(\mathcal{O}_2)]=\{0\}.$
\item \textbf{(Time-slice Property).} If $\mathcal{O}_1\subset\mathcal{O}_2$ and $\mathcal{O}_1$ contains a Cauchy hypersurface $\Sigma$ of a region $\mathcal{O}_2$, then $\mathcal{A}(\mathcal{O}_1)=\mathcal{A}(\mathcal{O}_2).$
\item \textbf{(Haag Property).} Let $\mathcal{K}$ be a compact set contained in a connected region $\mathcal{O}$, and let $a\in\mathcal{A}(\mathcal{M})$ commute with every element of $\mathcal{A}(\mathcal{N})$ for every region $\mathcal{N}\subseteq\mathcal{K}^\perp\doteq\mathcal{M}\setminus J(\mathcal{K})$, the causal complement of $\mathcal{K}$. Then $a\in\mathcal{A}(\mathcal{O})$ \cite[Sec.~2]{fewster2020quantum}.
\end{enumerate}
\begin{remark}The dynamical C*-algebra as a net of local algebras was shown to satisfy the first two properties in \cite{Buchholz_2020}. For non-linear interactions the time-slice property requires an additional argument. The unitary AMWI, relation (iv) of Section~\ref{sec:dyn_Cstar}, supplies such a result under the hypotheses of \cite{brunetti2022unitary}. It is related to compactly supported point transformations and affine field redefinitions. In Section~\ref{subsec:dynapp}, the time-slice property of the system--probe net is Proposition~\ref{prop:timeslice}, and that of the two-field nets, uncoupled and coupled, is \cite[Thm.~6.1]{brunetti2022unitary}.
\end{remark}
The system and probe QFT functors are denoted $\mathscr{S}$ and $\mathscr{P}$ respectively, corresponding to $\varphi$ and $\psi$. The \emph{uncoupled combination} of system and probe is the functor $\mathscr{U}=\mathscr{S}\otimes\mathscr{P}$, which associates to a region $\mathcal{O}$ the algebra $\mathscr{U}(\mathcal{O})\doteq\mathscr{S}(\mathcal{O})\otimes\mathscr{P}(\mathcal{O})$ where $\otimes$ denotes the $C^*$-tensor product. The interaction between system and probe is modelled by a further distinguished functor $\mathscr{C}$ which is itself a functor satisfying the above list of axioms---that is to say it defines a QFT in its own right.

The minimal assumption on the compatibility of $\mathscr{U}$ and $\mathscr{C}$ is that they induce isomorphic local algebras outside of the causal hull of a compact region of spacetime $\mathcal{K}$, called the \emph{coupling region}, interpreted as the region in which the probe is brought into contact with the system. This is captured by the commutativity of the following diagram for regions $\mathcal{O} \subseteq \mathcal{O}' \subseteq \mathcal{M} \setminus \mathcal{K}^\lozenge$:

\[\begin{tikzcd}[ampersand replacement=\&]
	\mathscr{U}(\mathcal{O}) \&\&\& \mathscr{U}(\mathcal{O'}) \\
	\\
	\\
	{\mathscr{C}(\mathcal{O})} \&\&\& {\mathscr{C}(\mathcal{O'})}
	\arrow["\alpha", from=1-1, to=1-4]
	\arrow["{\chi_{\mathcal{O}}}"', from=1-1, to=4-1]
	\arrow["\beta"', from=4-1, to=4-4]
	\arrow["{\chi_{\mathcal{O}'}}", from=1-4, to=4-4]
\end{tikzcd}\]
where $\alpha,\beta,$ are inclusion morphisms and $\chi_{\mathcal{O}}, \chi_{\mathcal{O'}}$ are the isomorphisms demonstrating equivalence. This is physically motivated---it captures, for example, the fact that in regions at spacelike separation to the coupling region, an observer is ignorant to the fact any interaction between system and probe takes place at all.

Given such a region, there are covariantly determined regions $\mathcal{M}^\pm=\mathcal{M}\setminus J^\mp(\mathcal K)$, with $\mathcal K^\lozenge=J^+(\mathcal K)\cap J^-(\mathcal K)$, forming a cover of $\mathcal{M} \setminus \mathcal{K}^\lozenge$. We call $\mathcal{M}\setminus\mathcal{K}^\lozenge$, the complement of the causal hull of the coupling region, the \emph{exterior} of $\mathcal{K}$; there the coupled and the uncoupled theory are identified, and the isomorphisms $\chi_{\mathcal{O}}$ for regions $\mathcal{O}$ contained in $\mathcal{M}^+$ or in $\mathcal{M}^-$ are called the \emph{exterior identifications}. The regions $\mathcal{M}^\pm$ induce a natural way to express observables of the coupled system in terms of late-time or early-time uncoupled observables (i.e.\ localisable in $\mathcal{M}^+$ resp. $\mathcal{M}^-$). These maps are denoted $\tau^\pm:\mathscr{U}(\mathcal{M})\rightarrow \mathscr{C}(\mathcal{M})$, with the composition $\Theta \doteq (\tau^-)^{-1}\circ \tau^+$ defining an automorphism of the uncoupled theory called the \emph{scattering morphism}. It maps late-time observables of the uncoupled combination to the corresponding early-time observable---hence corresponding to the action of the S-matrix in scattering theory.

The regions $\mathcal M^\pm$ contain Cauchy surfaces of $\mathcal M$. If $\iota_0^\pm$ and $\iota_I^\pm$ denote the inclusion maps for the uncoupled and coupled theories, the time-slice property gives
\[
 \tau^\pm=\iota_I^\pm\circ\chi_{\mathcal M^\pm}\circ(\iota_0^\pm)^{-1}.
\]
Thus the exterior identifications and the time-slice property together make $\tau^\pm$ isomorphisms.
For a probe state $\sigma$, the induced system observable is
\begin{equation}\label{eq:induced}
 \varepsilon_\sigma(B)=(\mathrm{id}_{\mathscr S}\otimes\sigma)
       \bigl(\Theta(\mathbf1\otimes B)\bigr).
\end{equation}
The constituent embeddings are $A\mapsto A\otimes\mathbf1$ and $B\mapsto\mathbf1\otimes B$. Here $\mathrm{id}_{\mathscr S}\otimes\sigma$ is the \emph{slice map} \cite[App.~B]{fewster2020quantum}, the unital completely positive map of the system--probe tensor product to the system algebra with $(\mathrm{id}_{\mathscr S}\otimes\sigma)(A\otimes B)=\sigma(B)A$. It is the partial trace over the probe in the state $\sigma$: $\omega\bigl((\mathrm{id}_{\mathscr S}\otimes\sigma)(X)\bigr)=(\omega\otimes\sigma)(X)$ for every system state $\omega$.

\subsection{Application of dynamical C*-algebras}\label{subsec:dynapp}
We now turn to focus our attention on applying the dynamical C*-algebra functor as previously described. A connection between the dynamical C*-algebras of \cite{Buchholz_2020,brunetti2022unitary} and the description of local operations and measurements was suggested as a direction for further work in \cite[Sec.~7.1]{Ruep2022}. Throughout this section $L_0=L_S+L_P$ is decoupled (Definition~\ref{def:decoupled}), $z$, $z_S$ and $z_P$ are cocycles for $L_0$, $L_S$ and $L_P$, and $I=I(\rho)\in\Floc(\mathcal{M},L_0)$ is a causally admissible (Definition~\ref{df:causally_admissible}) coupling functional supported in $\mathcal{K}$. We write $L_I=L_0+I$.

The input of a measurement scheme is a triple of dynamical C*-algebras: the system theory $\mathfrak{A}(\mathcal{M},L_S,z_S)$ and the probe theory $\mathfrak{A}(\mathcal{M},L_P,z_P)$, which are single-field theories, and the decoupled two-field theory $\mathfrak{A}(\mathcal{M},L_0,z)$. All three have the time-slice property \cite[Thm.~6.1]{brunetti2022unitary}: its proof uses relation (iv) only for compactly supported diffeomorphisms, which (iv) admits without restriction, so it applies also to the two-field theory, whose field redefinitions are restricted. They are linked by the following condition:
\begin{itemize}
\item[(E)] \emph{(Embedding of system and probe)} There are injective homomorphisms $j_S$ of $\mathfrak{A}(\mathcal{M},L_S,z_S)$ and $j_P$ of $\mathfrak{A}(\mathcal{M},L_P,z_P)$ into $\mathfrak{A}(\mathcal{M},L_0,z)$ with commuting images, such that $j_S(\mathfrak{A}(\mathcal{O},L_S,z_S))\subseteq\mathfrak{A}(\mathcal{O},L_0,z)$ for every region $\mathcal{O}$ and $j_S(S_S(F))=S_0(F)$ for every $F\in\Floc(\mathcal{M},L_0)$ that depends only on $\varphi$, and likewise for $j_P$.
\end{itemize}
We assume that the system theory is non-zero, i.e.\ that the relations (i)--(iv) for $L_S$ admit a non-trivial representation; otherwise the universal C*-algebra defined by these relations is the zero algebra. Since $j_S$ is injective, $\mathfrak{A}(\mathcal{M},L_0,z)$ is then non-zero.

\begin{definition}
For a region $\mathcal{O}$, let $\mathscr{S}(\mathcal{O})$ and $\mathscr{P}(\mathcal{O})$ be the C*-subalgebras $j_S(\mathfrak{A}(\mathcal{O},L_S,z_S))$ and $j_P(\mathfrak{A}(\mathcal{O},L_P,z_P))$ of $\mathfrak{A}(\mathcal{O},L_0,z)$, and let $\mathscr{U}(\mathcal{O})$ be the C*-algebra generated by $\mathscr{S}(\mathcal{O})\cup\mathscr{P}(\mathcal{O})$.
\end{definition}

From the universal property of the maximal tensor product it follows that $j_S$ and $j_P$ combine to a homomorphism
\[
 \iota_{\mathcal{O}}\colon\mathfrak{A}(\mathcal{O},L_S,z_S)\otimes_{\max}\mathfrak{A}(\mathcal{O},L_P,z_P)\to\mathfrak{A}(\mathcal{M},L_0,z),
 \qquad A\otimes B\mapsto j_S(A)\,j_P(B),
\]
whose image is $\mathscr{U}(\mathcal{O})$. The net $\mathscr{U}$ has the time-slice property, as shown in the following proposition.
\begin{proposition}[Time-slice for the uncoupled theory]\label{prop:timeslice}
Assume (E). Then $\mathscr{U}(\mathcal{N})=\mathscr{U}(\mathcal{M})$ for every causally convex, globally hyperbolic neighbourhood $\mathcal{N}$ of a Cauchy surface of $\mathcal{M}$.
\end{proposition}
\begin{proof}
By \cite[Thm.~6.1]{brunetti2022unitary}, applied to the one-component theory with Lagrangian $L_S$ and cocycle $z_S$, we have $\mathfrak{A}(\mathcal{N},L_S,z_S)=\mathfrak{A}(\mathcal{M},L_S,z_S)$. Applying $j_S$ gives $\mathscr{S}(\mathcal{N})=\mathscr{S}(\mathcal{M})$, and in the same way $\mathscr{P}(\mathcal{N})=\mathscr{P}(\mathcal{M})$. Since $\mathscr{U}(\mathcal{O})$ is generated by $\mathscr{S}(\mathcal{O})\cup\mathscr{P}(\mathcal{O})$, it follows that $\mathscr{U}(\mathcal{N})=\mathscr{U}(\mathcal{M})$.
\end{proof}
\begin{remark}[Condition (E)]\label{rem:E}

Condition (E) remains an assumption for the full dynamical algebras: commutation of $\varphi$-only and $\psi$-only generators with overlapping supports is not known to follow from (i)--(iv). The unitary AMWI admits no diffeomorphisms or rescalings acting on just one component. Since the two-field algebra is universal, the required commutation must hold in every representation. For quadratic $L_S,L_P$ and affine generators, it follows from Proposition~\ref{decoupling}; Remark~\ref{rem:WeylA1A2} verifies (E) for the Weyl subalgebras of the model in Section~\ref{Example}.

The single-field and two-field classes differ. A kinetic perturbation in $\Floc(\mathcal{M},L_0)$ changes the metric for both components \cite[Sec.~2.1]{brunetti2022unitary}. Thus $\varphi$-only functionals in this class have no kinetic part, whereas $\Floc(\mathcal{M},L_S)$ also contains kinetic perturbations of $\varphi$ alone. For such an $F$, $S_0(F)$ is not defined. The image $j_S(S_S(F))$ must still be local and satisfy the single-field relations with the other images. For example, relation (iv) identifies $S_S(\delta_\gamma L_S+\gamma_*F')$ with $S_S((z_S)_\gamma(F'))$. This constrains the images of kinetic terms induced by diffeomorphisms and rescalings, but need not determine them for general metric perturbations. Hence $\mathscr{S}(\mathcal{O})$ may be larger than the C*-algebra generated by the $\varphi$-only $S_0(F)$ with $\supp F\subseteq\mathcal{O}$.

An alternative formulation would involve modifying the dynamical C*-algebra axioms to allow for independent metric perturbation. We will address this possibility in our future work.
\end{remark}

From now on we assume (E). The independence of system and probe is expressed by the following condition. It is not a standing assumption; it is used in Proposition~\ref{prop:prepE}, where preparation maps are constructed.
\begin{itemize}
\item[(A1)] \emph{(Independence)} The homomorphism $\iota_{\mathcal{M}}$ is injective.

\end{itemize}
By (A1), multiplication gives an isomorphism $\mathscr{S}(\mathcal{M})\otimes_{\max}\mathscr{P}(\mathcal{M})\to\mathscr{U}(\mathcal{M})$, $A\otimes B\mapsto AB$; in particular, $\mathscr{S}(\mathcal{M})\cap\mathscr{P}(\mathcal{M})=\mathbb{C}\mathbf{1}$. 
 Hence, for all states $\omega$ of $\mathscr{S}(\mathcal{M})$ and $\sigma$ of $\mathscr{P}(\mathcal{M})$ the product $\omega\otimes\sigma$ is a state of $\mathscr{U}(\mathcal{M})$. 

Thus (E) and (A1) give independence in the product sense. For comparison with other independence conditions, see \cite[Sec.~2.3]{Ruep2022} and \cite{Summers1990}. Assumption (A1) is global: $\iota_{\mathcal{O}}$ need not be injective for a general region $\mathcal{O}$, because maximal tensor products do not in general preserve inclusions, but local injectivity is not used here.

\begin{remark}
Since $\iota_{\mathcal{M}}$ is unital and its target is non-zero, (A1) holds if $\mathfrak{A}(\mathcal{M},L_S,z_S)\otimes_{\max}\mathfrak{A}(\mathcal{M},L_P,z_P)$ is simple. Simplicity is not known for general on-shell dynamical algebras, so (A1) has to be assumed where it is used. Section~\ref{subsec:sectors} generalises it by working in a common superselection sector.
\end{remark}

The uncoupled theory of the measurement scheme is the two-field net $\mathcal{O}\mapsto\mathfrak{A}(\mathcal{O},L_0,z)$. In the following we abbreviate
\[
 \mathfrak{A}_0(\mathcal{O})\doteq\mathfrak{A}(\mathcal{O},L_0,z),\qquad
 \mathfrak{A}_S(\mathcal{O})\doteq\mathfrak{A}(\mathcal{O},L_S,z_S),\qquad
 \mathfrak{A}_P(\mathcal{O})\doteq\mathfrak{A}(\mathcal{O},L_P,z_P).
\]
The net $\mathfrak{A}_0$ contains the system--probe net $\mathscr{U}$ as a subnet. In general this subnet could be proper: $\mathfrak{A}(\mathcal{M},L_0,z)$ is generated by the $S_0(F)$ of all $F\in\Floc(\mathcal{M},L_0)$, including those that mix $\varphi$ and $\psi$, and a decoupled Lagrangian does not by itself give a tensor factorisation of this algebra. 

We take as coupled theory the dynamical net of the coupled Lagrangian,
\[
\Ocal\mapsto \mathscr{C}_I(\mathcal{O})\doteq\mathfrak{A}(\mathcal{O},L_I,z^I)
\]
with the cocycle $z^I$ defined as before. The maps $r_I$ and $a_I$ are isomorphisms of $\mathscr{C}_I(\mathcal{M})$ onto $\mathfrak{A}(\mathcal{M},L_0,z)$.

For $\supp F^{\pm}\subseteq\mathcal{M}^{\pm}$, causal factorisation gives the identifications
\begin{equation}\label{eq:exterior}
 r_I(S_I(F^-))=S_0(F^-),\qquad
 a_I(S_I(F^+))=S_0(F^+).
\end{equation}
They extend to all regions in the exterior of $\mathcal{K}$, and the coupled net has the properties (I)--(III) of Section~\ref{subsec:FV}, as shown below. The Haag property (IV) is a separate assumption (Section~\ref{Example}).
\begin{proposition}[Coupled net]\label{prop:couplednet}
Let $I$ have no kinetic part, i.e.\ let $I$ be of the form \eqref{eq:Floc-pot} with $h_0$ and $h_1$ supported in $\mathcal{K}$. Then:
\begin{enumerate}[(a)]
\item The net $\mathscr{C}_I$ satisfies isotony and Einstein causality, and $\mathscr{C}_I(\mathcal{N})=\mathscr{C}_I(\mathcal{M})$ for every causally convex, globally hyperbolic neighbourhood $\mathcal{N}$ of a Cauchy surface of $\mathcal{M}$.
\item For every region $\mathcal{O}\subseteq\mathcal{M}\setminus\mathcal{K}^\lozenge$ there is a unique isomorphism $\chi_{\mathcal{O}}\colon\mathfrak{A}(\mathcal{O},L_0,z)\to\mathscr{C}_I(\mathcal{O})$ such that $\chi_{\mathcal{O}}(S_0(F))=S_I(F)$ for all $F\in\Floc(\mathcal{M},L_0)$ with $\supp F\subseteq\mathcal{O}$. These isomorphisms make the diagram of Section~\ref{subsec:FV} commute, and $\chi_{\mathcal{O}}$ is the restriction of $r_I^{-1}$ if $\mathcal{O}\subseteq\mathcal{M}^-$ and of $a_I^{-1}$ if $\mathcal{O}\subseteq\mathcal{M}^+$.
\end{enumerate}
\end{proposition}
\begin{proof}

Since $I$ has no kinetic part, $L_I$ and $L_0$ have the same metric and $\Floc(\mathcal{M},L_I)=\Floc(\mathcal{M},L_0)$. For (a), isotony follows from the definition, Einstein causality from (ii), and the time-slice property from \cite[Thm.~6.1]{brunetti2022unitary}, applied to $L_I$ and $z^I$.

For (b), fix a compact $C\subseteq\mathcal{O}$. Causal convexity and $\mathcal{O}\cap\mathcal{K}^\lozenge=\emptyset$ imply
\[
 \mathcal{K}\cap J^+(C)\cap J^-(C)=\emptyset.
\]
Choose a smooth cutoff equal to one near $\mathcal{K}\cap J^-(C)$ and zero near $\mathcal{K}\cap J^+(C)$. Multiplying the integrand of $I$ by this cutoff and its complement gives admissible functionals $I_-,I_+$ with $I=I_-+I_+$ and
\[
 \supp I_-\cap J^+(C)=\emptyset=\supp I_+\cap J^-(C).
\]
For $\supp F\subseteq C$, two applications of causal factorisation give
\begin{equation}\label{eq:exterior-general}
 r_I(S_I(F))=S_0(I)^{-1}S_0(I+F)
 =S_0(I_-)^{-1}S_0(F)S_0(I_-).
\end{equation}
Thus $S_0(F)\mapsto S_I(F)$ on these generators is the restriction of the global isomorphism $r_I^{-1}\circ\mathrm{Ad}\,S_0(I_-)^{-1}$. On the C*-algebra they generate, it is therefore isometric and independent of the cutoff.

These maps agree as $C$ increases. The corresponding algebras form a directed family with dense union in $\mathfrak{A}(\mathcal{O},L_0,z)$, so the maps extend to an isometric homomorphism $\chi_{\mathcal{O}}$. Its closed range contains the generators of $\mathscr{C}_I(\mathcal{O})$, hence it is onto. The generator assignment also gives uniqueness and compatibility with inclusions of regions. Finally, \eqref{eq:exterior} identifies $\chi_{\mathcal{O}}$ with the restriction of $r_I^{-1}$ when $\mathcal{O}\subseteq\mathcal{M}^-$, and of $a_I^{-1}$ when $\mathcal{O}\subseteq\mathcal{M}^+$.

\end{proof}
 With $\mathfrak{A}_0$ as the uncoupled combination, Proposition~\ref{prop:couplednet} identifies the FV maps as
\[
 \tau^-=r_I^{-1},\qquad
 \tau^+=a_I^{-1},
\]
which are isomorphisms of $\mathfrak{A}_0(\mathcal{M})$ onto $\mathscr{C}_I(\mathcal{M})$. The scattering morphism is therefore the composition
\begin{equation}\label{eq:rce_chain}
 \mathfrak{A}_0(\mathcal{M})
 \xrightarrow{\ a_I^{-1}\ }\mathscr{C}_I(\mathcal{M})
 \xrightarrow{\ r_I\ }\mathfrak{A}_0(\mathcal{M}),
\end{equation}
and hence
\begin{equation}\label{eq:Theta-dyn}
 \Theta=r_I\circ a_I^{-1},\qquad
 \Theta(X)=S_0(I)^{-1}XS_0(I).
\end{equation}
This is an inner automorphism of the two-field algebra $\mathfrak{A}_0(\mathcal{M})$. It is the relative Cauchy evolution of \cite[Sec.~6]{brunetti2022unitary}, in the convention of \cite[Sec.~3.1]{fewster2020quantum}. It fixes $\mathfrak{A}_0(\mathcal{O})$, and in particular $\mathscr{U}(\mathcal{O})$, pointwise for $\mathcal{O}\subseteq\mathcal{K}^{\perp}$ by causal factorisation. 

Note that Proposition~\ref{prop:couplednet} excludes couplings with a kinetic part: for these, a splitting of $I$ as in its proof need not exist \cite[Sec.~3]{brunetti2022unitary}, and the classes of generators of $L_0$ and $L_I$ differ.

\begin{remark}[Algebraic asymptotic completeness]\label{rem:AC}
The scattering morphism need not map the system--probe algebra $\mathscr{U}(\mathcal{M})$ into itself. One has $\Theta(\mathscr{U}(\mathcal{M}))=\mathscr{U}(\mathcal{M})$ if and only if the incoming and outgoing coupled system--probe algebras agree,
\begin{equation}\label{eq:normalises-U}
 a_I^{-1}\bigl(\mathscr{U}(\mathcal{M})\bigr)=r_I^{-1}\bigl(\mathscr{U}(\mathcal{M})\bigr),
 \qquad\text{equivalently}\qquad
 S_0(I)^{-1}\mathscr{U}(\mathcal{M})S_0(I)=\mathscr{U}(\mathcal{M}).
\end{equation}
We refer to \eqref{eq:normalises-U} as \emph{algebraic asymptotic completeness}. The name is taken from scattering theory, where asymptotic completeness states that the ranges of the incoming and outgoing M\o ller operators coincide. Here $r_I^{-1}$ on $\mathcal{M}^-$ and $a_I^{-1}$ on $\mathcal{M}^+$ play the role of the M\o ller operators, and \eqref{eq:normalises-U} states that every outgoing system or probe observable of the coupled theory lies in the C*-algebra generated by the incoming ones, and conversely.

Algebraic asymptotic completeness holds if $\mathscr{U}(\mathcal{M})=\mathfrak{A}_0(\mathcal{M})$, and it holds for the Weyl subalgebras of the model of Section~\ref{Example} (Remark~\ref{rem:WeylA1A2}). It does not follow from the time-slice property of the two-field nets, since an automorphism of the two-field algebra need not preserve a given proper subalgebra. 

It would be a necessary condition if we were to adopt verbatim the framework of Section~\ref{subsec:FV}, where the uncoupled combination is the system--probe net itself. However, we do not assume \eqref{eq:normalises-U} and instead propose a more general setup in Section~\ref{subsec:prep}.
\end{remark}

\subsection{Preparation maps and induced observables}\label{subsec:prep}

In the framework of Section~\ref{subsec:FV}, the induced observable \eqref{eq:induced} is obtained by applying the slice map $\mathrm{id}\otimes\sigma$ to $\Theta(\mathbf{1}\otimes B)$, which belongs to the tensor product of system and probe. Here $\Theta(j_P(B))$ belongs to the two-field algebra, but not necessarily to $\mathscr{U}(\mathcal{M})$ (Remark~\ref{rem:AC}). The preparation of the probe therefore has to be specified on the whole two-field algebra. In this subsection we write $\mathfrak{A}_0$, $\mathfrak{A}_S$ and $\mathfrak{A}_P$ for the global algebras $\mathfrak{A}_0(\mathcal{M})$, $\mathfrak{A}_S(\mathcal{M})$ and $\mathfrak{A}_P(\mathcal{M})$.

\begin{definition}[Preparation map]\label{def:prep}
Let $\sigma$ be a state of $\mathfrak{A}_P$. A \emph{preparation map} for $\sigma$ is a unital completely positive map $P_\sigma\colon\mathfrak{A}_0\to\mathfrak{A}_S$ such that
\begin{equation}\label{eq:prep}
 P_\sigma(j_S(A))=A,\qquad P_\sigma(j_P(B))=\sigma(B)\,\mathbf{1}\qquad\text{for all }A\in\mathfrak{A}_S,\ B\in\mathfrak{A}_P.
\end{equation}
\end{definition}
In addition to (E), we assume:
\begin{itemize}
\item[(P)] \emph{(Preparation)} For every probe state $\sigma$ used in a measurement scheme, a preparation map $P_\sigma$ is given.
\end{itemize}
A measurement scheme thus consists of the coupling $I$, a probe state $\sigma$ with a preparation map $P_\sigma$, and a probe observable $B\in\mathfrak{A}_P$. No Hilbert space representation enters this assumption. A preparation map is additional data, which is not determined by $\sigma$ (Remark~\ref{rem:prep}). Propositions~\ref{prop:prepE} and~\ref{prop:subgroup} give a sufficient condition for its existence.

\begin{proposition}\label{prop:prep}
Let $P_\sigma$ be a preparation map for $\sigma$. Then:
\begin{enumerate}[(a)]
\item $P_\sigma\bigl(j_S(A)\,X\,j_S(A')\bigr)=A\,P_\sigma(X)\,A'$ for all $A,A'\in\mathfrak{A}_S$ and $X\in\mathfrak{A}_0$. Hence $j_S\circ P_\sigma$ is a conditional expectation of $\mathfrak{A}_0$ onto $\mathscr{S}(\mathcal{M})$.
\item For every state $\omega$ of $\mathfrak{A}_S$, $\Omega_{\omega,\sigma}\doteq\omega\circ P_\sigma$ is a state of $\mathfrak{A}_0$, and
\[
 \Omega_{\omega,\sigma}\bigl(j_S(A)\,j_P(B)\bigr)=\omega(A)\,\sigma(B)\qquad\text{for all }A\in\mathfrak{A}_S,\ B\in\mathfrak{A}_P.
\]
\item $\mathscr{S}(\mathcal{M})\cap\mathscr{P}(\mathcal{M})=\mathbb{C}\mathbf{1}$.
\end{enumerate}
\end{proposition}
\begin{proof}
(a) Since $P_\sigma\circ j_S$ is a homomorphism, $j_S(\mathfrak{A}_S)$ lies in the multiplicative domain of the unital completely positive map $P_\sigma$ \cite{Choi1974}. (b) By (a), $P_\sigma(j_S(A)j_P(B))=A\,P_\sigma(j_P(B))=\sigma(B)A$. (c) If $j_S(A)=j_P(B)$, then $A=P_\sigma(j_S(A))=P_\sigma(j_P(B))=\sigma(B)\mathbf{1}$.
\end{proof}
Thus $\Omega_{\omega,\sigma}$ extends the product of $\omega$ and $\sigma$ from the system--probe algebra to the two-field algebra. System and probe are prepared independently, and (P) specifies in addition the expectation values of the two-field observables outside $\mathscr{U}(\mathcal{M})$.

For a probe observable $B\in\mathfrak{A}_P$ we define the \emph{induced system observable} by
\begin{equation}\label{eq:induced-prep}
 \varepsilon_\sigma(B)\doteq P_\sigma\bigl(\Theta(j_P(B))\bigr)\in\mathfrak{A}_S .
\end{equation}
The map $\varepsilon_\sigma\colon\mathfrak{A}_P\to\mathfrak{A}_S$ is unital and completely positive, and
\begin{equation}\label{eq:induced-exp}
 \omega\bigl(\varepsilon_\sigma(B)\bigr)=\Omega_{\omega,\sigma}\bigl(\Theta(j_P(B))\bigr)
\end{equation}
for every system state $\omega$. Since the states separate the points of $\mathfrak{A}_S$, \eqref{eq:induced-exp} determines $\varepsilon_\sigma(B)$ for the given $P_\sigma$, as in \cite[Thm.~3.2]{fewster2020quantum}. The right-hand side is the expectation value of the probe observable after the coupling. Indeed, $j_P(B)\in\mathscr{P}(\mathcal{M}^+)$ by Proposition~\ref{prop:timeslice}, its counterpart in the coupled theory is $\tau^+(j_P(B))\in\mathscr{C}_I(\mathcal{M}^+)$, and the state of the coupled theory that is identified with $\Omega_{\omega,\sigma}$ in $\mathcal{M}^-$ is $\Omega_{\omega,\sigma}\circ(\tau^-)^{-1}$. Thus \eqref{eq:induced-prep} is \eqref{eq:induced} with the slice map replaced by $P_\sigma$.

For a probe effect $B$, i.e.\ $B\in\mathfrak{A}_P$ with $0\le B\le\mathbf{1}$, let
\begin{equation}\label{eq:instrument}
 T_{\sigma,B}(A)\doteq P_\sigma\bigl(\Theta(j_S(A)\,j_P(B))\bigr),\qquad A\in\mathfrak{A}_S.
\end{equation}
Since the images of $j_S$ and $j_P$ commute, $j_S(A)j_P(B)=j_P(B)^{1/2}j_S(A)j_P(B)^{1/2}$. Hence $T_{\sigma,B}$ is completely positive, and $T_{\sigma,B}(\mathbf{1})=\varepsilon_\sigma(B)$. The probability of the effect in the system state $\omega$ is $\omega(\varepsilon_\sigma(B))$. If it is non-zero, the selectively updated state is $A\mapsto\omega(T_{\sigma,B}(A))/\omega(\varepsilon_\sigma(B))$; this is the pre-instrument of \cite[eq.~(3.19)]{fewster2020quantum}. For finitely many effects $B_k$ with $\sum_kB_k=\mathbf{1}$, the maps $T_{\sigma,B_k}$ sum to the unital map $T_{\sigma,\mathbf{1}}$, so they form a completely positive instrument, and the non-selective update is $\omega\mapsto\omega\circ T_{\sigma,\mathbf{1}}$.

\begin{proposition}[Locality]\label{prop:locality}
Let $P_\sigma$ be a preparation map for $\sigma$, and let $\mathcal{O}\subseteq\mathcal{K}^\perp$ be a region.
\begin{enumerate}[(a)]
\item If $A\in\mathfrak{A}_S(\mathcal{O})$, then $[\varepsilon_\sigma(B),A]=0$ for every $B\in\mathfrak{A}_P$, $T_{\sigma,\mathbf{1}}(A)=A$, and $T_{\sigma,B}(A)=A\,\varepsilon_\sigma(B)$ for every probe effect $B$.
\item If $B\in\mathfrak{A}_P(\mathcal{O})$, then $\varepsilon_\sigma(B)=\sigma(B)\mathbf{1}$.
\item If the system net $\mathfrak{A}_S$ has the Haag property (IV), then $\varepsilon_\sigma(B)\in\mathfrak{A}_S(\mathcal{O}')$ for every $B\in\mathfrak{A}_P$ and every connected region $\mathcal{O}'$ that contains $\mathcal{K}$.
\end{enumerate}
\end{proposition}
\begin{proof}
(a) By (E), $j_S(A)\in\mathfrak{A}_0(\mathcal{O})$, which $\Theta$ fixes pointwise. Hence
\[
 [\Theta(j_P(B)),j_S(A)]=\Theta([j_P(B),j_S(A)])=0,\qquad\Theta(j_S(A)\,j_P(B))=j_S(A)\,\Theta(j_P(B)),
\]
and the claims follow from Proposition~\ref{prop:prep}(a). (b) Here $\Theta(j_P(B))=j_P(B)$. (c) By (a), $\varepsilon_\sigma(B)$ commutes with $\mathfrak{A}_S(\mathcal{N})$ for every region $\mathcal{N}\subseteq\mathcal{K}^\perp$.
\end{proof}
By (a), the non-selective update does not change the expectation values of system observables localised in $\mathcal{K}^\perp$. Parts (b) and (c) correspond to \cite[Thm.~3.3]{fewster2020quantum}. No locality property of $P_\sigma$ is needed beyond \eqref{eq:prep}.

An important caveat of this formulation is the existence and physical meaning of the preparation maps. We will see that existence can be guaranteed abstractly, under (A1) and the hypothesis of Proposition~\ref{prop:subgroup}, but not in a physically satisfactory way. More realistic preparation maps are harder to come by.

Preparation maps can be constructed from (A1) and a conditional expectation onto the system--probe algebra, i.e.\ a unital completely positive map $E\colon\mathfrak{A}_0\to\mathscr{U}(\mathcal{M})$ that restricts to the identity on $\mathscr{U}(\mathcal{M})$.
\begin{proposition}\label{prop:prepE}
Assume (A1), and let $E\colon\mathfrak{A}_0\to\mathscr{U}(\mathcal{M})$ be a conditional expectation. Then, for every state $\sigma$ of $\mathfrak{A}_P$,
\begin{equation}\label{eq:prepE}
 P_\sigma\doteq(\mathrm{id}\otimes\sigma)\circ\iota_{\mathcal{M}}^{-1}\circ E
\end{equation}
is a preparation map for $\sigma$, where $\mathrm{id}\otimes\sigma$ is the slice map of $\mathfrak{A}_S\otimes_{\max}\mathfrak{A}_P$ \cite[App.~B]{fewster2020quantum}. If $\Theta(j_P(B))\in\mathscr{U}(\mathcal{M})$, then
\begin{equation}\label{eq:induced-FV}
 \varepsilon_\sigma(B)=(\mathrm{id}\otimes\sigma)\bigl(\iota_{\mathcal{M}}^{-1}\,\Theta\,\iota_{\mathcal{M}}(\mathbf{1}\otimes B)\bigr),
\end{equation}
which is \eqref{eq:induced} and does not depend on $E$.
\end{proposition}
\begin{proof}
The three maps in \eqref{eq:prepE} are unital and completely positive, and $E$ fixes $\mathscr{U}(\mathcal{M})$. This gives \eqref{eq:prep} and \eqref{eq:induced-FV}.
\end{proof}

To construct a conditional expectation onto $\mathscr{U}(\mathcal{M})$, let $G_0$ be the group generated by the two-field S-matrices $S_0(F)$, $F\in\Floc(\mathcal{M},L_0)$. As recalled in Section~\ref{sec:dyn_Cstar}, $\mathfrak{A}_0$ is its universal C*-algebra with the scalar condition $S_0(c)=e^{ic}\mathbf{1}$. All groups in this construction are treated as discrete.

Let $\Gamma_S$ and $\Gamma_P$ be the groups generated by the images of all system and probe S-matrices under $j_S$ and $j_P$, respectively. By (E), they commute, and $\Gamma\doteq\Gamma_S\Gamma_P$ generates $\mathscr{U}(\mathcal{M})$ as a C*-algebra.
\begin{proposition}\label{prop:subgroup}

Assume $\Gamma_S,\Gamma_P\subseteq G_0$. Then $\mathscr{U}(\mathcal{M})$ is the universal C*-algebra of $\Gamma$ with the same scalar condition. There is a conditional expectation $E_\Gamma\colon\mathfrak{A}_0\to\mathscr{U}(\mathcal{M})$ determined by
\[
 E_\Gamma(g)=
 \begin{cases}
  g,&g\in\Gamma,\\
  0,&g\in G_0\setminus\Gamma.
 \end{cases}
\]
\end{proposition}
\begin{proof}

Let $\pi$ be any unitary representation of $\Gamma$ on $\mathcal{H}$ satisfying the scalar condition. Its induced representation of $G_0$ acts on $\ell^2(G_0/\Gamma,\mathcal{H})$, with one copy of $\mathcal{H}$ for each coset. The scalar elements are central in $G_0$ and belong to $\Gamma$, so induction preserves their prescribed action. The induced representation therefore extends to a representation $\rho$ of $\mathfrak{A}_0$.

Let $V$ include the copy indexed by the identity coset $\Gamma$. Compressing to this copy gives
\[
 V^*\rho(g)V=
 \begin{cases}
  \pi(g),&g\in\Gamma,\\
  0,&g\in G_0\setminus\Gamma.
 \end{cases}
\]
This copy is invariant under $\rho(\Gamma)$, so compression restricts to a representation of $\mathscr{U}(\mathcal{M})$ extending $\pi$. Thus every representation of $\Gamma$ satisfying the scalar condition extends to $\mathscr{U}(\mathcal{M})$, proving the claimed universal property.

For the expectation, take $\pi$ to be a faithful representation of $\mathscr{U}(\mathcal{M})$ and apply the same construction to its restriction to $\Gamma$. The displayed formula and density of the linear span of $G_0$ give $V^*\rho(X)V\in\pi(\mathscr{U}(\mathcal{M}))$ for all $X\in\mathfrak{A}_0$. Hence
\[
 E_\Gamma(X)=\pi^{-1}\bigl(V^*\rho(X)V\bigr)
\]
is unital and completely positive and fixes $\mathscr{U}(\mathcal{M})$ pointwise. It is therefore the required conditional expectation. For countable groups, see also \cite[Rem.~1.2]{IoanaSpaasWiersma2020}.
\end{proof}

The subgroup hypothesis in Proposition~\ref{prop:subgroup} requires every image $j_S(S_S(F))$ and $j_P(S_P(F))$ to be a finite product of the two-field unitaries $S_0(G)$ and their inverses. Whenever a single-field functional $F$ is also admissible in the two-field theory, (E) prescribes the image $S_0(F)$, so this requirement is automatic. For single-field kinetic generators, (E) gives no such formula (Remark~\ref{rem:E}); membership of their images in $G_0$ must be checked separately.

\begin{remark}[On the preparation axiom]\label{rem:prep}
\begin{enumerate}[(1)]
\item 

A probe state $\sigma$ determines $P_\sigma$ on $\mathscr{U}(\mathcal{M})$, but not generally on $\mathfrak{A}_0$ (Proposition~\ref{prop:prep}). Thus $\varepsilon_\sigma(B)$ can depend on the preparation map. It is independent of this choice whenever $\Theta(j_P(B))\in\mathscr{U}(\mathcal{M})$, in particular under algebraic asymptotic completeness \eqref{eq:normalises-U}.
\item 

Using $E_\Gamma$ in Proposition~\ref{prop:prepE} gives $\varepsilon_\sigma(B)=0$ if $j_P(B)\in\Gamma_P$ and $\Theta(j_P(B))\notin\Gamma$. In a product representation, a normal probe state instead defines a partial expectation into the system von Neumann algebra, provided the represented two-field algebra lies in the von Neumann algebra generated by system and probe. Its values need not belong to the represented system C*-algebra.
\item 

This motivates allowing a unital completely positive map $P_\sigma\colon\mathfrak{A}_0\to\mathfrak{B}$ with
\[
 P_\sigma\circ j_S=\pi,\qquad P_\sigma(j_P(B))=\sigma(B)\mathbf{1},
\]
where $\pi\colon\mathfrak{A}_S\to\mathfrak{B}$ is a unital homomorphism. The multiplicative-domain argument gives
\[
 P_\sigma(j_S(A)Xj_S(A'))=\pi(A)P_\sigma(X)\pi(A').
\]
Hence the product-state formula, induced observables and completely positive operations $T_{\sigma,B}\colon\mathfrak{A}_S\to\mathfrak{B}$ extend, as do Proposition~\ref{prop:locality}(a)--(b), with $A$ replaced by $\pi(A)$ on the right-hand sides and $\omega$ a state of $\mathfrak{B}$. For Proposition~\ref{prop:locality}(c), assume that every element of $\mathfrak{B}$ commuting with $\pi(\mathfrak{A}_S(\mathcal{N}))$ for all regions $\mathcal{N}\subseteq\mathcal{K}^\perp$ belongs to $\pi(\mathfrak{A}_S(\mathcal{O}'))$ for every connected region $\mathcal{O}'\supseteq\mathcal{K}$, or to its weak closure in the von Neumann version.

These assumptions do not generally give a conditional expectation onto $\mathscr{S}(\mathcal{M})$. If $j_S(A)=j_P(B)$, they imply only $\pi(A)=\sigma(B)\mathbf{1}$; the original scalar-intersection conclusion follows if $\pi$ is faithful. Examples include $\mathfrak{B}=\pi(\mathfrak{A}_S)''$ in (2) and the sector-valued preparations of Section~\ref{subsec:sectors}.
\item 

For several probes, compatibility of the preparation maps and causal factorisation of the scattering morphisms are additional requirements; they do not follow from (P) for the individual probes \cite[Thm.~3.5]{fewster2020quantum}.
\end{enumerate}
\end{remark}

Conditions (E) and (A1), and the existence of preparation maps, are verified for the Weyl subalgebras of the model of Section~\ref{Example}, see Remark~\ref{rem:WeylA1A2}.

\subsection{Beyond (A1): superselection sectors}\label{subsec:sectors}

Assumption (A1) allows arbitrary system and probe states to be combined into product states. Conversely, this requires a trivial intersection \cite[Sec.~2.3]{Ruep2022}, and so does the existence of a preparation map (Proposition~\ref{prop:prep}(c)). For a measurement, however, we need only combine the states actually prepared. We show that this remains possible without (A1) when both states lie in a common sector. Throughout, we retain (E), but not (P). Let $\Gamma_S$ and $\Gamma_P$ be the commuting groups of Section~\ref{subsec:prep}, which generate $\mathscr{S}(\mathcal{M})$ and $\mathscr{P}(\mathcal{M})$, and let $Z=\{S(c):c\in\mathbb{R}\}$. In place of (A1) we assume that the only relations between system and probe are those of the group $\Gamma_S\Gamma_P$:
\begin{itemize}
\item[(A1$'$)] $\mathscr{U}(\mathcal{M})$ is the universal C*-algebra of the group $\Gamma_S\Gamma_P$ subject to $S(c)=e^{ic}\mathbf{1}$.
\end{itemize}
By Proposition~\ref{prop:subgroup}, (A1$'$) holds if $\Gamma_S$ and $\Gamma_P$ are contained in the group $G_0$ generated by the $S_0(F)$.

Set $H\doteq\Gamma_S\cap\Gamma_P$. Since $\Gamma_S$ and $\Gamma_P$ commute, $H$ is central in $\Gamma_S\Gamma_P$. Its elements represent classical quantities shared by system and probe. Fixing their values defines a sector; (A1) is equivalent to (A1$'$) with $H=Z$, where only the constants are shared, since the single-field algebras and their maximal tensor product are universal C*-algebras of groups.

\begin{definition}
A \emph{sector} is a character $\chi\colon H\to U(1)$ satisfying $\chi(S(c))=e^{ic}$. Let $J_\chi$ be the closed ideal of $\mathscr{U}(\mathcal{M})$ generated by $h-\chi(h)\mathbf{1}$, $h\in H$, and write
\[
q_\chi\colon\mathscr{U}(\mathcal{M})\to\mathscr{U}_\chi\doteq\mathscr{U}(\mathcal{M})/J_\chi,
\qquad
\mathscr{S}_\chi\doteq q_\chi(\mathscr{S}(\mathcal{M})),\quad
\mathscr{P}_\chi\doteq q_\chi(\mathscr{P}(\mathcal{M})).
\]
A system or probe state $\omega$ \emph{lies in sector $\chi$} if $\omega(h)=\chi(h)$ for every $h\in H$.
\end{definition}
Sectors exist whenever $\mathfrak{A}(\mathcal{M},L_0,z)\neq0$: the character $S(c)\mapsto e^{ic}$ of $Z$ extends to the abelian group $H$, since $U(1)$ is divisible.

\begin{proposition}\label{prop:sectors}
For every sector $\chi$, the algebra $\mathscr{U}_\chi$ is non-zero and multiplication gives an isomorphism
\[
\mathscr{S}_\chi\otimes_{\max}\mathscr{P}_\chi\cong\mathscr{U}_\chi,
\qquad A\otimes B\mapsto AB.
\]
In particular, $\mathscr{S}_\chi\cap\mathscr{P}_\chi=\mathbb{C}\mathbf{1}$. System and probe states $\omega,\sigma$ in the same sector have a unique product state $\omega\otimes_\chi\sigma$ on $\mathscr{U}(\mathcal{M})$, characterised by
\[
(\omega\otimes_\chi\sigma)(AB)=\omega(A)\sigma(B),
\qquad A\in\mathscr{S}(\mathcal{M}),\quad B\in\mathscr{P}(\mathcal{M}).
\]
This state vanishes on $J_\chi$.
\end{proposition}
\begin{proof}
By (A1$'$), $\mathscr{U}(\mathcal{M})$ is the universal C*-algebra of $\Gamma_S\Gamma_P$ subject to $S(c)=e^{ic}\mathbf{1}$. Its quotient $\mathscr{U}_\chi$ imposes the additional relations $h=\chi(h)\mathbf{1}$ for $h\in H$.

The multiplication map $\Gamma_S\times \Gamma_P\to \Gamma_S\Gamma_P$ has kernel $\{(h,h^{-1}):h\in H\}$. Thus representations of $\Gamma_S\Gamma_P$ with central character $\chi$ are exactly pairs of commuting representations of $\Gamma_S$ and $\Gamma_P$ with that character. The universal property of the maximal tensor product gives
\[
\mathscr{U}_\chi\cong C^*_\chi(\Gamma_S)\otimes_{\max}C^*_\chi(\Gamma_P),
\]
where $C^*_\chi(\Gamma_S)$ denotes the universal C*-algebra of $\Gamma_S$ with $h=\chi(h)\mathbf{1}$, and similarly for $\Gamma_P$. Both factors are non-zero: inducing $\chi$ from the central subgroup $H$ gives a representation of each group with this character. The canonical embeddings identify the factors with $\mathscr{S}_\chi$ and $\mathscr{P}_\chi$; their intersection is scalar, as follows by passing to the minimal tensor product.

If $\omega(h)=\chi(h)$, then
\[
\omega\big((h-\chi(h)\mathbf{1})^*(h-\chi(h)\mathbf{1})\big)=0.
\]
Cauchy--Schwarz and centrality of $H$ therefore imply that $\omega$ vanishes on the ideal generated by these elements, so it descends to a state $\omega_\chi$ on $\mathscr{S}_\chi$. Likewise, $\sigma$ descends to $\sigma_\chi$. The required state is
\[
\omega\otimes_\chi\sigma=(\omega_\chi\otimes\sigma_\chi)\circ q_\chi.
\]
Uniqueness follows because products $AB$ span a dense subspace of $\mathscr{U}(\mathcal{M})$.
\end{proof}

We define now what we mean by \emph{measurement in a sector}. For a probe state $\sigma$ in sector $\chi$, define the unital completely positive slice map \cite[App.~B]{fewster2020quantum}
\[
\eta^\chi_\sigma\colon\mathscr{U}_\chi\cong\mathscr{S}_\chi\otimes_{\max}\mathscr{P}_\chi\to\mathscr{S}_\chi,
\qquad A\otimes B\mapsto\sigma_\chi(B)A.
\]
The scattering morphism need not preserve $\mathscr{U}(\mathcal{M})$, so we extend $\eta^\chi_\sigma\circ q_\chi$ to the two-field algebra. A \emph{sector preparation map} for $\sigma$ is a unital completely positive map $P^\chi_\sigma\colon\mathfrak{A}_0(\mathcal{M})\to\mathscr{S}_\chi$ that restricts to $\eta^\chi_\sigma\circ q_\chi$ on $\mathscr{U}(\mathcal{M})$. Equivalently, $P^\chi_\sigma(A)=q_\chi(A)$ for $A\in\mathscr{S}(\mathcal{M})$ and $P^\chi_\sigma(B)=\sigma(B)\mathbf{1}$ for $B\in\mathscr{P}(\mathcal{M})$, so that $P^\chi_\sigma$ is a preparation map in the sense of Remark~\ref{rem:prep}(3), with $\mathfrak{B}=\mathscr{S}_\chi$ and $\pi=q_\chi\circ j_S$. If $E$ is a conditional expectation of $\mathfrak{A}_0(\mathcal{M})$ onto $\mathscr{U}(\mathcal{M})$, for instance $E_\Gamma$ of Proposition~\ref{prop:subgroup}, then $\eta^\chi_\sigma\circ q_\chi\circ E$ is a sector preparation map. In place of (P), we assume that a sector preparation map is given. The induced system observable and its expectation are then
\[
\varepsilon^\chi_\sigma(B)\doteq P^\chi_\sigma\big(\Theta(B)\big),
\qquad
\omega_\chi\big(\varepsilon^\chi_\sigma(B)\big)
=(\omega_\chi\circ P^\chi_\sigma)\big(\Theta(B)\big),
\]
for $B\in\mathscr{P}(\mathcal{M})$ and any system state $\omega$ in sector $\chi$. If $\Theta(B)\in\mathscr{U}(\mathcal{M})$, the right-hand side is $(\omega\otimes_\chi\sigma)(\Theta(B))$. This is the measurement formula \eqref{eq:induced-exp}. Under (A1) there is only one sector and we recover Section~\ref{subsec:prep}.

Next we discuss state updates and localisation. The non-selective updated system state is
\[
A\mapsto(\omega_\chi\circ P^\chi_\sigma)(\Theta(A)),\qquad A\in\mathscr{S}(\mathcal{M}).
\]
It remains in sector $\chi$ if $\Theta(h)=h$ for every $h\in H$, equivalently if $S_0(I)$ commutes with $H$. This holds, for example, when $H$ is central in the two-field algebra. A further probe in the same sector can then be used. Otherwise the updated state need not lie in a single sector. Several probes require the analogous construction for their combined algebra. By Remark~\ref{rem:prep}(3), Proposition~\ref{prop:locality} holds with $A$ replaced by $q_\chi(A)$ on the right-hand sides, and its localisation statement applies when the sector net $\mathcal{O}\mapsto q_\chi(\mathscr{S}(\mathcal{O}))$ has the Haag property.

Finally, every factor representation $\pi$ of $\mathscr{U}(\mathcal{M})$ selects a sector: centrality gives $\pi(h)=\chi(h)\mathbf{1}$ for $h\in H$. All normal states in this representation therefore restrict to system and probe states in that sector. Thus the construction applies within a fixed factor representation without requiring (A1).

%% file: part3.tex
\section{A non-perturbative model}\label{sec:nonpert}

We make some specific computations for the case where $\varphi,\psi$ are free scalar fields, with Lagrangian 
\begin{equation}
    L_0(f)[\Phi]=\int \mathrm{d}\mu_xf(x)L_0(x)(\Phi),
\end{equation}
where 
\begin{equation}
    L_0(x)[\Phi]= \underbrace{\frac{1}{2}(\nabla_\mu \varphi \nabla^\mu \varphi -m_\varphi^2\varphi^2)}_{L_0^{(\varphi)}}+\underbrace{\frac{1}{2}(\nabla_\nu \psi \nabla^\nu \psi -m_\psi^2\psi^2)}_{L_0^{(\psi)}}
    \end{equation}
We impose an interaction term which leaves the system solvable non-perturbatively. In particular, the interaction term added to the Lagrangian is simply the product of the fields smeared against a test function $\rho$:

\begin{equation}\label{bilinear}
    I(\rho)=-\int \varphi(x)\psi(x)\rho(x) \mathrm{d}\mu_x.
\end{equation}
The scattering morphism for this model was worked out in full in \cite{fewster2020quantum}. We show agreement with our approach using dynamical C*-algebras in the following. 
\subsection{Fulfilment of axioms}\label{subsec:axioms}
We claim that the prescription $\mathcal{O}\mapsto\mathfrak{W}(\mathcal{O})$ satisfies properties (I)--(III) of Section~\ref{subsec:FV}; the Haag property (IV) is shown in Section~\ref{Example}. The isotony requirement is obvious by properties of the support of the test functions labelling the generators $W(f)$. Einstein causality also follows by support properties of test functions. Namely, owing to the support properties of $\Delta$, we have $\langle f,\Delta g \rangle=0=\langle g,\Delta f \rangle$, so $W(f)W(g)=W(g)W(f).$ Now, turning to the time-slice property, we follow \cite{Chilian_2008}. A simplified argument not invoking the unitary AMWI is possible due to the quadratic nature of the interaction term. First, note that the following functional relation holds for functions of the form $f=g+Ph$: 
\begin{align}   
 F_f[\Phi]&=F_{g+P h}[\Phi], \\
 &= \Phi(g+P h)+\frac{1}{2}\langle g+P h,\Delta^D(g+P h)\rangle \\
 &= \big( (\Phi+ h)(g)+\frac{1}{2}\langle{g,\Delta^D g\rangle}\big)+ \big( \Phi(P h)+ \frac{1}{2}\langle h,P h \rangle \big), \\
 &= F_g^{h}[\Phi]+\delta L(h)[\Phi]. \label{func}
\end{align}

Given a test function $f_1 \in \mathscr{D}(\mathcal{M})$, we may find another test function $f_2$ supported on a neighbourhood $N$ of a Cauchy surface $\Sigma$ for $\mathcal{M}$, such that $W(f_1)=W(f_2)$, thereby proving the intended result. Again utilising the functional relation \eqref{func}, for a decomposition $f_2=f_1+Ph$ we obtain:
\begin{equation}
W(f_2)=S(F_{f_1}^{h}+\delta L(h))=S(F_{f_1})=W(f_1),
\end{equation}
by \eqref{func} and the dynamical law (iii), which is imposed in its on-shell form. That such a test function $f_2$ exists is shown in \cite{Chilian_2008}, in the context of renormalised perturbation theory. 

\subsection{Classical scattering morphism}\label{subsec:clscatt}
In what follows we will make use of classical M{\o}ller maps that intertwine between solution spaces of free and interacting dynamics. For a fixed, quadratic Lagrangian $L_0$ and an interacting Lagrangian $L_0+\lambda I$, where $\lambda$ is a formal parameter, we use the classical M\o ller maps $a_{\lambda I}$ and $ r_{\lambda I}$, identifying solutions to the free field equations and the interacting field equations; these are maps of field configurations, not to be confused with the algebra homomorphisms $r_I$ and $a_I$ of \eqref{eq:rI} and \eqref{eq:aI}. They are perturbatively well-defined and entirely characterised by the fact that they satisfy the \emph{Yang--Feldman equation} \cite[Lemma~3.12]{hawkins2019starproductinteractingquantum}. For the retarded map (and analogously for the advanced map) this reads:
\begin{equation}\label{eq:YF}
    r_{\lambda I}(\Phi)=\Phi-\lambda \Delta^R_0I^{(1)}(r_{\lambda I}(\Phi)),
\end{equation}
where $\Delta^{R/A}_0$ are the retarded and advanced Green functions of the operator $\mathbf{P}_0$ of the free field equation $\mathbf{P}_0\Phi=0$ (Definition~\ref{def:green}). The maps act on functionals by pullback. We define the \emph{classical scattering morphism} (on field configurations) as the composition $\vartheta \doteq a_{\lambda I}^{-1} \circ r_{\lambda I}$.

If $I$ is quadratic in $\Phi$, then $I^{(1)}(\Phi)=\mathbf{I}\Phi$, where $\mathbf{I}$ is the second functional derivative of $I$, the interacting field equation is $(\mathbf{P}_0+\lambda\mathbf{I})\Phi=0$, and the Yang--Feldman equations are linear. They are solved by
\begin{equation}
    r_{\lambda I}=1-\lambda\Delta^R_{\lambda I}\mathbf{I},\qquad a_{\lambda I}=1-\lambda\Delta^A_{\lambda I}\mathbf{I},
\end{equation}
where $\Delta^{R/A}_{\lambda I}$ are the retarded and advanced Green functions of $\mathbf{P}_0+\lambda\mathbf{I}$, understood as Neumann series in $\lambda$; if $\mathbf{P}_0+\lambda\mathbf{I}$ is Green-hyperbolic, these formulas hold also for $\lambda=1$, without expanding in $\lambda$. Indeed, $(1+\lambda\Delta^R_0\mathbf{I})(1-\lambda\Delta^R_{\lambda I}\mathbf{I})=1$ by the resolvent identity $\Delta^R_{\lambda I}-\Delta^R_0=-\lambda\Delta^R_0\mathbf{I}\Delta^R_{\lambda I}$ \cite[eq.~(4.13)]{kinetic}, and similarly for the advanced maps. Here $1-\lambda\Delta^R_{\lambda I}\mathbf{I}$ maps a solution $\Phi$ of $\mathbf{P}_0\Phi=0$ to the solution $\Psi$ of $(\mathbf{P}_0+\lambda\mathbf{I})\Psi=0$ that agrees with $\Phi$ in the past of the support of $\mathbf{I}$, and $a_{\lambda I}^{-1}=1+\lambda\Delta^A_0\mathbf{I}$ maps $\Psi$ to the solution of the free equation that agrees with $\Psi$ in the future of the support of $\mathbf{I}$. Hence
\begin{equation}\label{eq:theta}
    \vartheta=(1+\lambda\Delta^A_0\mathbf{I})(1-\lambda\Delta^R_{\lambda I}\mathbf{I}),\qquad \vartheta^T=(1-\lambda\mathbf{I}\Delta^A_{\lambda I})(1+\lambda\mathbf{I}\Delta^R_0),
\end{equation}
since $\mathbf{I}$ is symmetric and $(\Delta^R)^T=\Delta^A$; here $\vartheta^T$ denotes the transpose, defined by reversing the arguments in the integral kernel. Thus $\vartheta$ maps incoming to outgoing solutions \cite[Sec.~V]{Dimock1979}. Its transpose $\vartheta^T$ acts on test functions; it is the classical scattering morphism of the coupled field equation in the sense of \cite[Thm.~5.21]{Fewster2025}, and it acts as a symplectic map on $\mathscr{D}(\mathcal{M})/\mathbf{P}_0\mathscr{D}(\mathcal{M})$. For $\lambda=1$, $\vartheta^T$ is the inverse of the operator $T_P$ of \cite[eq.~(5.2)]{kinetic}.

\subsection{Worked example} \label{Example}

We simultaneously consider the tensor product of the Weyl subalgebras $\mathfrak{W}(\mathcal{M},L_0^{(\varphi)}) \otimes \mathfrak{W}(\mathcal{M},L_0^{(\psi)})$ and the Weyl subalgebra associated to uncoupled system combination $\mathfrak{W}(\mathcal{M},L_0)$. For test functions $f,g$, we write the generators of these algebras as $W_\varphi(f)\otimes W_\psi(g)$ and $W(f\oplus g)$ respectively. The single-component Lagrangians $L_0^{(\varphi)}$, $L_0^{(\psi)}$ induce equations of motion, 
\begin{equation}
    P_0^\varphi \varphi=0, \ P_0^\psi \psi =0,
\end{equation}
where $P_0^{\varphi/\psi}= -(\square+m_{\varphi/\psi}^2)$ is the Euler--Lagrange operator for the signature $(+,-,\dots,-)$, as in \cite[Sec.~4]{Buchholz_2020}; this is the convention used in \eqref{func}.
Now, writing $\mathbf{P}_0=P^\varphi_0 \oplus P^\psi_0$, the equation of motion for the two-component scalar field $\Phi$ may be written as
\begin{equation}
    \mathbf{P}_0\Phi=0.
\end{equation}
Its Green functions $\Delta^{R/A}_0$ (Section~\ref{subsec:clscatt}) exist since $P^\varphi_0$ and $P^\psi_0$ are normally hyperbolic \cite{B_r_2014}.

Now, there are two approaches to constructing the coupled algebra which ought to result in isomorphic algebras. The use of the  bilinear coupling allows a completely explicit description, as we show below.

The first approach is to construct the algebra corresponding to the coupled Lagrangian $L_I$ directly; this induces another equation of motion operator:
\begin{equation}\label{pieye}
    \mathbf{P}_I= \begin{pmatrix} P_0^\varphi & -\rho\\ -\rho & P_0^\psi\end{pmatrix}.
\end{equation}
We note that $\mathbf{P}_I=\mathbf{P_0}+\mathbf{I}$, where $\mathbf{I}$ acts as $-\rho \sigma_x$ on a field configuration $\Phi$, where $\sigma_x$ is the first Pauli matrix; $\mathbf{I}$ is the second functional derivative of $I(\rho)$. Due to the bilinearity of the coupled Lagrangian, this operator is again Green-hyperbolic \cite{fewster2020quantum} and thus has retarded and advanced Green functions denoted $\Delta_I^{R/A}$, Dirac propagator $\Delta_I^D$ and causal propagator $\Delta_I$, as in Definition~\ref{def:green}.
The Weyl subalgebra of the dynamical C*-algebra $\mathfrak{A}(\mathcal{M},L_I)$ is generated by elements $W_I(f) \equiv S_I(F_f^I)$, where 
\begin{equation}\label{quad}
    F_f^I[\Phi]= \Phi(f)+\frac{1}{2}\langle f, \Delta_I^Df \rangle.
\end{equation}

We demand this is isomorphic to the algebra generated by the relative S-operators in the uncoupled algebra, i.e. the algebra generated by $S_0(I(\rho))^{-1}S_0(F_f^I+I(\rho))$. This follows from the quadratic dependence of $I(\rho)$ on the field configuration, cf.\ \cite{kinetic}. In particular, the relation \cite[eq.~(4.14)]{kinetic}
\begin{equation}
    F_f+I^{\Delta_0^Af}= \Phi((\mathbf{P}_0+\mathbf{I})\Delta_0^Af)+\frac{1}{2}\langle \Delta_0^Af,(\mathbf{P}_0+\mathbf{I})\Delta_0^Af \rangle +I
\end{equation}
holds, where we have suppressed the dependence of the functional $I(\rho)$ on the test function $\rho$. Upon insertion of definition \eqref{quad}, this yields $F_f+I^{\Delta_0^Af}=F^I_{(\mathbf{P}_0+\mathbf{I})\Delta_0^Af}+I$, which finally gives the correspondence between the perturbed Weyl operators $W_I(f)$ and $W(f)$, namely that 

\begin{equation}\label{pert}
    r_I(W_I(f))=W_0(\mathbf{P}_0\Delta_I^Af)\,,
\end{equation}
see \cite[eq.~(4.18)]{kinetic}. Since $\mathbf{P}_0\Delta_I^A$ is a map from test functions to test functions, it is equivalent to consider either realisation of the algebra.

We now compute the scattering morphism \eqref{eq:rce_chain} on a generator $W_0(f)\in\mathfrak{W}(\mathcal{M}^+,L_0)$, with $\mathcal{M}^+$ as in Section~\ref{subsec:FV}, using the retarded and advanced maps of \cite{kinetic}.

We begin by making the observation that at the level of quadratic forms and for $f$ supported on $\mathcal{M}^+$, we have

\begin{equation}
    \langle f,\Delta_I^D f \rangle = \langle f, \Delta_0^D f \rangle
\end{equation}
and hence $F_f^I=F_f$ for such $f$. We use this to compute:

\begin{align}
    \Theta W_0(f) =S_0(I)^{-1}W_0(f)S_0(I) &= S_0(I)^{-1}S_0(F_f)S_0(I) \\
    &= S_0(I)^{-1}S_0(F_f+I) \\
    &= S_0(I)^{-1}S_0(F_f^I+I) \\
    &= r_I(W_I(f)),
\end{align}
where we have again suppressed the $\rho$ dependence of $I(\rho)$. By \eqref{pert}, we therefore find:

\begin{equation}
    \Theta W_0(f)=W_0(\mathbf{P}_0 \Delta_I^Af)= W_0(\vartheta^Tf),
\end{equation}
where $\vartheta^T=(1-\mathbf{I}\Delta_I^A)(1+\mathbf{I}\Delta_0^R)$ is the transpose of the classical scattering morphism \eqref{eq:theta} for $\lambda=1$, which is admissible since $\mathbf{P}_I$ is Green-hyperbolic.

 Since $\vartheta^T$ is invertible, with $(\vartheta^T)^{-1}=(1-\mathbf{I}\Delta_I^R)(1+\mathbf{I}\Delta_0^A)$ by the resolvent identities $(1+\mathbf{I}\Delta_0^R)^{-1}=1-\mathbf{I}\Delta_I^R$ and $(1-\mathbf{I}\Delta_I^A)^{-1}=1+\mathbf{I}\Delta_0^A$ \cite[eq.~(4.13)]{kinetic}, the inverse scattering morphism acts as \begin{equation}
    S_0(I)W_0(f)S_0(I)^{-1}=W_0((1-\mathbf{I} \Delta_I^R)(1+\mathbf{I}\Delta_0^A)f).
\end{equation}

 The formula $\Theta W_0(f)=W_0(\vartheta^Tf)$, derived above for $\supp f\subseteq\mathcal{M}^+$, holds for every $f\in\mathscr{D}(\mathcal{M})$, and so does the formula for the inverse. Indeed, by the argument of Section~\ref{subsec:axioms} there is $h\in\mathscr{D}(\mathcal{M})$ such that $f+\mathbf{P}_0h$ is supported in $\mathcal{M}^+$, and $W_0(f+\mathbf{P}_0h)=W_0(f)$. Since $(1+\mathbf{I}\Delta_0^R)\mathbf{P}_0h=\mathbf{P}_Ih$ and $(1-\mathbf{I}\Delta_I^A)\mathbf{P}_Ih=\mathbf{P}_0h$, we have $\vartheta^T\mathbf{P}_0h=\mathbf{P}_0h$, hence $\Theta W_0(f)=W_0(\vartheta^T(f+\mathbf{P}_0h))=W_0(\vartheta^T f)$. For $\supp f\subseteq\mathcal{M}^+$ this agrees with \cite[eq.~(4.11)]{fewster2020quantum}.

The Haag property can be shown explicitly for the Weyl subalgebra.
  Let $\mathcal{K}$ be compact, let $\mathcal{O}\supseteq\mathcal{K}$ be a connected region, and let $A\in\mathfrak{W}(\mathcal{M},L_0)$ commute with $W(h)$ for all $h\in\mathscr{D}(\mathcal{K}^\perp)$.
By the relative-commutant property of Weyl algebras \cite[Lemma~B.4.8]{Ruep2022}, it suffices to show that every class $[g]\in\mathscr{D}(\mathcal{M})/\mathbf{P}_0\mathscr{D}(\mathcal{M})$ satisfying
\begin{equation}\label{eq:hDeltag}
\langle h,\Delta g\rangle=0\qquad\text{for all }h\in\mathscr{D}(\mathcal{K}^\perp)
\end{equation}
has a representative supported in $\mathcal{O}$.
Condition \eqref{eq:hDeltag} says that $\supp\Delta g\subseteq J(\mathcal{K})$.
By \cite[Lemma~3.1(i)]{FewsterVerch2012DL}, there is $g'\in\mathscr{D}(\mathcal{O})$ with $\Delta g'=\Delta g$.
Since $\ker\Delta=\mathbf{P}_0\mathscr{D}(\mathcal{M})$ (Section~\ref{sec:dyn_Cstar}), we have $[g']=[g]$, as required.
Thus $A\in\mathfrak{W}(\mathcal{O},L_0)$.
\begin{remark}\label{rem:WeylA1A2}
In this model (E), (A1), (P) and the time-slice property of $\mathscr{U}$ hold when all algebras are replaced by their Weyl subalgebras. For (E): by the uniqueness of the Weyl algebra \cite[Thm.~4.2.9]{BGP2007}, $W_\varphi(f)\mapsto W_0(f\oplus0)$ and $W_\psi(g)\mapsto W_0(0\oplus g)$ define injective homomorphisms of the Weyl subalgebras of the system and probe theories into $\mathfrak{W}(\mathcal{M},L_0)$; they are $S_S(F)\mapsto S_0(F)$ and $S_P(F)\mapsto S_0(F)$ on affine $F$, respect localisation, and have commuting images by Proposition~\ref{decoupling}. (A1) holds because, for the same reason, $W(f\oplus g)\mapsto W_\varphi(f)\otimes W_\psi(g)$ extends to an isomorphism onto the C*-tensor product, which is unique since Weyl algebras are nuclear \cite[Sec.~6.1]{Fewster2023}. The time-slice property of $\mathscr{U}$ follows from the argument of Section~\ref{subsec:axioms}, applied to $\mathbf{P}_0$, since the linear functionals $\Phi(f)$ are uncoupled. Moreover, $W_0(f\oplus g)=W_0(f\oplus0)\,W_0(0\oplus g)$ by Proposition~\ref{decoupling}, so that $\mathfrak{W}(\mathcal{O},L_0)$ is generated by the images of the Weyl subalgebras of system and probe for $\mathcal{O}$. Thus, on the level of Weyl subalgebras, the two-field net is the system--probe net. The coupled net is then the Weyl subnet $\mathcal{O}\mapsto\mathfrak{W}(\mathcal{O},L_I)$, which satisfies (I)--(III) by Section~\ref{subsec:axioms}. By \eqref{pert}, $r_I$ maps $\mathfrak{W}(\mathcal{M},L_I)$ onto $\mathfrak{W}(\mathcal{M},L_0)$, since $\mathbf{P}_0\Delta_I^A=1-\mathbf{I}\Delta_I^A$ is a bijection of $\mathscr{D}(\mathcal{M},\mathbb{R}^2)$. The exterior identifications of Proposition~\ref{prop:couplednet} map $W_0(f)$ to a multiple of $W_I(f)$, since $F_f$ and $F_f^I$ differ by a constant. Finally, $\Theta$ preserves the Weyl subalgebra, $\Theta W_0(f)=W_0(\vartheta^Tf)$, which is algebraic asymptotic completeness \eqref{eq:normalises-U} for the Weyl subalgebras. Hence the slice map $(\mathrm{id}\otimes\sigma)\circ\iota_{\mathcal{M}}^{-1}$ on $\mathfrak{W}(\mathcal{M},L_0)$ is a preparation map for every probe state $\sigma$, which is the case $E=\mathrm{id}$ of Proposition~\ref{prop:prepE}, and the induced observables are given by \eqref{eq:induced-FV}.
\end{remark}
For the full algebra, we tentatively assume the Haag property as a further axiom. One hope is to develop a better understanding of the relationship between the dynamical C*-algebra and the algebra of observables in the perturbative approach. There,  the on-shell algebra of the free theory has the Haag property (Theorem~\ref{thm:haag}), so the construction of an appropriate isomorphism between the two approaches could prove  the Haag property for an appropriate subalgebra of the dynamical C*-algebra. 

%% file: part4.tex
 \section{Perturbative algebraic quantum field theory}\label{sec:pAQFT}

The structure of the dynamical C*-algebra is motivated by results regarding the \emph{formal S-matrix} in renormalised perturbative algebraic quantum field theory (pAQFT). This object is a fully mathematically rigorous modification of the \emph{Dyson formula}, in an approach which simultaneously handles the \emph{St\"uckelberg} divergences caused by the appearance of sharp cutoffs (characteristic functions for compact spacetime regions) and \emph{Ultraviolet} (UV) divergences by using the causal approach of Epstein and Glaser to renormalisation \cite{AIHPA_1973__19_3_211_0}. Perturbative AQFT combines local algebras with deformation quantisation and causal renormalisation \cite{BDF,Vienna,Book,Due19}. Its objects are formal power series rather than, automatically, completed \(C^*\)-algebras of bounded operators. We introduce the relevant background to fix our notation, then show how this approach may be applied to measurement schemes.

\subsection{Preliminaries on pAQFT}
\subsubsection{Kinematics and the off-shell setting}\label{sec:kinematics}

In the perturbative approach, QFT models are constructed by deforming a classical field theory model. The notion of deformation is two-fold, with the transition from the classical to quantum theory correlating mathematically to the deformation of the pointwise product of functionals on the configuration space and the transition from a free to an interacting theory corresponding to the deformation of the maps between the algebras themselves.

We give a brief introduction to the structures of pAQFT here, with particular emphasis on formulating the approach when the configuration space is described as the space of smooth sections of a rank 2 trivial bundle as in Section~\ref{sec:dyn_Cstar}. 

The Lagrangian $L$ is split into a free part depending on the underlying field to quadratic order $L_0$ and the interaction term $I$. The interacting quantum theory is constructed in two stages: the theory described by $L_0$ is quantised via \emph{deformation quantisation}, and then the interaction is reintroduced using causal perturbation theory.

Let $P$ be the field operator of the free part $L_0$, we assume it to be Green-hyperbolic (in the sense of Definition~\ref{def:green}). Let $\Delta^R$ and $\Delta^A$ be its retarded and advanced Green functions. Let $\mathrm{Sol}$ be its space of smooth solutions \eqref{eq:Sol}. In this section, $J^\pm$, $J=J^+\cup J^-$, causal complements $\mathcal{K}^\perp=\mathcal{M}\setminus J(\mathcal{K})$, causal hulls $\mathcal{K}^\lozenge=J^+(\mathcal{K})\cap J^-(\mathcal{K})$ and Cauchy surfaces refer to the background metric $g$ of Section~\ref{sec:dyn_Cstar}, with respect to which $P$ is Green-hyperbolic.

The classical theory is specified by the Lagrangian and configuration space as before, endowed with a Poisson structure from the \emph{Peierls bracket}, which is defined for functionals $F,G$ relative to the Pauli--Jordan function as:
\begin{equation}
    \{F,G\}(\Phi)=\langle F^{(1)}(\Phi),\Delta G^{(1)}(\Phi) \rangle
\end{equation}
A class of functionals which, unlike the microcausal functionals, is closed under this bracket (and under the star product introduced below) is given by the \emph{equicausal functionals} $\Feq$ introduced in \cite{hawkins2024novelclassfunctionalsperturbative} as a subset of the microcausal functionals (Definition~\ref{def:equicausal}). 
The free theory is constructed using the \emph{star product} $\star$ on the appropriate space of functionals, which is a deformed version of the pointwise product, defined by a power series: 
\begin{equation}
    F\star G= \sum_{j=0}^\infty \hbar^jB_j(F,G),
\end{equation}
for some bidifferential operators $B_j$, subject to the conditions

\begin{align*}
B_0(F,G)&=F\cdot G, \\
B_1(F,G)-B_1(G,F)&= i  \{F,G\}.
\end{align*}
These conditions capture the recovery of the pointwise product in the classical limit $\hbar \rightarrow 0$ and the replacement of canonical brackets with commutators---the Peierls bracket is equivalent to the canonical bracket, when the latter exists \cite{Vienna}.  Na\"ively, the star product then takes the form: 

\begin{equation}\label{star}
    (F\star G)(\Phi)= \sum_{j=0}^\infty \frac{\hbar^j}{j!}\langle F^{(j)}(\Phi),(\tfrac{i}{2}\Delta)^{\otimes j} G^{(j)}(\Phi) \rangle.
\end{equation}

In practice, we compute the star product using the formal notation: \begin{equation}
    (F\star G)(\Phi)= e^{\tfrac{i\hbar}{2}\langle \Delta,\frac{\delta^2}{\delta \Phi_1 \delta \Phi_2} \rangle}F(\Phi_1)G(\Phi_2)\bigg|_{\Phi_1=\Phi_2=\Phi}
\end{equation}
where $\Delta$ is the Pauli--Jordan function of $P$ (Definition~\ref{def:green}), a matrix acting on $\Phi=(\varphi,\psi)$, and $\tfrac{\delta}{\delta \Phi}$ is formally given by the vector with entries given by $\tfrac{\delta}{\delta \varphi}$ and $\tfrac{\delta}{\delta \psi}$. Note that this matrix for the uncoupled theory will always be diagonal.

The star product as written above is only well-defined for the regular functionals. This issue is circumvented by noting that the covectors in the wave front set of the causal propagator are comprised of two parts in directions along the closed past and future lightcones $\overline{V}_\pm$. This leads to the introduction of the \emph{Hadamard two-point function} $\Delta^+=\frac{i}{2}\Delta+H$, where $H$ is symmetric and is chosen such that $\Delta^+$ is a positive, distributional bisolution to the field equation induced by the equation of motion operator $P$, i.e. 

\begin{align*}
(P\otimes \mathbf{1})\Delta^+&=0 \\
(\mathbf{1} \otimes P)\Delta^+&=0,
\end{align*}
and satisfies the microlocal spectrum condition of \cite{Radzikowski1996}. Here, following \cite{hawkins2024novelclassfunctionalsperturbative}, we use a more general hypothesis, namely that
there is a closed cone $\mathcal{V}$ in the cotangent bundle with the zero section removed, $\dot T^*\mathcal{M}$, whose convex hull does not meet the zero section, such that \cite[eq.~(6)]{hawkins2024novelclassfunctionalsperturbative}
\[
\mathrm{WF}(\Delta)\subseteq\big(\mathcal{V}\times(-\mathcal{V})\big)\cup\big((-\mathcal{V})\times\mathcal{V}\big),\qquad \mathrm{WF}(\Delta^+)\subseteq\mathcal{V}\times(-\mathcal{V}).
\]
This is more general than in \cite{Radzikowski1996}: it is satisfied by the Hadamard two-point functions of \cite{Radzikowski1996}, with $\mathcal{V}$ the set of non-zero future-directed causal covectors. The replacement of $\tfrac{i}{2}\Delta$ by $\Delta^+$ in \eqref{star} allows the extension of the star product to the \emph{equicausal functionals}.

For $n\in\mathbb{N}$ let $\Gamma_n\doteq\mathcal{V}^{\dot\times n}\cup(-\mathcal{V})^{\dot\times n}\subseteq\dot T^*\mathcal{M}^n$, where $\mathcal{V}^{\dot\times n}$ is the set of non-zero covectors $(\xi_1,\dots,\xi_n)$ such that, for each $i$, $\xi_i\in\mathcal{V}$ or $\xi_i=0$ \cite[Def.~2.9, Def.~4.1]{hawkins2024novelclassfunctionalsperturbative}.
	
	\begin{definition}\label{def:equicausal}
		A functional $F$ is \emph{microcausal} \cite[Def.~4.1]{hawkins2024novelclassfunctionalsperturbative} if $\mathrm{WF}(F^{(n)}(\Phi))\cap\Gamma_n=\emptyset$ for all $n\in\mathbb{N}$ and $\Phi\in\mathcal{E}$. It is \emph{equicausal} \cite[Def.~5.1]{hawkins2024novelclassfunctionalsperturbative} if, in addition, for every compact set $C\subseteq\mathcal{E}$ and every $n\in\mathbb{N}$ the family $\{F^{(n)}(\Phi):\Phi\in C\}$, extended by continuity to linear functionals on the space $\mathscr{D}'_{\Gamma_n}(\mathcal{M}^n)$ of distributional sections with wave front set in $\Gamma_n$, endowed with its normal topology \cite[Def.~2.7]{hawkins2024novelclassfunctionalsperturbative}, is equicontinuous. We denote by $\Feq$ the space of compactly supported equicausal functionals.
	\end{definition}
	
	Local functionals, such as the smeared fields $\Phi(f)$, and Wick polynomials are equicausal \cite[Thms.~5.8, 5.9]{hawkins2024novelclassfunctionalsperturbative}.

On a general curved spacetime, the decomposition is not unique and two choices $H,H'$ of the symmetric part induce isomorphic $\star$-products---related by an equivalence in the sense of formal power series. The intertwining map for products $\star_H,\star_{H'}$ is called a deformation or \emph{gauge transformation} in the nomenclature of formal deformation quantisation. The explicit formula is 

\begin{equation}\label{eq:gauge}
    \alpha_H\doteq e^{\frac{\hbar}{2}D_H},
\end{equation}
where, in terms of formal integral kernels, $D_H=\langle H, \frac{\delta^2}{\delta \Phi^2} \rangle$. The equivalence for the two star products is then by: 
\begin{equation}
    F\star_{H'}G=\alpha^{-1}_{H-H'}((\alpha_{H-H'}F) \star_H (\alpha_{H-H'}G)).
\end{equation}
This is the requisite information to define the \emph{quantum algebra for the free theory}, $\mathfrak{A}$. In Section~\ref{sec:pAQFT}, $\mathfrak{A}$, $\mathfrak{A}^H$ and $\mathfrak{A}_{\mathrm{os}}$ denote perturbative algebras, not the dynamical C*-algebras of Section~\ref{sec:dyn_Cstar}. It is the space of families of functionals $(F_H)$, labelled by \emph{all} possible choices of Hadamard two-point function $\Delta^+$, i.e.\ of its symmetric part $H$, which satisfy the compatibility conditions $F_{H'}=\alpha_{H'-H}F_H$. The product is defined by $(F\star G)_H=F_H\star_H G_H$ \cite[Sec.~3.5]{Vienna}. 

For a given $H$, we write $F_H \in \mathfrak{A}^H$, where $\mathfrak{A}^H$ denotes the space of equicausal functionals under the star product induced by $H$. For open $\mathcal{O}\subseteq\mathcal{M}$ we set $\Feq(\mathcal{O})\doteq\{F\in\Feq:\supp F\subseteq\mathcal{O}\}$ and $\mathfrak{A}^H(\mathcal{O})\doteq\Feq(\mathcal{O})[[\hbar]]$. 

A family of coherent states on $\mathfrak{A}$ may now be defined in terms of evaluation functionals---namely the family $\omega_{H,\Phi}$ labelled by the choice of the symmetric part $H$ and an on-shell configuration $\Phi$ is obtained through the assignment:

\begin{equation}
    \omega_{H,\Phi}(F)=\alpha_H(F)(\Phi)=F_H(\Phi).
\end{equation}
This is an (algebraic) state because the two-point function is positive. In particular, there is a distinguished state on $\mathfrak{A}^H$ given by evaluation at the zero section: 
\begin{equation}
    \omega_{H,0}(F)=F(0).
\end{equation}
By the above prescription for states as evaluation functionals, each realisation of the quantum algebra for the free theory has its own `evaluation at 0' state. This state enjoys the property of having two-point function given exactly by $\hbar\Delta^+$. This state is further distinguished, e.g. in the causal set programme, where insisting on further conditions on $\Delta^+$ sees $\omega_{H,0}=\omega_{SJ}$ where $\omega_{SJ}$ is the \emph{Sorkin--Johnston state}, see \cite{Dable_Heath_2020}. On globally hyperbolic spacetimes, however, the Sorkin--Johnston state is in general not Hadamard \cite[Thm.~4.2]{FewsterVerch2012SJ}, so in that case it is not of the form $\omega_{H,0}$ for any choice of the symmetric part  $H$.

\begin{remark}
The gauge transformations \eqref{eq:gauge} are changes of normal ordering. The element of $\mathfrak{A}$ whose $H$-component is a functional $F$ is interpreted as the normal-ordered quantity $:\!F\!:_H$, formally $\alpha_H^{-1}F$ in the realisation \eqref{star} \cite[Sec.~6.2.1, eq.~(6.3)]{Book}. Its $H'$-component is $\alpha_{H'-H}F$. For instance, the element with $H$-component $\Phi(x)\Phi(y)$ has $H'$-component $\Phi(x)\Phi(y)+\hbar(H'-H)(x,y)$, i.e.\ $:\!\Phi(x)\Phi(y)\!:_H\,=\,:\!\Phi(x)\Phi(y)\!:_{H'}+\hbar(H'-H)(x,y)$. Since $H'-H$ is smooth, this change of normal ordering is well defined also at $x=y$, i.e.\ for Wick powers, and the state $\omega_{H,0}$ vanishes on the $H$-normal-ordered products of fields. 
\end{remark}

Finally, in order to reintroduce the interaction, we require a further product on $\mathfrak{A}$. The time-ordered product $\cdot_T$ is a commutative product defined by the property

\[
F\cdot_T G =
\begin{cases} 
F\star G, & \text{if } \supp G \prec \supp F \\ 
G \star F, & \text{if } \supp F \prec \supp G
\end{cases}
\]

Clearly, the time-ordered product is dependent on the choice of $H$. Replacing $\frac{i}{2}\Delta$ in \eqref{star} by the Dirac propagator $i\Delta^D$ (Definition~\ref{def:green}) is a sufficient prescription for regular functionals. For symmetric products of this form, there exists a generating functional. For $\cdot_T$ we have the \emph{time-ordered exponential}. As a formal power series, we have:

\begin{equation}
    S(F)\doteq e_T^{iF/\hbar}=\sum_{n=0}^\infty \frac{i^n}{n! \hbar^n}\underbrace{F\cdot_T\dots\cdot_TF.}_{n \,\text{times}}
\end{equation}
The $n$-fold time-ordered product is of central importance to the general approach---it is convenient to utilise the notation 

\begin{equation*}
    T_n(F_1\otimes\dots\otimes F_n) \doteq F_1\cdot_T\dots\cdot_TF_n.
\end{equation*}

The extension to local, non-linear functionals---referred to as the \emph{renormalisation problem}. This is not as simple as the extension of the star product, since the analogous procedure of replacing the Dirac propagator by the \emph{Feynman propagator} $\Delta^F \doteq i\Delta^D+H$ remains ill-defined on the equicausal functionals, since the wave front set is not one-sided like that of $\Delta^+$, so the pointwise multiplication of $\Delta^F$ cannot be uniquely defined.

The mathematically rigorous extension to local functionals is the content of the aforementioned recursive Epstein--Glaser procedure. We recall the details here. We seek to construct the $n$-fold time-ordered products $T_n: \Floc(\mathcal{M})^{\otimes n} \rightarrow \Feq[[\hbar]]$. We first formulate the axioms these products should obey:
\begin{enumerate}[(T1)]
\item \textbf{(Causal factorisation).} Let $F_1,\dots,F_n \in \Floc(\mathcal{M})$ be such that the support of the functionals $\supp F_i, \, i=1,\dots ,k$ is later than that of $F_j,\ j=k+1, \dots, n$. Then $$T_n(F_1\otimes\dots\otimes F_n)=T_k(F_1\otimes\dots\otimes F_k)\star T_{n-k}(F_{k+1}\otimes\dots\otimes F_n)$$
\item \textbf{(Starting element).} We have $T_0=1$ and $T_1=\text{id}.$
\item \textbf{(Symmetry).} We have $T_n(F_1 \otimes \dots \otimes F_n)=T_n(F_{\sigma(1)}\otimes \dots \otimes F_{\sigma(n)})$ for all $\sigma \in S_n$, where $S_n$ is the symmetric group on $n$ elements. 
\item {\textbf{(Product rule)}} The functional $T_n(F_1 \otimes \dots \otimes F_n)$ depends only on the field configurations via the functional derivative of the functionals $F_1, \dots, F_n$, i.e. 
$$\frac{\delta}{\delta \Phi} T_n(F_1 \otimes \dots \otimes F_n)=T_n(\tfrac{\delta F_1}{\delta \Phi} \otimes \dots\otimes F_n)+\dots + T_n(F_1\otimes \dots \tfrac{\delta F_n}{\delta \Phi})$$
\end{enumerate}

That such a product exists can be found in, e.g. \cite{Brunetti_2000}. Besides (T1)--(T4), the further standard conditions on the time-ordered products \cite{Brunetti_2000,Book} are understood to hold, in particular unitarity, $S(F)^*\star S(F)=1$ for real $F$; it is used below where $\Theta$ is treated as a $\star$-automorphism and where renormalisation changes $S(\lambda I)$ only by a phase. It is not known in general whether the time-ordered products obtained by the Epstein--Glaser construction are equicausal functionals \cite[Sec.~8]{hawkins2024novelclassfunctionalsperturbative}. We assume, as a standing hypothesis, that the time-ordered products of the local functionals used below take values in $\Feq[[\hbar]]$, so that their $\star$-products are defined. The ambiguity in defining these maps (called \emph{renormalisation ambiguity} in the physics nomenclature) is controlled by the action of the renormalisation group.

The $n$-fold time-ordered products induce the \emph{renormalised time-ordering operator} $\Tcal$ on multilocal functionals, i.e.\ on sums of pointwise products of local functionals,
\[
 \Tcal(F_1\cdots F_n)\doteq T_n(F_1\otimes\dots\otimes F_n)
\]
for local functionals $F_1,\dots,F_n$ vanishing at $\Phi=0$, and the \emph{renormalised time-ordered product} $F\cdot_TG\doteq\Tcal\big(\Tcal^{-1}F\cdot\Tcal^{-1}G\big)$ on the image of $\Tcal$ \cite{FR_BV}, see also \cite[Def.~6.9]{Book}. From now on, $\Tcal$ and $\cdot_T$ denote these renormalised objects; when the realisation has to be displayed, we write $\Tcal^H$. Since $T_1=\mathrm{id}$, $\Tcal$ acts as the identity on local functionals, and $S(F)=\Tcal(e^{iF/\hbar})$ for local $F$. On regular functionals, $\Tcal=\exp\big(\tfrac\hbar2\langle\Delta^F,\tfrac{\delta^2}{\delta\Phi^2}\rangle\big)$ with the Feynman propagator $\Delta^F$ defined above, and $\cdot_T$ is given by the prescription above, so computations with Feynman graphs make sense verbatim. For local functionals, the distributions that appear in these graphs, in particular products of Feynman propagators at coinciding points, have to be extended, i.e.\ renormalised, by the standard methods \cite{Brunetti_2000}.

\subsubsection{Going on-shell}\label{subsubsec:onshell}
In this section we review how to pass to the on-shell setting from the off-shell algebra $\mathfrak{A}$.	We use primarily the results of \cite{hawkins2024novelclassfunctionalsperturbative} and apply them in the proof of the Haag property in Section~\ref{subsubsec:haag}. Throughout this subsection and the next we fix the symmetric part $H$ of a Hadamard two-point function $\Delta^+$ and work with $\mathfrak{A}^H$, in the notation of Section~\ref{sec:kinematics}.
	
\begin{definition}[Multivector fields] A \emph{$k$-vector field} is a smooth map $X$ from $\mathcal{E}$ to the compactly supported, antisymmetric distributional sections over $\mathcal{M}^k$ (for $k=0$, a functional); its support is the closure of $\bigcup_{\Phi\in\mathcal{E}}\big(\supp X^{(1)}(\Phi)\cup\pi_1\supp X(\Phi)\big)$, where $\pi_1$ is the projection onto the first factor. 
\end{definition}

We denote by $\mathcal{X}^k$ the compactly supported $k$-vector fields and $\mathcal{X}^0$ consists of the compactly supported functionals \cite[Defs.~2.16, 2.17]{hawkins2024novelclassfunctionalsperturbative}. 

\begin{definition}
A $k$-vector field $X$ is \emph{microcausal}, respectively \emph{equicausal}, if the conditions of Definition~\ref{def:equicausal} hold with the distributions $X^{(n)}(\Phi)$ on $\mathcal{M}^{n+k}$ and the cones $\Gamma_{n+k}$ in place of $F^{(n)}(\Phi)$ and $\Gamma_n$ \cite[Defs.~4.1, 5.1]{hawkins2024novelclassfunctionalsperturbative}. We denote by $\mathcal{X}^k_{\mathrm{ec}}\subseteq\mathcal{X}^k$ the compactly supported equicausal $k$-vector fields. In particular $\mathcal{X}^0_{\mathrm{ec}}=\Feq$.
\end{definition}

$\Feq[[\hbar]]$ is closed under $\star_H$, and $\mathcal{X}_{\mathrm{ec}}[[\hbar]]$ with the star product of \cite[eq.~(36)]{hawkins2024novelclassfunctionalsperturbative} and the differential $\delta$ below is a differential graded algebra \cite[Sec.~7, Prop.~7.3, Thm.~7.4]{hawkins2024novelclassfunctionalsperturbative}.

\begin{definition}
 The \emph{Koszul differential} $\delta\colon\mathcal{X}^k\to\mathcal{X}^{k-1}$ is defined by $(\delta X)(\Phi)\doteq X(\Phi)(P\Phi,\,\cdot\,)$, i.e.\ the contraction of the first argument of $X(\Phi)$ with $P\Phi$.
\end{definition} 
  In particular, for $k=1$, $(\delta X)(\Phi)=\langle X(\Phi),P\Phi\rangle$ \cite[eq.~(8)]{hawkins2024novelclassfunctionalsperturbative}, so $\delta$ maps vector fields to functionals that vanish on-shell (i.e. on $\mathrm{Sol}$). 
 
  Let $\iota\colon\mathrm{Sol}\to\mathcal{E}$ be the inclusion and $\iota^*F\doteq F|_{\mathrm{Sol}}$. This gives the complex
\[
\cdots\xrightarrow{\;\delta\;}\mathcal{X}^2\xrightarrow{\;\delta\;}\mathcal{X}^1\xrightarrow{\;\delta\;}\mathcal{X}^0\xrightarrow{\;\iota^*\;}\iota^*(\mathcal{X}^0)\longrightarrow0
\]
and its subcomplex $(\mathcal{X}^\bullet_{\mathrm{ec}},\delta)$ \cite[Secs.~3, 6]{hawkins2024novelclassfunctionalsperturbative}. The kernel of $\iota^*$ is the \emph{on-shell ideal}, i.e.\ the ideal of functionals that vanish on $\mathrm{Sol}$ \cite[Sec.~3]{hawkins2024novelclassfunctionalsperturbative}.

In \cite{hawkins2024novelclassfunctionalsperturbative} one uses a homotopical argument to prove the time-slice property for the on-shell algebra. We will recall some of the key definitions here and list the results that we will use in the proof of the Haag property below. 

 Let $\Sigma_\pm$ be Cauchy surfaces with $\Sigma_+\subseteq I^+(\Sigma_-)$, and let $\theta\in C^\infty(\mathcal{M})$ with $\theta=0$ on $J^-(\Sigma_-)$ and $\theta=1$ on $J^+(\Sigma_+)$. Then $\{\theta=0\}\subseteq J^-(\Sigma_+)$ is future compact and $\{\theta=1\}\subseteq J^+(\Sigma_-)$ is past compact, so $\theta$ is a cut-off function in the sense of \cite[Sec.~3]{hawkins2024novelclassfunctionalsperturbative}. Moreover, $\supp\theta\subseteq J^+(\Sigma_-)$ and $\supp(1-\theta)\subseteq J^-(\Sigma_+)$, so for $h\in\mathcal{E}$, $\theta h$ has past compact and $(1-\theta)h$ future compact support, and we define \cite[Sec.~3, eq.~(9)]{hawkins2024novelclassfunctionalsperturbative}
\begin{equation}\label{eq:gamma0def}
\alpha h\doteq\Delta^A\big((1-\theta)h\big)+\Delta^R(\theta h),\qquad \gamma_\lambda\Phi\doteq\Phi+(\lambda-1)\,\alpha P\Phi,\quad\lambda\in[0,1].
\end{equation}
Since $P\alpha h=h$, the map $\gamma_0$ takes values in $\mathrm{Sol}$, $\gamma_0\Phi=\Phi$ for $\Phi\in\mathrm{Sol}$, and $\gamma_1$ is the identity. We write $\gamma_0^*F\doteq F\circ\gamma_0$. In degree $0$, the homotopy of \cite[eq.~(13)]{hawkins2024novelclassfunctionalsperturbative} is the map $\mathcal{H}_0\colon\mathcal{X}^0\to\mathcal{X}^1$ given by
\[
\big\langle(\mathcal{H}_0F)(\Phi),h\big\rangle=\int_0^1\big\langle F^{(1)}(\gamma_\lambda\Phi),\alpha h\big\rangle\,d\lambda .
\]

\begin{theorem}\label{thm:HRV}
Let $\theta$, $\gamma_0$ and $\mathcal{H}_0$ be as above. The following results hold \cite{hawkins2024novelclassfunctionalsperturbative}.
\begin{enumerate}[(i)]
\item For every $F\in\mathcal{X}^0$, $F=\delta\mathcal{H}_0F+\gamma_0^*F$ \cite[Prop.~3.2, eq.~(16)]{hawkins2024novelclassfunctionalsperturbative}.
\item If $F\in\Feq$, then $\gamma_0^*F\in\Feq$ and $\mathcal{H}_0F\in\mathcal{X}^1_{\mathrm{ec}}$ \cite[Prop.~6.1]{hawkins2024novelclassfunctionalsperturbative}.
\item (Time slice.) For a region $\mathcal{N}\subseteq\mathcal{M}$ containing a Cauchy surface, let $\mathcal{X}_{\mathrm{ec}}(\mathcal{N})\doteq\{X\in\mathcal{X}_{\mathrm{ec}}:\supp X\subseteq\mathcal{N}\}$. Then the inclusion $\mathcal{X}_{\mathrm{ec}}(\mathcal{N})\to\mathcal{X}_{\mathrm{ec}}$ is a quasi-isomorphism \cite[Thm.~3.4, Thm.~6.2]{hawkins2024novelclassfunctionalsperturbative}.
\end{enumerate}
\end{theorem}

Items (i) and (ii) of Theorem~\ref{thm:HRV} imply that the ideal of functionals that vanish on  
$\mathrm{Sol}$ is given as the image of $\delta$. One says that it is \emph{generated by the equations of motion}.
To see it, note that if $F\in\Feq$ vanishes on $\mathrm{Sol}$, then $\gamma_0^*F=0$, since $\gamma_0$ takes values in $\mathrm{Sol}$. Hence $F=\delta\mathcal{H}_0F$ with $\mathcal{H}_0F\in\mathcal{X}^1_{\mathrm{ec}}$. Conversely, $\delta X$ vanishes on $\mathrm{Sol}$ for every $X\in\mathcal{X}^1_{\mathrm{ec}}$. Therefore
\begin{equation}\label{eq:onshellideal}
\{F\in\Feq: F|_{\mathrm{Sol}}=0\}=\delta\mathcal{X}^1_{\mathrm{ec}},
\end{equation}
and $F=\delta\mathcal{H}_0F$ for every $F$ in this set. 

We are now ready to introduce the \emph{on-shell algebra.} Let
\[
\mathfrak{J}\doteq\Big\{\textstyle\sum_k\hbar^kA_k\in\Feq[[\hbar]]\;:\;A_k|_{\mathrm{Sol}}=0\ \text{for all}\ k\Big\}.
\]
By \eqref{eq:onshellideal}, $\mathfrak{J}$ consists of the formal power series of functionals generated by the equations of motion, and $\Feq/(\mathfrak{J}\cap\Feq)\cong\iota^*(\Feq)$ is the zeroth homology of the Koszul complex $(\mathcal{X}^\bullet_{\mathrm{ec}},\delta)$.

\begin{lemma}\label{lem:osideal}
$\mathfrak{J}$ is a two-sided ideal of $(\Feq[[\hbar]],\star_H)$, and $\alpha_{H'-H}$ maps $\mathfrak{J}$ onto $\mathfrak{J}$ for every other choice $H'$ of the symmetric part of a Hadamard two-point function.
\end{lemma}
\begin{proof}
Let $G\in\Feq$ vanish on $\mathrm{Sol}$, and write $G=\delta X$ with $X=\mathcal{H}_0G\in\mathcal{X}^1_{\mathrm{ec}}$, as in \eqref{eq:onshellideal}. For $\Phi\in\mathrm{Sol}$ and $n\geq1$, the term $\langle X^{(n)}(\Phi)[\Psi_1,\dots,\Psi_n],P\Phi\rangle$ vanishes, so
\[
G^{(n)}(\Phi)[\Psi_1,\dots,\Psi_n]=\sum_{i=1}^n\big\langle X^{(n-1)}(\Phi)[\Psi_1,\dots,\widehat{\Psi_i},\dots,\Psi_n],P\Psi_i\big\rangle .
\]
In each term, $P$ acts on one argument of $G^{(n)}(\Phi)$. Since $(P\otimes\mathbf{1})\Delta^+=(\mathbf{1}\otimes P)\Delta^+=0$, the term vanishes when this argument is contracted with $\Delta^+$, in either variable of $\Delta^+$ (these contractions are well-defined by the usual wave front set argument  as $P$ does not enlarge wave front sets). Hence all terms of order $n\geq1$ of $(F\star_HG)(\Phi)$ and $(G\star_HF)(\Phi)$ vanish, and so does the term $F(\Phi)G(\Phi)$ of order zero. Thus $F\star_HG$ and $G\star_HF$, which are in $\Feq[[\hbar]]$ \cite[Sec.~7]{hawkins2024novelclassfunctionalsperturbative}, vanish on $\mathrm{Sol}$ for all $F\in\Feq$. 

For the second statement, $w\doteq H'-H$ is a smooth symmetric bisolution of $P$. For all $\Phi\in\mathcal{E}$, the same computation with $n=2$ gives $D_wG=\delta Y$, where $Y(\Phi)\doteq\langle X^{(2)}(\Phi),w\rangle$ is the contraction of the two derivative arguments of $X^{(2)}(\Phi)$ with $w$. Iterating, $D_w^mG$ vanishes on $\mathrm{Sol}$ for all $m$, and hence so does $\alpha_wG=e^{\frac{\hbar}{2}D_w}G$. The same holds with $H$ and $H'$ interchanged.
\end{proof}

We define the \emph{on-shell algebra} as the algebra of on-shell functionals,
\[
\mathfrak{A}_{\mathrm{os}}\doteq\iota^*\big(\Feq[[\hbar]]\big)=\Big\{\textstyle\sum_k\hbar^kA_k|_{\mathrm{Sol}}\;:\;A_k\in\Feq\Big\},\qquad (\iota^*F)\star_H(\iota^*G)\doteq\iota^*(F\star_HG),
\]
It follows from the discussion above that
$$\mathfrak{A}_{\mathrm{os}}\cong\Feq[[\hbar]]/\mathfrak{J}\,.$$ 
The on-shell algebra is the perturbative counterpart of the on-shell relation (iii) of Section~\ref{sec:dyn_Cstar}. The local algebras are $\mathfrak{A}_{\mathrm{os}}(\mathcal{O})\doteq\iota^*(\mathfrak{A}^H(\mathcal{O}))$, the restrictions to $\mathrm{Sol}$ of the functionals in $\Feq(\mathcal{O})[[\hbar]]$. By Lemma~\ref{lem:osideal}, the maps $\alpha_{H'-H}$, which do not enlarge supports, induce isomorphisms $\iota^*F\mapsto\iota^*(\alpha_{H'-H}F)$ between the on-shell algebras for $H$ and $H'$ that preserve the local algebras, so the net does not depend on $H$ up to isomorphism. It inherits isotony and Einstein causality from $\mathfrak{A}$, and it satisfies the time-slice property, by Theorem~\ref{thm:HRV}(iii). 

\subsection{The Haag property}\label{subsubsec:haag}
We now show that the on-shell net $\mathcal{O}\mapsto\mathfrak{A}_{\mathrm{os}}(\mathcal{O})$ of Section~\ref{subsubsec:onshell} has the Haag property. For the free scalar field, the Haag property of the algebra generated by the smeared linear fields is proved in \cite[App.~C]{fewster2020quantum}.

\begin{lemma}\label{lem:cutoff}
Let $\mathcal{K}\subseteq\mathcal{M}$ be compact and let $\mathcal{O}\subseteq\mathcal{M}$ be open with $\mathcal{K}^\lozenge\subseteq\mathcal{O}$. There are Cauchy surfaces $\Sigma_\pm$ with $\Sigma_+\subseteq I^+(\Sigma_-)$ and a smooth function $\theta\colon\mathcal{M}\to[0,1]$ with $\theta=0$ on $J^-(\Sigma_-)$ and $\theta=1$ on $J^+(\Sigma_+)$, such that $\supp(d\theta)\cap J(\mathcal{K})$ is a compact subset of $\mathcal{O}$.
\end{lemma}
\begin{proof}
Following the cut-off construction of \cite[Lemma~3.1(i)]{FewsterVerch2012DL} (cf.\ \cite[Lemma~A.3]{Dimock1980}), choose a Cauchy temporal function $\tau$ \cite{BernalSanchez2005} and $a<b$ with $\mathcal{K}\subseteq\tau^{-1}((a,b))$. Set $\Sigma_-=\tau^{-1}(a)$ and $\Sigma_+=\tau^{-1}(b)$. The closed sets
\[
C_\pm\doteq\big(J^\pm(\mathcal{K})\setminus\mathcal{O}\big)\cup J^\pm(\Sigma_\pm)
\]
are disjoint: $\mathcal{K}^\lozenge\subseteq\mathcal{O}$ separates the first terms, and the bounds on $\tau$ exclude the remaining intersections. Choose a smooth $\theta\colon\mathcal{M}\to[0,1]$ equal to $0$ near $C_-$ and $1$ near $C_+$. Then $\supp(d\theta)\cap J(\mathcal{K})$ lies in $\mathcal{O}$ and is a closed subset of the compact set $J(\mathcal{K})\cap\tau^{-1}([a,b])$ \cite[Sec.~A.5]{BGP2007}, as required.
\end{proof}

\begin{theorem}[Haag property of the on-shell net]\label{thm:haag}
Let $\mathcal{K}\subseteq\mathcal{M}$ be compact, let $\mathcal{O}\subseteq\mathcal{M}$ be open with $\mathcal{K}^\lozenge\subseteq\mathcal{O}$, and let $A\in\Feq[[\hbar]]$. If, for every $f\in\mathscr{D}(\mathcal{K}^\perp)$, the commutator $A\star_H\Phi(f)-\Phi(f)\star_HA$ vanishes on $\mathrm{Sol}$ (order by order in $\hbar$), then there is $B\in\mathfrak{A}^H(\mathcal{O})$ with $B|_{\mathrm{Sol}}=A|_{\mathrm{Sol}}$, that is, $A|_{\mathrm{Sol}}\in\mathfrak{A}_{\mathrm{os}}(\mathcal{O})$. In particular, if $a$ commutes with every element of $\mathfrak{A}_{\mathrm{os}}(\mathcal{N})$ for every region $\mathcal{N}\subseteq\mathcal{K}^\perp$, then $a\in\mathfrak{A}_{\mathrm{os}}(\mathcal{O})$ for every open causally convex $\mathcal{O}\supseteq\mathcal{K}$.
\end{theorem}
\begin{proof}
Write $A=\sum_k\hbar^kA_k$. Since the smeared field is linear,
$[A,\Phi(f)]_{\star_H}=i\hbar\langle A^{(1)},\Delta f\rangle$, so the hypothesis gives
\begin{equation}\label{eq:haag-der}
\langle A_k^{(1)}(\Psi),\Delta f\rangle=0
\qquad(\Psi\in\mathrm{Sol},\ f\in\mathscr{D}(\mathcal{K}^\perp),\ k\geq0).
\end{equation}

Choose $\theta$ as in Lemma~\ref{lem:cutoff}, so that
$Z\doteq\supp(d\theta)\cap J(\mathcal{K})$ is a compact subset of $\mathcal{O}$,
and set $B_k\doteq\gamma_0^*A_k=A_k\circ\gamma_0$, with $\gamma_0$ as in
\eqref{eq:gamma0def}. By Theorem~\ref{thm:HRV}(ii), $B_k\in\Feq$.
Moreover, $B_k|_{\mathrm{Sol}}=A_k|_{\mathrm{Sol}}$, since $\gamma_0$ is the identity on solutions.
It remains to show that $\supp B_k\subseteq Z$.

For $h\in\mathscr{D}(\mathcal{M})$, from the defining properties of Green functions $\Delta^{R/A}$ follows that
\begin{equation}\label{eq:gamma0}
\gamma_0h=\Delta\big([P,\theta]h\big),\qquad
[P,\theta]h\doteq P(\theta h)-\theta Ph.
\end{equation}
If $h\in\mathscr{D}(\mathcal{M}\setminus Z)$, then
$\supp([P,\theta]h)\subseteq\supp h\cap\supp(d\theta)\subseteq\mathcal{K}^\perp$.
Thus the chain rule and \eqref{eq:haag-der}, applied at $\gamma_0\Phi\in\mathrm{Sol}$, yield
\[
\langle B_k^{(1)}(\Phi),h\rangle
=\langle A_k^{(1)}(\gamma_0\Phi),\Delta([P,\theta]h)\rangle=0.
\]
Hence $\supp B_k\subseteq Z$ by the characterisation of functional support by means of the first derivative 
\cite[Lemma~2.3.8]{BFR}.
Therefore $B\doteq\sum_k\hbar^kB_k\in\mathfrak{A}^H(\mathcal{O})$ has the required restriction.

For the final assertion, write $a=A|_{\mathrm{Sol}}$. A partition of unity
decomposes each $f\in\mathscr{D}(\mathcal{K}^\perp)$ into finitely many test functions
supported in regions $\mathcal{N}_i\subseteq\mathcal{K}^\perp$, so commutation with
the local algebras implies the hypothesis above. Every causally convex
$\mathcal{O}\supseteq\mathcal{K}$ contains $\mathcal{K}^\lozenge$, and the result follows.
\end{proof}

\subsection{Perturbative measurement schemes}\label{subsubsec:pertms}
The first step in the construction of a perturbative interacting model of quantum measurement is to construct the causal nets of formal S-matrices associated to the uncoupled and coupled theories. As in Section~\ref{sec:measurement}, `uncoupled' and `coupled' refer to the absence or presence of terms mixing system and probe degrees of freedom, irrespective of self-interactions of the individual fields. For concrete calculations, this corresponds to making a specific choice of $H$ (and hence $\Delta^+$). We choose a product realisation, $H=H_\varphi\oplus H_\psi$, corresponding to independently prepared system and probe, so that $\Delta^+$ is block diagonal; all computations below use this realisation.

For the simplest example, where the uncoupled theory does not exhibit self-interactions, the construction of the free quantum algebra is standard. Interacting fields are constructed perturbatively over the free field, as formal power series with coefficients in the free algebra. The interacting fields are generated by the relative $S$-matrix $S_{\lambda I}( F) \doteq S(\lambda I)^{-1}\star S(\lambda I+F)$ in the sense that the (retarded) \emph{quantum M\o{}ller map} through the Bogoliubov formula: 

\begin{equation}
    R_{\lambda I}(F)=-i \hbar \frac{\mathrm{d}}{\mathrm{d}t}(S(\lambda I)^{-1}\star S(\lambda I + t F)) \Big|_{t=0}
\end{equation}
where the inverse of $S(\lambda I)$ is taken with respect to the star product. Here $F$ is a local functional; for the domain of the M\o ller maps see \eqref{Mol}. An extension of the M\o ller maps to all of $\Feq$ is not known, cf.\ \cite[Sec.~8]{hawkins2024novelclassfunctionalsperturbative}. This leads to the construction of the algebra of interacting observables of the form $R_{\lambda I}(F)$, with the product $\star$. Formally, one can relate this algebra to the algebra where the product has been deformed using the M{\o}ller map, but the functionals stay the same. The deformed product is
\begin{equation}
    F \star_IG \doteq R_{\lambda I}^{-1}(R_{\lambda I}(F)\star R_{\lambda I}(G)).
\end{equation}
This is well defined for regular $F$ and $G$, see \cite[Sec.~6.2.4]{Book} for regular interactions and \cite[Prop.~3.6]{Drago_2016} for local quadratic ones; in general it requires $R_{\lambda I}(F)\star R_{\lambda I}(G)$ to lie in the range of $R_{\lambda I}$.
\begin{remark}
     It should be noted that it is a general feature of the algebraic approach that the algebras describing local observables are in general isomorphic---the important feature is the \emph{locality} or \emph{net} structure of the local algebras of observables. In the non-perturbative dynamical C*-algebra construction, we identify interacting observables with a product of free observables by the Bogoliubov formula. 
\end{remark}

\subsection{Identification of quantum observables}
As mentioned, the deformations which define the quantum theory are applied to the algebraic structures on the same set. In order to identify classical observables with their quantum counterparts, we require a \emph{quantisation map}---see \cite{hawkins2019starproductinteractingquantum} for further details. Mathematically, this is a realisation of the abstract algebra $\mathfrak{A}$ as an algebra of formal power series.

Since we take the formal S-matrices as primary in our approach, a convenient choice of quantisation map is the one allowing us to identify the quantum object, $S(F)$, with the functional $\exp(iF/\hbar)$, for local $F$. The map accomplishing this is $\alpha_H^{-1} \circ \mathcal{T}^H$, where $\mathcal{T}^H$ is the renormalised time-ordering operator of Section~\ref{sec:kinematics} in the realisation $\mathfrak{A}^H$ and $\alpha_H^{-1}$ denotes the inverse component identification, rather than a contraction operator on local functionals.

\subsection{Computations for the scattering morphism in pAQFT}

In the perturbative approach, the model of Section~\ref{Example} is described as follows. 

The star product for regular functionals is \eqref{star}, with $\Delta$ the Pauli--Jordan function $\mathbf{\Delta}$ of $\mathbf{P}_0=P_0^\varphi\oplus P_0^\psi$ (Section~\ref{Example}), which is diagonal. Introducing the interaction perturbatively amounts to introducing the time-ordered product, or computing the formal S-matrix $S(\lambda I)=e_T^{i\lambda I/\hbar}$, for $\lambda$ a formal parameter. The interaction term is a quadratic polynomial in the underlying field. The time-ordered products of $I$ require renormalisation only for closed loops (graphs without external legs), whose counterterms are c-numbers; in four spacetime dimensions only the loops with two vertices are affected. The renormalisation freedom therefore changes $S(\lambda I)$ only by a phase \cite{BDF}, which cancels in the scattering morphism \eqref{eq:scatmorph}.
The scattering morphism $\Theta$ is now interpreted in the language of pAQFT as the functional given by \begin{equation} \label{eq:scatmorph}
\Theta X \doteq S(\lambda I)^{-1}\star X \star S(\lambda I),
\end{equation}where $X$ is a formal S-matrix $S(F)$ or an element of $\Feq[[\hbar]]$, and the inverse $S(\lambda I)^{-1}$ is the inverse taken with respect to the $\star$ product. Note that this expression is perturbative both in the Planck constant $\hbar$ and the coupling constant $\lambda$. Here $S(\lambda I)$ is a formal power series in $\lambda$ whose coefficients are Laurent series in $\hbar$ \cite[Sec.~6.2.4]{Book}; identities involving S-matrices, and the ideal $\mathfrak{J}$, are understood coefficientwise in this sense. The S-matrices $S(F)$ of the probe observables are likewise formal power series in $F$ (Section~\ref{sec:kinematics}). Closed expressions such as \eqref{multiple} are a shorthand for these series; they are not elements of $\Feq((\hbar))$, since they contain arbitrarily negative powers of $\hbar$. For $F\in\Feq[[\hbar]]$, $\Theta F$ is defined by $\star$-products alone, and it contains no negative powers of $\hbar$. Indeed, $\frac{\diff}{\diff\lambda}S(\lambda I)=\frac{i}{\hbar}S(\lambda I)\cdot_TI=\frac{i}{\hbar}S(\lambda I)\star R_{\lambda I}(I)$ by \eqref{Mol}, and hence
\[
 \frac{\diff}{\diff\lambda}\Theta F=\frac{i}{\hbar}\big[\Theta F,R_{\lambda I}(I)\big]_\star .
\]
The interacting field $R_{\lambda I}(I)$ of the local functional $I$ is a formal power series in $\lambda$ whose coefficients are $\star$-products of time-ordered products of $I$; they lie in $\Feq((\hbar))$ by the standing hypothesis of Section~\ref{sec:kinematics} and contain no negative powers of $\hbar$ \cite{DutschFredenhagen2001}. Since $\frac{i}{\hbar}[\,\cdot\,,\cdot\,]_\star$ maps $\Feq[[\hbar]]\times\Feq[[\hbar]]$ into $\Feq[[\hbar]]$, the claim follows by induction on the order in $\lambda$. Since $\mathfrak{J}$ is a two-sided ideal (Lemma~\ref{lem:osideal}), $\Theta$ maps $\mathfrak{J}$ into itself, so $F|_{\mathrm{Sol}}\mapsto(\Theta F)|_{\mathrm{Sol}}$ is a well-defined map of the on-shell algebra $\mathfrak{A}_{\mathrm{os}}$. 

We first expand in $\lambda$. The S-matrices labelled by the interaction $I$ have the expansion:

\begin{align*}
    S(\lambda I) &=1+\frac{i \lambda}{\hbar}I-\frac{1}{2}\frac{\lambda^2}{\hbar^2} I \cdot_T I +\mathcal{O}(\lambda^3), \\
    S(\lambda I)^{-1} &= 1-\frac{i \lambda}{\hbar}I-\frac{1}{2} \frac{\lambda^2}{\hbar^2}I \cdot_{\bar{T}}I+\mathcal{O}(\lambda^3),
\end{align*}
where $\cdot_{\bar{T}}$ denotes the \emph{anti-time-ordered product}. The first order term is particularly simple:

\begin{equation}
    \Theta S(F)= S(F)+\frac{i\lambda}{\hbar}[S(F),I]_\star+ \mathcal{O}(\lambda^2)
\end{equation}

The closed form expression is 
\begin{equation}
   \Theta S(F) = \sum_{n \geq 0} \left ( \dfrac{i \lambda}{\hbar} \right)^n \sum_{k+l=n} \dfrac{(-1)^k}{k! \,l!} \bar{T}_k(I^{\otimes k}) \star S(F) \star T_l(I^{\otimes l})
\end{equation}

\subsubsection{Agreement of the scattering morphism with the classical scattering morphism}
The classical M\o ller maps $r_{\lambda I}$, $a_{\lambda I}$ and the classical scattering morphism $\vartheta\doteq a_{\lambda I}^{-1}\circ r_{\lambda I}$ are defined in Section~\ref{subsec:clscatt}. At the quantum level, the quantum M\o ller maps are defined by the Bogoliubov formulas:
    \begin{equation} \label{Mol}
        R_{ I}(F) \doteq S(I)^{-1} \star\left ( S(I) \cdot_T F \right), \quad A_I(F) \doteq \left( S(I) \cdot_T F \right) \star S(I)^{-1}
    \end{equation}
for $F$ in the domain of the renormalised time-ordered product \cite[Def.~6.9]{Book}, in particular for local $F$.

\begin{proposition}\label{prop:RAinv}
    For any interaction functional $I$ for which the retarded quantum M\o ller map $R_I$ and the inverse of the advanced quantum M\o ller map $A_I^{-1}$ exist, the composition 
    \begin{equation}
        R_I \circ A_I^{-1} =  \Theta.
    \end{equation}
    Here $\Theta(X)=S(I)^{-1}\star X\star S(I)$ is the scattering morphism \eqref{eq:scatmorph}, with $\lambda I$ replaced by $I$. The identity holds on the range of $A_I$.
\end{proposition}
\begin{proof}
    It follows from \eqref{Mol} that \begin{equation}
        R_I(F)= S(I)^{-1} \star A_I(F) \star S(I) = (\Theta \circ A_I)(F)
    \end{equation}
    and hence the formula follows.
\end{proof}

It is shown in \cite[Prop.~3.5]{Drago_2016} that for quadratic interactions and linear observables, the action of the \emph{quantum M\o ller maps} matches that of the classical M\o ller map counterparts. Hence, for the bilinear interaction \eqref{bilinear} and a linear observable we have the following result, which simplifies the computation of the scattering morphism considerably:

\begin{corollary}\label{cor:theta}
Let $I$ be as in \eqref{bilinear}, $f \in \mathscr{D}(\mathcal{M},\mathbb{R}^2)$ and let $\vartheta$ be the classical scattering morphism. Then \begin{equation}
\Theta \Phi(f)=\Phi( \vartheta^T f),
\end{equation}
where $\vartheta^T$ denotes the transpose, defined by reversing the arguments in the integral
kernel of $\vartheta$.
\end{corollary}
   \begin{proof}
       By Proposition~\ref{prop:RAinv}, $\Theta=R_{\lambda I}\circ A_{\lambda I}^{-1}$. With $I$ bilinear, the Yang--Feldman equations are linear, hence $r_{\lambda I}$, $a_{\lambda I}$ and $\vartheta$ are linear, and their pullbacks map linear functionals to linear functionals. On linear functionals, $R_{\lambda I}$ and $A_{\lambda I}$ coincide with these pullbacks \cite[Prop.~3.5]{Drago_2016}, so $\Theta\Phi(f)=\Phi(f)\circ a_{\lambda I}^{-1}\circ r_{\lambda I}=\Phi(f)\circ\vartheta=\Phi(\vartheta^Tf)$.
   \end{proof}

\begin{subsubsection}{Linear observable}\label{subsubsec:linobs}
In the case of the linear probe observable $F_f=\int \mathrm{d}\mu_x \psi(x)f(x)$, we can write a particularly simple expression for the formal S-matrix, since the time-ordering operator acts as the identity on linear functionals. We work in a fixed realisation $\mathfrak{A}^H$, with the product $\star_H$ and the time-ordering operator $\Tcal$ of Section~\ref{sec:kinematics}.

\begin{equation}\label{multiple}
    S(F_f)=\Tcal(e^{\frac{i}{\hbar}F_f})=e^{-\frac{1}{2\hbar}\Delta^F(f,f)}W(f_\hbar),
\end{equation}
where $W(f)\doteq e^{iF_f}$ and $f_\hbar=\frac{1}{\hbar}f$. From here to the end of Section~\ref{sec:pAQFT}, $F_f=\psi(f)$ is the linear probe functional, not the affine functional of Definition~\ref{def:weyl}, and $W(f)=e^{i\psi(f)}$ is a pointwise exponential, i.e.\ a classical functional; the Weyl operators of Definition~\ref{def:weyl} appear below as $\star$-exponentials.

For the bilinear coupling \eqref{bilinear}, the scattering morphism can be computed to all orders in $\lambda$ using $\star$-exponentials. For a linear functional,
\[
e_\star^{\frac{i}{\hbar}\Phi(g)}=e^{-\frac{1}{2\hbar}H(g,g)}e^{\frac{i}{\hbar}\Phi(g)}.
\]
Thus \eqref{multiple} gives $S(F_f)=e^{-\frac{i}{2\hbar}\Delta^D(f,f)}e_\star^{\frac{i}{\hbar}\Phi(0\oplus f)}$. By Corollary~\ref{cor:theta}, $\Theta\Phi(g)=\Phi(\vartheta^Tg)$; since $\Theta$ is a $\star$-automorphism, it acts in the same way on $\star$-exponentials. Hence, to all orders in $\lambda$,
\begin{equation}\label{eq:Theta-all}
\Theta S(F_f)=e^{-\frac{i}{2\hbar}\Delta^D(f,f)}\,e_\star^{\frac{i}{\hbar}\Phi(\vartheta^T(0\oplus f))},
\end{equation}
where $\vartheta^T$ is given by \eqref{eq:theta} with $I$ replaced by $\lambda I$. The $\star$-exponential is the perturbative Weyl operator of Definition~\ref{def:weyl}, since it equals $S\big(\Phi(g)+\tfrac12\langle g,\Delta^Dg\rangle\big)$. Thus \eqref{eq:Theta-all} expresses the same transformation law as $\Theta W_0(g)=W_0(\vartheta^Tg)$ in Section~\ref{Example}.

For the first-order expansion, set $h\doteq\vartheta^T(0\oplus\fbar)$. Expanding \eqref{eq:theta} gives
\[
h=(-\lambda\rho\Delta_\psi\fbar)\oplus\fbar+\mathcal{O}(\lambda^2).
\]
Because $H$ is diagonal in the system and probe components, $H(h,h)=H_\psi(\fbar,\fbar)+\mathcal{O}(\lambda^2)$. Substituting in \eqref{eq:Theta-all} therefore yields $S(F_f)\big(1-i\lambda\varphi(\rho\Delta_\psi\fbar)\big)+\mathcal{O}(\lambda^2)$.

We choose the probe state $\sigma_{H_\psi,0}(B)=B(0)$ in the fixed $H_\psi$-realisation, as described in Section~\ref{sec:kinematics}. The partial expectation $\mathrm{id}\otimes\sigma_{H_\psi,0}$ then acts by setting $\psi=0$. This map, $P^{\mathrm{pert}}\colon G\mapsto G|_{\psi=0}$, is the algebraic perturbative counterpart of a preparation map (Definition~\ref{def:prep}). It maps $\Feq$ into the elements of $\Feq$ that do not depend on $\psi$, with $(P^{\mathrm{pert}}G)(\varphi,\psi)=G(\varphi,0)$. Indeed, the $n$-th derivative of $P^{\mathrm{pert}}G$ at $(\varphi,\psi)$ is $G^{(n)}(\varphi,0)$ evaluated on its arguments with their probe components set to zero, so the wave front set and equicontinuity conditions of Definition~\ref{def:equicausal} are preserved, and $\supp P^{\mathrm{pert}}G\subseteq\supp G$. On $\Feq[[\hbar]]$ and on the S-matrices, $P^{\mathrm{pert}}$ acts coefficientwise. Since $\mathbf{P}_0$ is diagonal, $(\varphi,0)\in\mathrm{Sol}$ whenever $(\varphi,\psi)\in\mathrm{Sol}$, so $P^{\mathrm{pert}}$ maps $\mathfrak{J}$ into itself and induces a map of the on-shell algebra. It is the identity on functionals of $\varphi$ and $\sigma_{H_\psi,0}$ on functionals of $\psi$, and, since $H$ is block diagonal, $(F_1\star G\star F_2)|_{\psi=0}=F_1\star G|_{\psi=0}\star F_2$ for functionals $F_1,F_2$ of $\varphi$. In particular, the perturbative computations below do not require $\Theta$ to preserve a system--probe subalgebra. Definition~\ref{def:prep} also requires complete positivity, and for formal power series positivity has to be defined separately. For polynomials in finitely many smeared fields, the positivity of the two-point function of $\psi$ shows that $P^{\mathrm{pert}}$ maps hermitian squares $G^*\star G$, also of matrices of such polynomials, to sums of hermitian squares with non-negative coefficients in $\hbar$. We do not treat the general case. The calculations below use only the algebraic properties above, and the results on operations of Section~\ref{subsec:prep} are not transferred to this setting. Nor do we relate $P^{\mathrm{pert}}$ to the preparation maps of Section~\ref{subsec:prep}. Those obtained from $E_\Gamma$ (Remark~\ref{rem:prep}(2)) do not have $P^{\mathrm{pert}}$ as their perturbative counterpart if $S_0(tI)\notin\Gamma$ for small $t\neq0$, which (E) does not decide: they vanish on $S_0(tI)$ for such $t$, whereas $P^{\mathrm{pert}}(S(\lambda I))=1+\mathcal{O}(\lambda)$. Setting $\psi=0$ gives the induced system observable to all orders:
\[
\big(\Theta S(F_f)\big)(\varphi,0)=e^{-\frac{i}{2\hbar}\Delta^D(f,f)}\,e^{-\frac{\hbar}{2}H(h,h)}\,e^{i\varphi(h_\varphi)}.
\]
Here $h_\varphi$ is the system component of $h$. If $\supp\rho\cap J^+(\supp f)=\emptyset$, then $\Delta_\psi\fbar=-\Delta^A_\psi\fbar$ on $\supp\rho$, so $h_\varphi=\lambda\rho\Delta^A_\psi\fbar+\mathcal{O}(\lambda^2)$: the probe test function is propagated back to the coupling region by the advanced Green function. The expansion of $H(h,h)$ above also shows that dependence on $H$, beyond the factor already present in $S(F_f)$, begins at order $\lambda^2$.

For polynomial self-interactions or couplings, we compute the first-order contribution directly from $\frac{i\lambda}{\hbar}[S(F_f),I]_\star$. The structure of the $\star$ product entails that the $\psi$--$\psi$ contractions are the relevant ones for the computation of the action of the scattering morphism on probe observables. In particular, for $$I_{k,l}(\rho)\doteq \int \diff \mu \,\rho(\frac{1}{k!}(\varphi\psi)^k+\frac{1}{l!}\varphi^l+\frac{1}{l!}\psi^l)$$ (for $l=0$ the self-interaction terms are constants and are omitted) we have the following expression:
\begin{align*}    
    (W(\fbar) \star I_{k,l}(\rho))(\Phi) &= W(\fbar)(\Phi)I_{k,l}(\rho)(\Phi) \\
    &+\sum_{n=1}^k\frac{(i\hbar)^n}{n!} W(\fbar)(\Phi)\int \diff  \mu_y \rho(y) \frac{\varphi(y)^k\psi(y)^{k-n}}{(k-n)!}[J(y)]^n \\
    &+\sum_{m=1}^l \frac{(i\hbar)^m}{m!} W(\fbar)(\Phi)\int \diff \mu_y \rho(y) \frac{\psi(y)^{l-m}}{(l-m)!}[J(y)]^m,
\end{align*}
where we have defined the contraction term $J(y) \doteq \int \diff \mu_x \fbar(x) \Delta_\psi^+(x,y)$. In order to compute the commutator, we note that the pointwise product is exactly cancelled, and reversing the order of the product of $W(\fbar)$ and $I_{k,l}(\rho)$ replaces $J(y)$ by $J_r(y)\doteq\int \diff \mu_x \fbar(x) \Delta^+_\psi(y,x)$. Writing $J=A+B$ and $J_r=-A+B$, with $A(y)\doteq\frac{i}{2}\int\diff\mu_x\fbar(x)\Delta_\psi(x,y)$ and $B(y)\doteq\int\diff\mu_x\fbar(x)H_\psi(x,y)$, the difference $J^n-J_r^n=2\sum_{j\ \mathrm{odd}}\binom{n}{j}A^jB^{n-j}$ contains only odd powers of $A$. If $B=0$, only odd $n$ contribute (for $B\neq0$, see Remark~\ref{rem:shifts}), and we have as a final result:

\begin{align}
        \frac{i\lambda}{\hbar}[S(F_f),I_{k,l}(\rho)]_\star
        &=\frac{i\lambda}{\hbar}e^{-\frac{1}{2\hbar}\Delta^F(f,f)}W(\fbar) \bigg(  \sum_{n=1}^k\frac{(i\hbar)^n}{n!} \int \diff  \mu_y \rho(y) \frac{\varphi(y)^k\psi(y)^{k-n}}{(k-n)!}\notag \\
    &\qquad\times\big([J(y)]^n-[J_r(y)]^n\big) \\
    &+\sum_{m=1}^l \frac{(i\hbar)^m}{m!} \int \diff \mu_y \rho(y) \frac{\psi(y)^{l-m}}{(l-m)!}\big([J(y)]^m-[J_r(y)]^m\big)    \bigg)
\end{align}

\begin{remark}\label{rem:shifts}
The sums above can be written as shifts of the probe field. Since $W(\fbar)^{(n)}=i^n\fbar^{\otimes n}W(\fbar)$, the $\star$-product expansion gives
\begin{align*}
W(\fbar)\star G&=W(\fbar)\,G(\varphi,\psi+i\hbar J),\\
G\star W(\fbar)&=W(\fbar)\,G(\varphi,\psi+i\hbar J_r),
\end{align*}
with $J$ and $J_r$ as defined above. The shifts denote formal Taylor expansions, which terminate for polynomial $G$. Thus the first-order contribution for $I=I_{k,l}(\rho)$ takes the compact form
\[
\frac{i\lambda}{\hbar}[S(F_f),I]_\star
=\frac{i\lambda}{\hbar}S(F_f)\Big[I(\varphi,\psi+i\hbar J)-I(\varphi,\psi+i\hbar J_r)\Big].
\]
Writing $J=A+B$ and $J_r=-A+B$ as above, the two shifts have a common state-dependent part $i\hbar B$ and opposite parts $\pm i\hbar A$. The common part cancels when $I$ is at most linear in $\psi$; for higher powers it can contribute through mixed terms in $A$ and $B$.
\end{remark}	
\end{subsubsection}

\subsection{Diagrammatic expansions and the quadratic probe observable}

It is convenient to write the expansion of the scattering morphism in terms of the corresponding Feynman diagrams. The Feynman rules are comprised of the following:

\begin{itemize}
    \item A system field $\varphi$ is represented by a solid external edge.
    \item A probe field $\psi$ is represented by a dashed external edge.
    \item A vertex may be decorated with a test function
    to indicate smearing.
     \item Contraction with various propagators is represented by an internal edge---i.e. an edge with two vertices. We also colour these edges to distinguish between each distinct propagator. Non-symmetric propagators may be additionally decorated with an arrow to indicate the order of the arguments.
\end{itemize}

This technique is most useful when computing the induced system observables for a given coupling functional and given probe observable, because the evaluation at $\psi=0$ state corresponds to discarding diagrams which have external dashed legs. For simplicity, we illustrate the technique using the bilinear coupling \eqref{bilinear}. By the Feynman rules above, $I(\rho)$ has corresponding diagram: 

\begin{center}
    
\begin{tikzpicture}
\coordinate (x1) at (1,-2);
    \draw[thick] (0,0) -- (1,-2); 
    \draw[dashed] (1,-2) -- (2,0);
    \node at (1,-2.5) {$\rho$};
    \fill[black] (x1) circle (2pt);
\end{tikzpicture}
\end{center}

A linear functional of the probe $F_f(\psi)=\int \diff \mu f\psi$ is represented by a single dashed edge emanating from a vertex decorated by $f$. We denote this graph by $\gamma$:  
\begin{center}
\begin{tikzpicture}[baseline=(eq.base)]
    \coordinate (a1) at (0,-1);
    \draw[dashed,thick] (a1) -- (0,1);
    \fill[black] (a1) circle (2pt);
    \node[below=2pt] at (a1) {$f$};
    \node[left=6pt] (eq) at (0,0) {$\gamma \doteq$};
\end{tikzpicture}
\end{center}
By \eqref{multiple}, the time-ordered exponential $S(F_f)$ is a multiple of $W(\fbar)$; we draw the diagrams with $f$ in place of $\fbar$. We may write the exponential $W(f)$ as a disjoint union over these diagrams, weighted with combinatorial factors from the exponential:
\begin{equation*}
    W(f)(\Phi)=\sum_{n=0}^\infty \frac{i^n}{n!} \gamma^{\sqcup n}.
\end{equation*} 

The star product, $I \star F_f$ comprises only of $\psi$--$\psi$ contractions, i.e. internal edges formed with dashed lines, since $F_f$ vanishes under a functional derivative with respect to $\varphi$. Hence, the star product of $W(f)$ is simply given by a power series of graphs of the following form

\begin{center}
\begin{tikzpicture}
\coordinate (x1) at (1,-2);
\coordinate (x2) at (2,0);

\draw[thick] (0,0) -- (1,-2);

\draw[
  dashed, red,
  decoration={
    markings,
    mark=at position 0.5 with {\arrow{>}}
  },
  postaction={decorate}
] (1,-2) -- (2,0);

\node at (1,-2.5) {$\rho$};
\fill[red] (x1) circle (2pt);
\fill[red] (x2) circle (2pt);
\node at (2.2,0.2) {$f$};
\end{tikzpicture}

\end{center}
If the order of the star product is reversed, the dashed internal edge representing the propagator gets flipped. The contractions that appear are the functions $J$ and $J_r$ of Section~\ref{subsubsec:linobs}, with $f$ in place of $\fbar$. Under the support assumption of Section~\ref{subsubsec:linobs}, $J-J_r=i\Delta^A_\psi f$ and $J+J_r=2H_\psi f$ on $\supp\rho$.
Hence, the first order contribution computation represented diagramatically is:

\begin{center}
\begin{tikzpicture}
 \begin{scope}
  \draw[phiE] (-0.8,0) -- (0,0);
  \node[vtx] (r) at (0,0) {}; \node[vlab] at (r) {$\rho$};
  \node[vtx] (f) at (1.6,0) {}; \node[vlab] at (f) {$f$};
  \draw[psiE,cDp,arr] (f) -- node[lab]{$\Delta^+_\psi$} (r);
 \end{scope}
 \node at (2.3,0) {$-$};
 \begin{scope}[xshift=3.6cm]
  \draw[phiE] (-0.8,0) -- (0,0);
  \node[vtx] (r) at (0,0) {}; \node[vlab] at (r) {$\rho$};
  \node[vtx] (f) at (1.6,0) {}; \node[vlab] at (f) {$f$};
  \draw[psiE,cDp,arr] (r) -- node[lab]{$\Delta^+_\psi$} (f);
 \end{scope}
 \node at (6.0,0) {$=$};
 \begin{scope}[xshift=7.5cm]
  \draw[phiE] (-0.8,0) -- (0,0);
  \node[vtx] (r) at (0,0) {}; \node[vlab] at (r) {$\rho$};
  \node[vtx] (f) at (1.6,0) {}; \node[vlab] at (f) {$f$};
  \draw[psiE,cDA,arr] (r) -- node[lab]{$i\Delta^A_\psi$} (f);
 \end{scope}
\end{tikzpicture}
\end{center}

There are no external dashed legs, so this contribution to the induced system observable is non-zero after evaluating at $\psi=0$. 

At second order, we have  the contribution:
\begin{equation} \label{2nd order}
    \dfrac{\lambda^2}{2\hbar^2}\left( 2I \star S(F_f) \star I-(I \cdot_{\bar{T}}I) \star S(F_f)-S(F_f) \star (I \cdot_T I)\right).
\end{equation}
The three terms in the above expression correspond to where the two $\rho$ vertices sit relative to the probe in the corresponding diagrams. Since $S(F_f)$ contains arbitrarily many copies of $\gamma$, we have four distinct topological possibilities for contracting which avoid external dashed legs, which we outline here. 
\begin{enumerate}
    \item Solid legs left external, both dashed legs contracted independently. The graphs take the following form:
    \begin{center}
\begin{tikzpicture}
 \begin{scope}
  \draw[phiE] (-0.7,0.45) -- (0,0.45); \node[vtx] (r1) at (0,0.45) {}; \node[vtx] (f1) at (1.4,0.45) {};
  \draw[psiE,cDp,arr] (r1) -- node[lab]{$\Delta^+_\psi$} (f1);
  \draw[phiE] (-0.7,-0.45) -- (0,-0.45); \node[vtx] (r2) at (0,-0.45) {}; \node[vtx] (f2) at (1.4,-0.45) {};
  \draw[psiE,cDp,arr] (f2) -- node[lab]{$\Delta^+_\psi$} (r2);
  \node[font=\scriptsize,left] at (-0.7,0.45) {$\rho$}; \node[font=\scriptsize,right] at (1.4,0.45) {$f$};
  \node[font=\scriptsize,left] at (-0.7,-0.45) {$\rho$}; \node[font=\scriptsize,right] at (1.4,-0.45) {$f$};
  \node at (0.35,-1.2) {\small $\,I\star S(F_f)\star I$};
 \end{scope}
 \begin{scope}[xshift=4cm]
  \draw[phiE] (-0.7,0.45) -- (0,0.45); \node[vtx] (r1) at (0,0.45) {}; \node[vtx] (f1) at (1.4,0.45) {};
  \draw[psiE,cDp,arr] (r1) -- node[lab]{$\Delta^+_\psi$} (f1);
  \draw[phiE] (-0.7,-0.45) -- (0,-0.45); \node[vtx] (r2) at (0,-0.45) {}; \node[vtx] (f2) at (1.4,-0.45) {};
  \draw[psiE,cDp,arr] (r2) -- node[lab]{$\Delta^+_\psi$} (f2);
  \node at (0.35,-1.2) {\small $(I\cdot_{\bar T}I)\star S(F_f)$};
 \end{scope}
 \begin{scope}[xshift=8cm]
  \draw[phiE] (-0.7,0.45) -- (0,0.45); \node[vtx] (r1) at (0,0.45) {}; \node[vtx] (f1) at (1.4,0.45) {};
  \draw[psiE,cDp,arr] (f1) -- node[lab]{$\Delta^+_\psi$} (r1);
  \draw[phiE] (-0.7,-0.45) -- (0,-0.45); \node[vtx] (r2) at (0,-0.45) {}; \node[vtx] (f2) at (1.4,-0.45) {};
  \draw[psiE,cDp,arr] (f2) -- node[lab]{$\Delta^+_\psi$} (r2);
  \node at (0.35,-1.2) {\small $S\star(I\cdot_T I)$};
 \end{scope}
\end{tikzpicture}
\end{center}
These diagrams do not include $\Delta^F$ nor $\Delta^{AF}$, the anti-Feynman propagator $-i\Delta^D+H$, since they come from the pointwise product piece $I \cdot I$ of $I \cdot_T I$ and $I \cdot_{\bar{T}}I$ respectively. 
    \item Solid legs contracted, both dashed legs contracted. The graphs take the following form:
\begin{center}
\begin{tikzpicture}[scale=0.92]
 \begin{scope}
  \node[vtx] (f1) at (0,0) {}; \node[vlab] at (f1) {$f$};
  \node[vtx] (r1) at (1.4,0) {}; \node[vlab] at (r1) {$\rho$};
  \node[vtx] (r2) at (2.8,0) {}; \node[vlab] at (r2) {$\rho$};
  \node[vtx] (f2) at (4.2,0) {}; \node[vlab] at (f2) {$f$};
  \draw[psiE,cDp,arr] (r1) -- node[lab]{$\Delta^+_\psi$} (f1);
  \draw[phiE,cDp,arr] (r1) -- node[lab]{$\Delta^+_\varphi$} (r2);
  \draw[psiE,cDp,arr] (f2) -- node[lab]{$\Delta^+_\psi$} (r2);
  \node at (2.1,-0.85) {\small $\,I\star S(F_f)\star I$};
 \end{scope}
 \begin{scope}[xshift=5.3cm]
  \node[vtx] (f1) at (0,0) {}; \node[vlab] at (f1) {$f$};
  \node[vtx] (r1) at (1.4,0) {}; \node[vlab] at (r1) {$\rho$};
  \node[vtx] (r2) at (2.8,0) {}; \node[vlab] at (r2) {$\rho$};
  \node[vtx] (f2) at (4.2,0) {}; \node[vlab] at (f2) {$f$};
  \draw[psiE,cDp,arr] (r1) -- node[lab]{$\Delta^+_\psi$} (f1);
  \draw[phiE,cDAF] (r1) -- node[lab]{$\Delta^{A F}_\varphi$} (r2);
  \draw[psiE,cDp,arr] (r2) -- node[lab]{$\Delta^+_\psi$} (f2);
  \node at (2.1,-0.85) {\small $(I\cdot_{\bar T}I)\star S(F_f)$};
 \end{scope}
 \begin{scope}[xshift=10.6cm]
  \node[vtx] (f1) at (0,0) {}; \node[vlab] at (f1) {$f$};
  \node[vtx] (r1) at (1.4,0) {}; \node[vlab] at (r1) {$\rho$};
  \node[vtx] (r2) at (2.8,0) {}; \node[vlab] at (r2) {$\rho$};
  \node[vtx] (f2) at (4.2,0) {}; \node[vlab] at (f2) {$f$};
  \draw[psiE,cDp,arr] (f1) -- node[lab]{$\Delta^+_\psi$} (r1);
  \draw[phiE,cDF] (r1) -- node[lab]{$\Delta^F_\varphi$} (r2);
  \draw[psiE,cDp,arr] (f2) -- node[lab]{$\Delta^+_\psi$} (r2);
  \node at (2.1,-0.85) {\small $S(F_f)\star(I\cdot_TI)$};
 \end{scope}
\end{tikzpicture}
\end{center}
    
    \item Solid legs left external, dashed legs contracted with each other. The graphs take the following form:
\begin{center}
\begin{tikzpicture}[scale=0.92]
 \foreach \x/\col/\lbl/\cap/\ar in {0/cDp/{\Delta^+_\psi}/{I\star S(F_f)\star I}/arr, 3.6/cDAF/{\Delta^{AF}_\psi}/{(I\cdot_{\bar T}I)\star S(F_f)}/, 7.2/cDF/{\Delta^F_\psi}/{S(F_f)\star(I\cdot_TI)}/}{
 \begin{scope}[xshift=\x cm]
  \draw[phiE] (-0.6,0) -- (0,0); \node[vtx] (r1) at (0,0) {}; \node[vlab] at (r1) {$\rho$};
  \node[vtx] (r2) at (1.4,0) {}; \node[vlab] at (r2) {$\rho$}; \draw[phiE] (r2) -- (2.0,0);
  \draw[psiE,\col,\ar] (r1) -- node[lab]{$\lbl$} (r2);
  \node at (0.7,-0.85) {\small $\cap$};
 \end{scope}}
\end{tikzpicture}
\end{center}    
    \item Both pairs of legs contracted, producing the following `bubble diagrams':
\begin{center}
\begin{tikzpicture}[scale=0.92]
 \foreach \x/\cp/\cf/\lp/\lf/\cap/\ar in {0/cDp/cDp/{\Delta^+_\varphi}/{\Delta^+_\psi}/{I\star S(F_f)\star I}/arr, 3.4/cDAF/cDAF/{\Delta^{AF}_\varphi}/{\Delta^{AF}_\psi}/{(I\cdot_{\bar T}I)\star S(F_f)}/, 6.8/cDF/cDF/{\Delta^F_\varphi}/{\Delta^F_\psi}/{S(F_f)\star(I\cdot_TI)}/}{
 \begin{scope}[xshift=\x cm]
  \node[vtx] (r1) at (0,0) {}; \node[font=\small,left] at (r1) {$\rho$};
  \node[vtx] (r2) at (1.6,0) {}; \node[font=\small,right] at (r2) {$\rho$};
  \draw[phiE,\cp,\ar] (r1) to[bend left=45] node[lab]{$\lp$} (r2);
  \draw[psiE,\cf,\ar] (r1) to[bend right=45] node[font=\scriptsize,below]{$\lf$} (r2);
  \node at (0.8,-1.45) {\small $\cap$};
 \end{scope}}
 \node at (9.6,0) {$=\;0.$};
\end{tikzpicture}
\end{center}
    
\end{enumerate}

\begin{remark}\label{rem:secondorder}
Only cases 1 and 2 contribute to the induced observable. In cases 3 and 4, neither vertex is contracted with $S(F_f)$, and the contributions cancel by the identity
\begin{equation}
I\cdot_{\bar T}I+I\cdot_TI=2I\star I,
\end{equation}
obtained by expanding $S(\lambda I)^{-1}\star S(\lambda I)=1$ to order $\lambda^2$. This cancellation holds for any choice of renormalisation of $I\cdot_TI$: the inverse relation determines $I\cdot_{\bar T}I$, so changes in the two products cancel each other.
\end{remark}

\begin{subsubsection}{Quadratic observable}\label{subsubsec:quadobs}
    We have shown that we can compute the scattering morphism \eqref{eq:scatmorph} for a theory of scalar fields exhibiting a polynomial self-interaction in the coupling zone as well as a polynomial coupling in the fields. For the linear observable and the bilinear coupling, renormalisation entered only through the vacuum loops of $I\cdot_TI$, which change $S(\lambda I)$ by a phase. For local probe observables such as $F_f^2(\psi) \doteq \int \diff \mu f\psi^2$, the renormalisation of $\Tcal$ (Section~\ref{sec:kinematics}) enters directly. 

We first present the diagrammatic expansion, highlighting where problematic terms appear. The formal S-matrix is $S(F_f^2)=\Tcal(e^{\frac{i}{\hbar}F_f^2})$. Since $T_1=\mathrm{id}$, its diagrams have no contractions within one vertex. 

\subsubsection[Bilinear coupling]{Bilinear coupling}
First we choose the bilinear coupling \eqref{bilinear}. In this instance, we note that the first order in $\lambda$ term of the induced system observable actually vanishes, by a simple parity argument; the repeated application of a second order differential operator to any number of disjoint graphs each with two external legs will always leave an even number of external legs. Hence, upon contraction with the $\psi$ in the commutator $[S(F),I]_\star$ an odd number of external legs remain which vanish upon evaluation at $\psi=0$. This is a special case of Lemma~\ref{lem:kappa} below.

We now compute the first non-trivial correction to the induced system observable---the $\lambda^2$ term. This is made up of three parts. As before, only the diagrams in which the $\psi$ legs are fully contracted contribute. This gives only very simple diagrams, since derivatives of $S(F_f^2)$ introduce additional factors of $\psi$ which vanish in the evaluation at $\psi=0$.  For example, the computation involving the conjugation of $S(F_{f}^2)$ by $I$ looks as following:

\begin{align}
    I \star S(F_f^2) \star I &= I \star (S(F_f^2) \star I) \\
    &= I \star \big(S(F_f^2)I+ \hbar \langle S(F_f^2)^{(1)},\Delta^+ I^{(1)} \rangle \big) \\
    &=IS(F_f^2)I+ \hbar\langle I^{(1)}, \Delta^+ (S(F_f^2)I)^{(1)} \rangle +  \hbar I \langle S(F_f^2)^{(1)},\Delta^+ I^{(1)} \rangle \nonumber\\
    &\quad +\hbar^2\big \langle I^{(1)}, \Delta^+ \langle S(F_f^2)^{(1)},\Delta^+ I^{(1)} \rangle^{(1)} \big \rangle \\
    &\quad+\frac{\hbar^2}{2}\big\langle I^{(2)},(\Delta^+)^{\otimes 2}\big(S(F_f^2)I+\hbar\langle S(F_f^2)^{(1)},\Delta^+ I^{(1)}\rangle\big)^{(2)}\big\rangle.
\end{align}
By Remark~\ref{rem:secondorder}, only cases 1 and 2 contribute: each interaction vertex has one probe leg, both are contracted with $S(F_f^2)$, and the system legs are either external or contracted with each other. Combining the three products in \eqref{2nd order} gives the following expression.
\begin{align}
\big[\Theta S(F_f^2)\big]_{\lambda^2}\big|_{\psi=0}
&=\frac{\lambda^2}{2}\int\diff\mu_x\diff\mu_y\,\rho(x)\rho(y)\,\Big\langle B^{(2)}(0),\,2\,\ell_x\otimes r_y\big(\varphi(x)\varphi(y)+\hbar\Delta^+_\varphi(x,y)\big)\notag\\
&\qquad-\ell_x\otimes\ell_y\big(\varphi(x)\varphi(y)+\hbar\Delta^{AF}_\varphi(x,y)\big)-r_x\otimes r_y\big(\varphi(x)\varphi(y)+\hbar\Delta^F_\varphi(x,y)\big)\Big\rangle,\label{eq:secondorder}
\end{align}
where $[\,\cdot\,]_{\lambda^2}$ denotes the term of order $\lambda^2$, i.e.\ \eqref{2nd order}, $B\doteq S(F_f^2)$, and $\ell_x\doteq\Delta^+_\psi(x,\cdot)$ and $r_x\doteq\Delta^+_\psi(\cdot,x)$ are the contractions of the dashed leg at $x$ with $B$ from the left and from the right.

\begin{remark}[Combinatorial factors]
The prefactor $\frac{\lambda^2}{2\hbar^2}$ of \eqref{2nd order} is multiplied by $\hbar^2$ from the two contractions of the dashed legs with $B$, and the contraction of the solid legs gives a further factor $\hbar$. In the exponential formulas for $\star$, $\cdot_T$ and $\cdot_{\bar T}$ each of these contractions occurs once, so it comes with coefficient one; for instance, the factor $\frac12$ of the second-order term of a $\star$ product is compensated by the two ways of assigning the legs. The factor $2$ is that of $2I\star B\star I$, and the two factors $-\rho$ from $I(\rho)=-\int\diff\mu\,\varphi\psi\rho$ cancel. Only $B^{(2)}(0)$ occurs, because each vertex has exactly one dashed leg.
\end{remark}

The following proposition gives the physical interpretation of the induced system observable.
\begin{proposition}[Classical response and quantum correction]\label{prop:secondorder-response}
For the bilinear coupling, let $B=S(F_f^2)$ and assume $\supp\rho\cap J^+(\supp f)=\emptyset$. In the probe state given by evaluation at zero, the second-order induced observable decomposes as
\[
\big[\Theta B\big]_{\lambda^2}\big|_{\psi=0}
=\frac{\lambda^2}{2}\big\langle B^{(2)}(0),\Delta^R_\psi(\rho\varphi)\otimes\Delta^R_\psi(\rho\varphi)\big\rangle+Q_f.
\]
The first term is the classical response: it is the second-order Taylor term of $B\big(\lambda\Delta^R_\psi(\rho\varphi)\big)$, with the response propagated by the retarded Green function. The term $Q_f$ is a scalar quantum correction arising from the contraction of the two system legs. It carries an additional factor of $\hbar$ and can depend on the probe state.
\end{proposition}
\begin{proof}
We separate the terms in \eqref{eq:secondorder} according to whether the system legs are external (case 1) or contracted (case 2). On the support of $B^{(2)}(0)$, the support assumption gives $\Delta_\psi(x,u)=-\Delta^A_\psi(x,u)$. Thus, writing $d_x=\Delta^A_\psi(x,\cdot)$, we have
\[
\ell_x=H_\psi(x,\cdot)-\frac{i}{2}d_x,
\qquad r_x=H_\psi(x,\cdot)+\frac{i}{2}d_x.
\]
For case 1, symmetry under $x\leftrightarrow y$ allows us to replace $2\ell_x\otimes r_y$ by $\ell_x\otimes r_y+r_x\otimes\ell_y$. The probe kernels then combine to
\[
\ell_x\otimes r_y+r_x\otimes\ell_y-\ell_x\otimes\ell_y-r_x\otimes r_y
=-(\ell_x-r_x)\otimes(\ell_y-r_y)=d_x\otimes d_y.
\]
Hence $H_\psi$ cancels from these kernels. Using
\[
\int\diff\mu_x\,\rho(x)\varphi(x)\Delta^A_\psi(x,u)
=\big(\Delta^R_\psi(\rho\varphi)\big)(u)
\]
gives the first term in the statement. Since $B$ is even in $\psi$, its linear Taylor term vanishes. The resulting quadratic term is precisely the response to the retarded probe field $\lambda\Delta^R_\psi(\rho\varphi)$ generated by the system, in agreement with Corollary~\ref{cor:theta}.

The remaining terms in \eqref{eq:secondorder} define $Q_f$. They replace $\varphi(x)\varphi(y)$ by a system propagator with an additional factor of $\hbar$. No system field remains, so $Q_f$ is a scalar. The probe kernels $\ell_x$ and $r_x$ still contain $H_\psi$, and the preceding cancellation need not occur, allowing dependence on the probe state.
\end{proof}
\end{subsubsection}

\begin{subsubsection}{Higher-order coupling}\label{subsubsec:higherorder}
 There is some interesting behaviour when choosing $I_{k,l}$ with $k \geq 2$. For example, if we choose $I_{2,0}(\rho)=\int \diff \mu \frac{1}{2}(\varphi \psi)^2 \rho$, the star product $S(F_f^2) \star I_{2,0}(\rho)$ consists of a pointwise product term which vanishes after taking the commutator, a term linear in $\hbar$ which is proportional to $\psi^2$ and therefore vanishes after the evaluation at $0$ and the $\hbar^2$ term:

 \begin{align*}
   &\frac{\hbar^2}{2}\langle S(F_f^2)^{(2)}, (\Delta^+)^{\otimes 2}I_{2,0}(\rho)^{(2)} \rangle \\
   &\quad=  \frac{\hbar^2}{2} \int \diff \mu_{x_1} \diff \mu_{x_2} \diff\mu_{y_1} \diff \mu_{y_2}\, \Delta^+(x_1,y_1) \Delta^+(x_2,y_2) S(F_f^2)^{(2)}(x_1,x_2)I_{2,0}^{(2)}(y_1,y_2) \\
     &\quad=  i\hbar\,S(F_f^2) \int \diff \mu_x \diff \mu_y  f(x) \rho(y) \Delta^+(x,y)^2 \varphi(y)^2+\mathcal{O}(f^2).
 \end{align*}
This shows that a higher-order coupling is in general sensitive to the state-dependent information encoded in the Hadamard two-point function $\Delta^+$. In particular, for $\Delta^+=\frac{i}{2}\Delta+H$, the term which contributes to the $\star$ commutator is the cross-term $\Delta^+(x,y)^2-\Delta^+(y,x)^2$, formally $2i\Delta H$. We use this difference as the definition of the product: each of the two squares is a well-defined distribution, because the wave front set of $\Delta^+$ is one-sided, whereas $\Delta$ and $H$ cannot in general be multiplied separately.  It is convenient to name the distribution appearing in the expansion of the commutator. For a probe observable $F \in \Feq$ and $n \in \mathbb{N}$ let $\kappa^F_n$ be the distribution: 

\begin{equation}
    \kappa^F_n \doteq \left \langle F^{(n)}\big|_{\psi=0}, \Delta_\psi^+(\cdot,y)^{\otimes n}-\Delta_\psi^+(y, \cdot)^{\otimes n} \right \rangle
\end{equation}

\begin{lemma}\label{lem:kappa}
    Let $F$ and $\kappa^F_n$ be defined as above. Furthermore, let $G_k \doteq \langle \rho,(\varphi \psi)^k \rangle$. Then,
    \begin{equation}
        [F,G_k]_\star\bigg|_{\psi=0}=\hbar^k \int \diff \mu_y \rho(y) \varphi(y)^k \kappa^F_k(y).
    \end{equation}
    Consequently, we find the order $\lambda$ contribution to the induced system observable is given by 
    \begin{equation}
        \dfrac{i \lambda}{\hbar}[F,I_{k,l}] \bigg|_{\psi=0}=i \lambda \left( \dfrac{\hbar^{k-1}}{k!} \int \diff \mu \rho \varphi^k \kappa_k^F + \dfrac{\hbar^{l-1}}{l!} \int \rho \kappa^F_l \right).
        \end{equation}
        In particular, if $F$ is even in $\psi$, the first order contribution vanishes for $k,l$ both odd.
\end{lemma}
\begin{proof}
    We have the $\psi$--$\psi$ contractions: \begin{equation}
        [F,G_k]_\star= \sum_{n \geq 1} \frac{\hbar^n}{n!}\Big(\langle F^{(n)}, (\Delta_\psi^+)^{\otimes n} G_k^{(n)} \rangle- \langle G_k^{(n)}, (\Delta_\psi^+)^{\otimes n} F^{(n)} \rangle\Big).
    \end{equation}
Evaluating at $\psi=0$ means only the $n=k$ term contributes. If $F$ is even in $\psi$, then $F^{(k)}$ is odd in $\psi$ for odd $k$, so evaluation at $\psi=0$ means $F^{(k)} \big|_{\psi=0}=0$ and $\kappa_k^F=0$. 
\end{proof}

\end{subsubsection}

\subsection{The principle of perturbative agreement}
The compactly supported bilinear coupling given in Section~\ref{Example} induces linear equations of motion. Hence, it should be possible to show the exact algebra constructed with respect to the Lagrangian $L_0+I$ and the algebra constructed in perturbation theory treating $I$ as an interaction term in the Lagrangian should agree. This requirement is formalised by the principle of perturbative agreement (PPA), initially introduced by Hollands and Wald in \cite{HOLLANDS_2005} as a renormalisation condition in curved spacetimes with further developments by Drago, Hack and Pinamonti in \cite{Drago_2016} and by Hawkins and Rejzner in \cite{hawkins2019starproductinteractingquantum}. The PPA directly compares the perturbative and exact constructions by examining the map $\beta \doteq r^{-1} \circ R$, where $R$ is the retarded quantum M\o ller map representing the perturbative construction and $r$ is the classical retarded M\o ller map of Section~\ref{subsec:clscatt}, with $\lambda=1$ (acting on functionals by pullback) intertwining the interacting dynamics with the free theory. The PPA warrants that this map is a well-defined isomorphism between the realisations of the interacting algebra. The key result of Drago et al. states that in the case that $I$ is quadratic, $\beta$ is implemented as a gauge transformation dependent on the difference between the Feynman propagators for the free and interacting theory. 

We show in this section that $\beta$ admits an explicit form as a differential operator, which is useful for the computation of the exact interacting star product, which on regular functionals and in the realisation $H=0$ is implemented simply as 

\begin{equation}
    F \star_I^{\mathrm{ex}}G = \mu \circ \exp(\tfrac{i\hbar}{2} \langle \Delta_I,\tfrac{\delta^2}{\delta\Phi^2} \rangle)(F \otimes G),
\end{equation}
hence we seek an explicit form of $\Delta_I$. The product $\star_I^{\mathrm{ex}}$ differs from the product $\star_I$ of Section~\ref{subsubsec:pertms}, which is transported by the quantum M\o ller map: on regular functionals, the latter has the two-point function $\Delta^+_I+\Delta^F_0-\Delta^F_I$, where $\Delta^+_I$ is the two-point function of $\star_I^{\mathrm{ex}}$ \cite[Prop.~3.6, eq.~(50)]{Drago_2016}, and $\beta$ intertwines the two products, $\beta(F\star_IG)=\beta(F)\star_I^{\mathrm{ex}}\beta(G)$ \cite[Thm.~3.2]{Drago_2016}.
In what follows, we assume for simplicity that the system and probe fields have the same mass, that is $m_\varphi^2=m_\psi^2=m^2$. This is conceptually identical, but makes the techniques employed here far easier to implement. It is convenient to write the differential operator \eqref{pieye} as the matrix $$\mathbf{P}_I=\begin{bmatrix}
-\Box - m^2 & - \varrho\\
- \varrho & -\Box - m^2
\end{bmatrix}.
$$
where $\mathbf{P}_I$ acts on the column vector $$\Phi=\begin{bmatrix}
    \varphi \\ \psi
\end{bmatrix}$$ and $\varrho$ is the operator given by multiplication with $\rho$, i.e. $\varrho(\varphi)=\rho \varphi$. Diagonalising $\mathbf{P}_I$ gives the inverses $$\mathbf{\Delta}^{A/R}=\frac{1}{2}\begin{bmatrix}
    \Delta^{A/R}_{-I}+ \Delta^{A/R}_I & \Delta^{A/R}_{-I}-\Delta^{A/R}_I \\
    \Delta^{A/R}_{-I}-\Delta^{A/R}_I & \Delta^{A/R}_{-I}+\Delta^{A/R}_I
\end{bmatrix},$$ 
which can be verified to be the inverse differential operator directly by making use of the relation $(P_0\pm \varrho) \Delta_{\pm I}^{A/R}=\Delta_{\pm I}^{A/R}(P_0\pm \varrho)=1$, where $P_0\doteq-(\Box+m^2)$ and $\Delta^{A/R}_{\pm I}$ denote the advanced/retarded Green functions of the scalar operators $P_0\pm\varrho$ (not to be confused with the matrix-valued $\Delta^{A/R}_I$ of Section~\ref{Example}). The matrix $\mathbf{\Delta}^{A/R}$ is the matrix-valued Green function of $\mathbf{P}_I$ of Section~\ref{Example}, so $\Delta_I=\mathbf{\Delta}^R-\mathbf{\Delta}^A$ in $\star_I^{\mathrm{ex}}$; this is the explicit form sought above. Equality of the masses diagonalises the differential operator, and hence $\mathbf{\Delta}^{A/R}$, but it does not fix the symmetric parts of the two-point functions. For the Feynman propagators we assume, in addition, that the free theory is realised with $H_\varphi=H_\psi$${}\doteq H_0$, so that the free Feynman propagator is $\Delta^F_0\mathbf{1}$ with a single scalar Feynman propagator $\Delta^F_0$ of $P_0$. The Feynman propagator of $\mathbf{P}_I$ is then fixed by the exact construction of \cite[Def.~3.1]{Drago_2016}: the exact product is the free product transported by the classical retarded M\o ller map $r=1-\mathbf{\Delta}^R\mathbf{I}$, with $\mathbf{I}=-\varrho\sigma_x$ as in Section~\ref{Example}. Its two-point function is therefore $r\Delta^+_0r^T$, with $r^T=1-\mathbf{I}\mathbf{\Delta}^A$ and $\Delta^+_0=\frac{i}{2}\Delta_0+H_0$, and since $r\Delta_0r^T=\mathbf{\Delta}^R-\mathbf{\Delta}^A$, its Feynman propagator is
\[
 \mathbf{\Delta}^F\doteq r\Delta^+_0r^T+i\mathbf{\Delta}^A=i\mathbf{\Delta}^D+rH_0r^T,\qquad \mathbf{\Delta}^D\doteq\tfrac12\big(\mathbf{\Delta}^R+\mathbf{\Delta}^A\big).
\]
It is not the Dyson series of $\Delta^F_0$ in $\varrho$: both solve $\mathbf{P}_I\mathbf{\Delta}^F=i$, but they differ by a bisolution of $\mathbf{P}_I$, and only the transported propagator is compatible with $\beta=r^{-1}\circ R$. Since the perturbation $-\varrho\sigma_x$ is diagonal in the basis $(\varphi\pm\psi)/\sqrt2$, this propagator has the same form as $\mathbf{\Delta}^{A/R}$, with $\Delta^{A/R}_{\pm I}$ replaced by $\Delta^F_{\pm I}\doteq i\Delta^D_{\pm I}+r_{\pm I}H_0r_{\pm I}^T$, where $\Delta^D_{\pm I}=\frac12(\Delta^R_{\pm I}+\Delta^A_{\pm I})$ and $r_{\pm I}=1\mp\Delta^R_{\pm I}\varrho$ are the Dirac propagator and the retarded map of $P_0\pm\varrho$. The difference of the Feynman propagators of the coupled and of the free theory is then the matrix:
\begin{equation}
  \frac{1}{2}
    \begin{bmatrix}
   \Delta^F_{-I}+\Delta^F_{I}-2\Delta_0^F & \Delta^F_{-I}-\Delta^F_{I} \\
   \Delta^F_{-I}-\Delta^F_{I} & \Delta^F_{-I}+\Delta^F_{I} -2\Delta_0^F 
\end{bmatrix}.
\end{equation}
By the resolvent identities $\Delta^{R/A}_{\pm I}-\Delta^{R/A}_0=\mp\Delta^{R/A}_{\pm I}\varrho\Delta^{R/A}_0$, the entries are given by
\begin{equation}\label{eq:PPA-entries}
 \Delta^F_{\pm I}-\Delta^F_0=\mp\tfrac{i}{2}\big(\Delta^R_{\pm I}\varrho\Delta^R_0+\Delta^A_{\pm I}\varrho\Delta^A_0\big)+r_{\pm I}H_0r_{\pm I}^T-H_0 .
\end{equation}
In particular, $\Delta^F_{\pm I}-\Delta^F_0$ vanishes on pairs of test functions supported outside $J^+(\supp\rho)$: for such a test function $f$, $\varrho\Delta^{A}_0 f=0$, $\Delta^A_{\pm I}f$ vanishes on $\supp\rho$, and $r_{\pm I}^Tf=f$. This is as it must be, since $R$ and $r$, and hence $\beta$, act trivially on functionals localised outside $J^+(\supp\rho)$.
By \cite[Thm.~3.2]{Drago_2016}, applied to the two modes $(\varphi\pm\psi)/\sqrt2$, $\beta$ is implemented as the contraction exponential with respect to the above bidistribution. This holds literally on regular functionals. On local functionals, the contraction exponential is understood as a formal power series in the interaction, with the coincident-point extensions fixed by the renormalisation of the time-ordered products \cite[Prop.~3.7]{Drago_2016}; this is necessary, since the coincident-point limit of $\Delta^F_I-\Delta^F_0$ is in general divergent \cite[Sec.~3.4]{Drago_2016}. If $H_\varphi\neq H_\psi$, which the product realisation of Section~\ref{subsubsec:pertms} allows, the free Feynman propagator is not diagonal in the basis $(\varphi\pm\psi)/\sqrt2$; the transported symmetric part $rHr^T$, with $H=H_\varphi\oplus H_\psi$, and the difference of the Feynman propagators are then full matrices, which are not of the above form.